\documentclass[11pt]{article}
\usepackage{tikz}
\usepackage{geometry}
\usepackage[svgnames]{xcolor} 
\usepackage[english]{babel}
\usepackage[utf8]{inputenc}
\usepackage[T1]{fontenc}
\usepackage{indentfirst}
\usepackage{amsmath}
\usepackage{amssymb}
\usepackage[mathscr]{euscript}
\usepackage{amsthm}
\usepackage{ytableau}
\ytableausetup{boxsize=0.55em, aligntableaux=center}
\usepackage{proof}
\usepackage{eufrak}
\usepackage{graphicx}
\usepackage{psfrag}
\usepackage{physics}
\usepackage{caption}
\usepackage{float}
\newtheorem{prop}{Proposition}[section]

\newtheorem{corollary}{Corollary}[section]
\newtheorem{example}{Example}
\newtheorem{theorem}{Theorem}
\newtheorem{definition}[theorem]{Definition}
\newtheorem{remark}{Remark}[section]
\usepackage{tikz}
\usepackage[nosort]{cite}
\usepackage{subfigure}
\usepackage{todonotes}
\usepackage{graphicx}
\usepackage{color} 
\definecolor{fusionblue}{RGB}{28,64,112}
\definecolor{countblue}{RGB}{38,66,158}
\usepackage{bbm}
\usepackage{bm}
\usepackage{comment}
\allowhyphens

\pgfdeclarelayer{edgelayer}
\pgfdeclarelayer{nodelayer}
\pgfsetlayers{edgelayer,nodelayer,main}
\tikzstyle{none}=[inner sep=0pt]
\tikzstyle{rn}=[circle,fill=Red,draw=Black,line width=0.8 pt]
\tikzstyle{gn}=[circle,fill=Lime,draw=Black,line width=0.8 pt]
\tikzstyle{yn}=[circle,fill=Yellow,draw=Black,line width=0.8 pt]
\tikzstyle{simple}=[-,draw=Black,line width=2.000]
\tikzstyle{arrow}=[-,draw=Black,postaction={decorate},decoration={markings,mark=at position .5 with {\arrow{>}}},line width=2.000]
\tikzstyle{tick}=[-,draw=Black,postaction={decorate},decoration={markings,mark=at position .5 with {\draw (0,-0.1) -- (0,0.1);}},line width=2.000]
\usetikzlibrary{arrows}
\tikzstyle{black}=[fill=black, shape=circle]
\tikzstyle{arrow}=[->]
\tikzstyle{red arrow}=[draw=red, ->]


\newcommand{\be}{\begin{equation}}
\newcommand{\ee}{\end{equation}}
\newcommand{\bea}{\begin{eqnarray}}
\newcommand{\eea}{\end{eqnarray}}

\newcommand{\La}{\mathcal{L}}

\newcommand{\s}{\sigma}

\newcommand{\unit}{\mathbbm{1}}
\newcommand{\CC}{\mathbb{C}}

\newcommand{\Rc}{\check{R}}
\newcommand{\ot}{\otimes}

\usepackage[colorlinks=true,urlcolor=blue,citecolor=blue,linkcolor=blue]{hyperref}
\usepackage{cleveref}
\usepackage{cleveref}

\crefname{prop}{prop.}{props.}
\Crefname{prop}{Prop.}{Props.}
\crefname{lemma}{lem.}{lems.}
\Crefname{lemma}{Lem.}{Lems.}

\renewcommand{\vev}[1]{\langle #1\rangle}

\begin{document}

\thispagestyle{empty}

\begin{center}%
{\LARGE\textbf{\mathversion{bold}%
Temperley-Lieb and Fusion
}\par}

\vspace{1cm}
{\textsc{Marius de Leeuw$^{a}$, Tommaso Franzini$^{a}$, Adolfo Holguin$^{a,b }$, Vera Posch$^{a}$  }}
\vspace{8mm} \\
\textit{
${}^a$ School of Mathematics \& Hamilton Mathematics Institute, \\
Trinity College Dublin, Ireland\\
[5pt]
${}^b$Laboratoire de Physique \& Institut Philippe Meyer, \\ \'Ecole Normale Sup\'erieure, \\Universit\'e PSL, CNRS, Sorbonne Universit\'e, Universit\'e Paris Cit\'e, \\
24 rue Lhomond, F-75005, Paris, France
}

\texttt{\{deleeuwm@tcd.ie, adolfo.holguin@phys.ens.psl.eu, poschv@tcd.ie\}}\\
%

\par\vspace{15mm}

\textbf{Abstract} \vspace{5mm}

\begin{minipage}{13cm}
In this paper we study the fusion properties of integrable models related to Temperley-Lieb algebras. These models are closely related to the XXZ model, although they do not necessarily admit a local description in terms of spins. Temperley-Lieb models arise under very general assumptions from anyonic spin chains based on fusion categories. We review the fusion procedure of $R$-matrices from a diagrammatic perspective and apply it to $R$-matrices built from fusion categories.  This allows us to generate families of integrable anyonic spin chains analogous to higher spin XXZ chains.
\end{minipage}
\end{center}

\newpage 

\tableofcontents
\bigskip
\hrule

\section{Introduction}

Temperley-Lieb (TL) algebras play an important role in
a large class of integrable models. The most typical example is the XXZ spin chain and related lattice models \cite{TemperleyLieb1971}. 
They are also of purely mathematical interest, for example in knot theory, and they play an important role in representation theory. 
Recently, they have also emerged in the context of fusion categories where they appear as integrable anyonic chains, \cite{Blakeney:2025ext, blakeney2026constrainedintegrabilityanyonicchains}.

For any integrable model, one can often find related integrable models that describe interactions of composite states of the particles in the original model. These can for instance be seen as bound states and the process through which these are obtained is called fusion \cite{Kulish:1981gi, Kirilov,Mezincescu_1992}.
The fusion procedure is also a key ingredient in determining the spectrum of integrable models since it can be used to find relations, such as the $TT$ and $TQ$ relations, which are fundamental to the analytic and also the thermodynamic Bethe Ansatz, see  \cite{Kuniba_2011} for a review. The algebraic structure behind integrable anyonic chains is much less understood, in part due to the lack of a local (tensor product) description of their Hilbert spaces. One way of bypassing this issue is to localize the models by introducing a constrained Hilbert space, after which the interactions between anyons may be described as intermediate range interactions with Rydberg-blockade type constraints. This also allows for the introduction of local $RLL$ algebras at the cost of using Lax operators with reducible auxiliary spaces \cite{Corcoran:2024ofo}. An alternative approach is to abandon the local description and work directly with the objects of the category instead. 

In this paper we carry out the general fusion procedure for $R$-matrices based on the TL algebra both in the nearest neighbor spin chain picture and in the anyonic chain. We do this by introducing $R$-operators built directly from categorical data. For categories with self-dual objects we find solutions to the Yang-Baxter equation built out of morphisms which satisfy TL-relations, although similar constructions can be made for alternating chains in the case of non-self-dual objects. We then carry out a fusion procedure for said $R$-matrices in analogy to the fusion procedure of the XXZ model. As a result the spectrum of TL-models built from fusion categories can be identified with twisted versions of the spectrum of the XXZ model, although with different multiplicities of eigenvalues, see also \cite{Fukai_2024}.

This paper is structured as follows: in sec. \ref{sec:review} we review the basics of $R$-matrices, TL-algebras,  the fusion procedure, and fusion categories. In  sec. \ref{sec:TL-fusion} we outline the fusion procedure for $R$-matrices based on TL-algebras, and in sec. \ref{sec:Fusion-hierarchy} we recall the resulting fusion hierarchy for transfer matrices. In sec. \ref{sec:BMW} we consider fused $R$-matrices based on BMW algebras. In sec. \ref{sec:Fusion-cat} we introduce TL-models based on fusion categories and comment on the connection to constrained integrability. 

\section{Review}\label{sec:review}

Let us first introduce some necessary background for this paper. We first discuss the Temperley-Lieb algebra and  the fusion procedure for integrable models on the level of the $R$-matrix. After this, we give the basic definitions of a Fusion Category and discuss how they naturally give rise to Temperley-Lieb integrable systems.

\subsection{Yang-Baxter Equation}\label{subsec:YB-eq}
The Yang--Baxter equation (YBE) is central to quantum integrability, for a brief (historical) overview of the different fields in which Yang-Baxter equation arises, see for instance \cite{perk2006yang}.
 The YBE is a matrix equation on an object called the $R$-matrix $R:V\otimes V \rightarrow V\otimes V$ that acts on the tensor product of local Hilbert spaces $V$. The YBE then takes the form
\begin{align}
\label{YBE}
R_{12}(u,v)R_{13}(u,w)R_{23}(v,w)=R_{23}(v,w)R_{13}(u,w)R_{12}(u,v)
\end{align}
with  $R_{12}=R\otimes \mathbf{1}, R_{23}=\mathbf{1}\otimes R$ and $u,v,w\in \mathbf{C}$. The entries of the $R$-matrix are functions depending on spectral parameters. Hence, the Yang-Baxter equation describes a coupled set of cubic functional equations. Solving this is clearly not a simple task. The Hilbert space $V$ is usually chosen to be $\mathbf{C}^n$.

\paragraph{Diagrams} It may be instructive to draw the following calculations. The $R$-matrix is well known to be represented by a crossing of lines, the YBE represents a line moving through such a crossing. 
\begin{figure}[H]
    \centering
    \begin{tikzpicture}[scale=0.2] 
\draw[black,thick] (16,0) -- (6,-10) ;
\draw[black,thick] (16,-10) -- (6,0) ;
\draw[black,  thick] (8,-10) -- (8,0) ;

\draw[black, thick] (2,-4.6) -- (4,-4.6);
\draw[black, thick] (2,-5.4) -- (4,-5.4);

\draw[black,  thick] (0,0) -- (-10,-10) ;
\draw[black,  thick] (0,-10) -- (-10,0) ;
\draw[black,  thick] (-2,-10) -- (-2,0);
\end{tikzpicture}
    \caption{Diagrammatic  Yang-Baxter equation}
    \label{fig:ybe}
\end{figure}
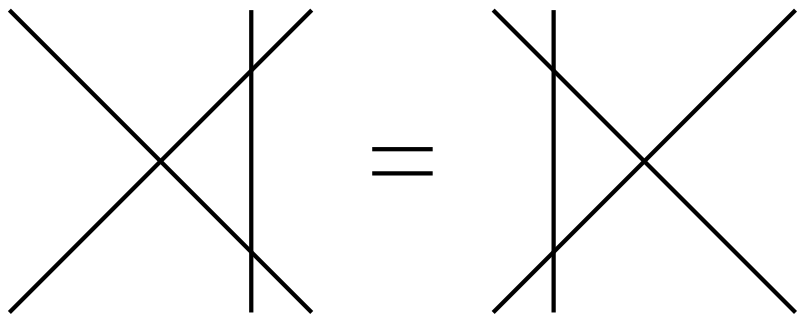

\paragraph{Difference Form}
   One may make life easier by reducing the number of spectral parameters by one by assuming the functional form $R(u,v) \equiv R(u-v)$. This leads to the \textit{difference form} YBE:
\begin{align}
\label{diff form}
R_{12}(u-v)R_{13}(u)R_{23}(v)=R_{23}(v)R_{13}(u)R_{12}(u-v).
\end{align}
\paragraph{Braided YBE} A common way of rephrasing the YBE is in terms of the braided $R$-matrix $\check{R} := PR$, where $P$ is the permutation operator. This leads to:
\begin{align}
    \check{R}_{12}(v,w)\check{R}_{23}(u,w)\check{R}_{12}(u,v)=\check{R}_{23}(u,v)\check{R}_{12}(u,w)\check{R}_{23}(v,w),
\end{align}
Which in the constant case $u=v=w$ can be seen to be the braid equation.

\paragraph{Monodromy}
Taking a product of $L$ $R$-matrices leads to the \textit{monodromy matrix}
\begin{align}
    T_a(u,v) =R_{aL}(u,v)\dots R_{a1}(u,v),
\end{align}
which satisfies the $RTT$ relation:
\begin{align*}
    R_{ab}(u,v)T_a(u,w) T_b(v,w)=T_b(v,w)T_a(u,w) R_{ab}(u,v).
\end{align*}
These relations are often considered as the defining algebra of the quantum integrable system \cite{Faddeev:1987ih}.

\paragraph{Transfer Matrix}
Importantly, one may use the monodromy matrix to build the transfer matrix, by simply tracing over it:
\begin{align}
    t(u,v)=\tr_a T_a(u,v)
\end{align}
The $RTT$ algebra ensures that transfer matrices at different spectral parameters commute and their expansion in the spectral parameters generates a tower of commuting charges, which is usually taken as the defining characteristic of an integrable system.

\begin{figure}[H]
\centering

\begin{tikzpicture}[
    scale=.8,
    line width=.6pt,
    every node/.style={font=\scriptsize},
    auxstrand/.style={line width=.5pt},
    auxreturn/.style={
        line width=.5pt,
        dash pattern=on 2pt off 1.5pt}
]

\begin{scope}

    \foreach \j/\ell in {1/1,2/2,4/N}{
        \draw (\j,-1)--(\j,1);
        \node[below] at (\j,-1){$\ell$};
    }
    \node at (3,.60){$\cdots$};

    \draw[auxstrand] (-.3,0)--(5.0,0);

    \node at (2.4,-2.0){\small$T(u)$};

\end{scope}

\begin{scope}[shift={(7.0,0)}]

    \draw[auxreturn]
        (.275,.375)
        arc[start angle=180,end angle=90,radius=.375]
        --(4.35,.75)
        arc[start angle=90,end angle=0,radius=.375];

    \foreach \j/\ell in {1/1,2/2,4/N}{
        \draw[preaction={draw=white,line width=2pt}]
            (\j,-1.1)--(\j,1.1);
        \node[below] at (\j,-1.1){$\ell$};
    }
    \node at (3,1.25){$\cdots$};

    \draw[auxstrand]
        (.275,.375)
        arc[start angle=180,end angle=270,radius=.375]
        --(4.35,0)
        arc[start angle=270,end angle=360,radius=.375];

    \node at (2.5,-2.0){\small$t(u)$};

\end{scope}

\end{tikzpicture}

\caption{The monodromy matrix and transfer matrix.}
\label{fig:unfused-transfer}

\end{figure}
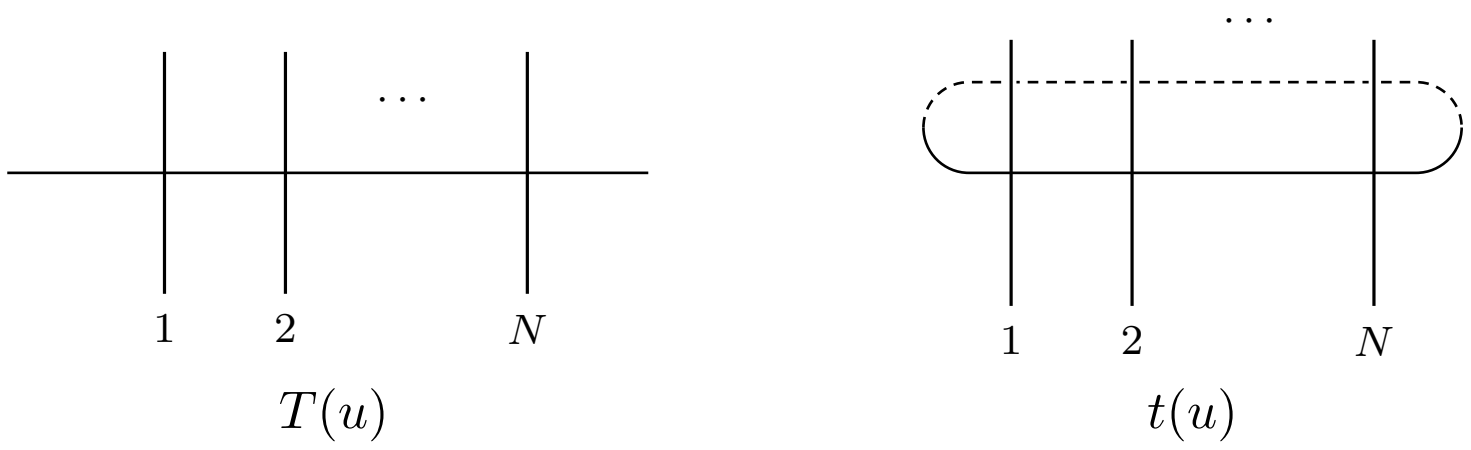

\subsection{Temperley-Lieb algebra}

The Temperley-Lieb algebra $TL_n(q)$ was introduced in \cite{TemperleyLieb1971}. For a historical review, consider \cite{doty2025originstemperleyliebalgebraearly}. The algebra $TL_n(q)$ acts on $n$ strands with parameter $q$ and is generated by elements $e_i$ for $i=1,\ldots n-1$ that satisfy the following relations
\begin{align}
e^2_{i}  &= (q+q^{-1}) e_i\\
e_{i}e_{i\pm 1}e_i  &=  e_i
\\
e_{i}e_j  &= e_j e_i \quad |i-j|>1.
\end{align}

\paragraph{Diagrams}
\label{par:TL diag}
This algebra is often represented diagrammatically. The generators and the defining relations are presented by
\begin{figure}[H]
    \centering
 \begin{tikzpicture}[x=0.50cm,y=0.50cm]
    \draw (0,0) -- (0,1.6);
    \draw (5.4,0) -- (5.4,1.6);
    \draw (2,0) arc (180:0:0.5);
    \draw (2,1.6) arc (180:360:0.5);

    \node[anchor=east] at (-0.6,0.8) {$e_i=$};
    \node[above] at (0,1.6) {\scriptsize $1$};
    \node[above] at (1,1.6) {\scriptsize $\dots$};
    \node[above] at (2,1.6) {\scriptsize $i$};
    \node[above] at (3,1.6) {\scriptsize $i+1$};
    \node[above] at (4.2,1.6) {\scriptsize $\dots$};
    \node[above] at (5.4,1.6) {\scriptsize $n$};

\end{tikzpicture}
\par\vspace{0.8em}
\begin{tikzpicture}[x=0.45cm,y=0.45cm]
    \node[anchor=east] at (-0.6,1.3) {$e_i^2=$};

    \draw (0,0) arc (180:0:0.5);
    \draw (0,2.6) arc (180:360:0.5);
    \draw (0.5,1.3) circle (0.5);

    \node at (2,1.3) {$=$};
    \node at (3,1.3) {$[2]$};

    \draw (4.2,0) arc (180:0:0.5);
    \draw (4.2,2.6) arc (180:360:0.5);
    \node[anchor=west] at (5.8,1.3) {$=[2]e_i$};
\end{tikzpicture}

\par\vspace{0.9em}

\begin{tikzpicture}[x=0.45cm,y=0.45cm]
    \node[anchor=east] at (-0.6,1.95)
        {$e_i e_{i-1}e_i=$};

    \draw (0,0) -- (0,1.3)
        arc (180:0:0.5)
        arc (180:360:0.5)
        -- (2,2.6)
        arc (0:180:0.5)
        arc (0:-180:0.5)
        -- (0,3.9);
    \draw (1,0) arc (180:0:0.5);
    \draw (1,3.9) arc (180:360:0.5);

    \node at (3,1.95) {$=$};

    \draw (4.2,0) -- (4.2,3.9);
    \draw (5.2,0) arc (180:0:0.5);
    \draw (5.2,3.9) arc (180:360:0.5);
    \node[anchor=west] at (6.8,1.95) {$=e_i$};
\end{tikzpicture}

    \caption{$TL_n(q)$ generator and defining relations}
    \label{fig:TL generator}
\end{figure}
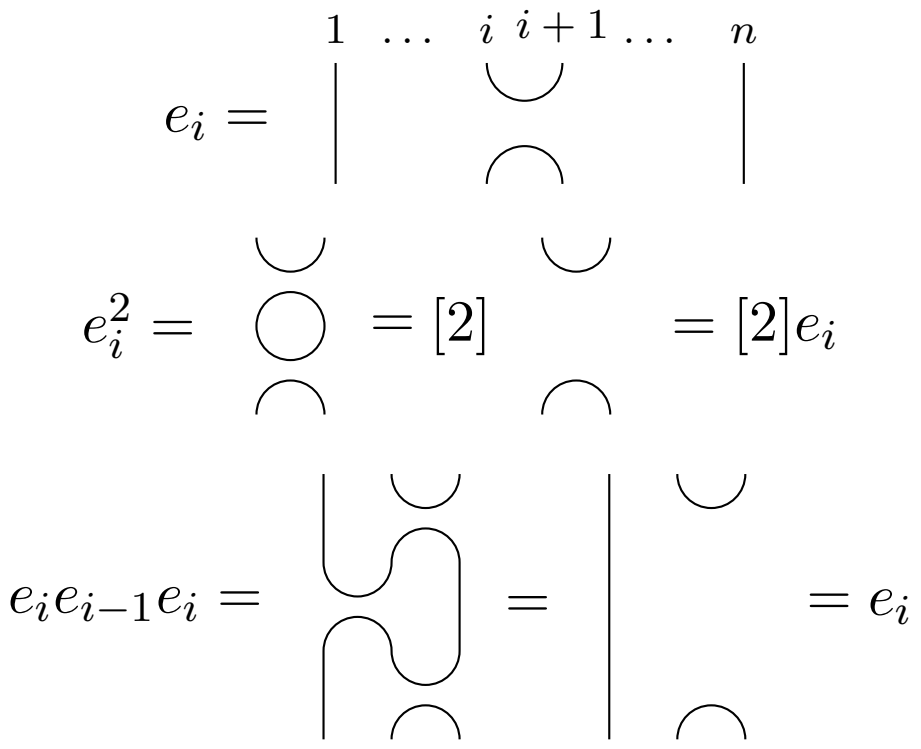

Each closed loop contributes a factor $q+q^{-1}=[2]_q$, where
\begin{align}
  [n]_q=\frac{q^n-q^{-n}}{q-q^{-1}}.
\end{align}
One may associate a number with a diagram by closing the strands,
for instance:
\begin{align}
  \operatorname{tr}(\mathbf{1}\otimes\mathbf{1})
  &=\operatorname{tr}
  \;
  \begin{tikzpicture}
     \draw (0,0)--(0,0.5);
     \draw (0.5,0)--(0.5,0.5);
  \end{tikzpicture}
   \; = \,
   \begin{tikzpicture}
     \draw (0,0)--(0,0.5);
     \draw (0.5,0)--(0.5,0.5);
     \draw[dashed] (0.5,0) arc (-90:90:0.25);
       \draw[dashed] (0,0) arc (270:90:0.25);
  \end{tikzpicture}
  \, =[2]_q^2,
   \qquad
  \operatorname{tr} e
  =\operatorname{tr}\,
   \begin{tikzpicture}
       \draw (0,0.5) arc (-180:0:0.2);
       \draw (0.4,0) arc (0:180:0.2);
   \end{tikzpicture}
   = \begin{tikzpicture}
       \draw (0,0.5) arc (-180:0:0.2);
       \draw (0.4,0) arc (0:180:0.2);
        \draw[dashed] (0.5,0) arc (-90:90:0.25);
       \draw[dashed] (0,0) arc (270:90:0.25);
   \end{tikzpicture}
   =[2]_q.
\end{align}

This defines the categorical trace, which should not be confused with the standard trace on vector spaces.
\paragraph{Jones-Wenzl Projectors}
A fundamental set of idempotents called Jones-Wenzl-Projectors, introduced in \cite{Jones1983,Wenzl1987}, are defined by the recursion relation:
\begin{align}
\label{joneswenzl}
    p_{n+1}=p_{n}\otimes \unit-\frac{[n]_q}{[n+1]_q}p_{n}e_np_n
\end{align}
with initial value $p_1=1$. These relations assume that $q$ is generic so that the quantum integers are non-vanishing. 
The categorical trace of $p_n$ can be shown to be $[n+1]$, using the above recursion. Note some helpful relations:
\begin{align*}
    p_je_i&=0 \quad i<j\\
    p_jp_i&=p_j \quad i<j
\end{align*}

\paragraph{Baxterization}
From this algebraic description one may obtain an $\check{R}$-matrix as follows. First we assume that $[2]_q\neq 0$, in which case $p_2$ and $e_1/[2]_q$ are orthogonal idempotent operators, and take a function $g(u)$ vanishing at $u=0$. Setting $q=e^{ix}$, the $R$-matrix
%
\begin{align}
\label{eq: TL R}
\check{R}(u)= g(x+u)\, p_2 + g(x-u)\, \frac{e}{[2]_q}
\end{align}
satisfies the braided YBE
\begin{align*}
    \check{R}_{12}(u-v)\check{R}_{23}(u)\check{R}_{12}(v)=\check{R}_{23}(v)\check{R}_{12}(u)\check{R}_{23}(u-v)
\end{align*}
for $g(u)$ satisfying the following functional relations
\begin{align}
    g(u+x)+g(u-x)&=[2]_q g(u),&& 
    g(u)g(x-v)-g(v)g(x-u)=g(x)g(u-v).
\end{align}
These relations are solved for instance by $g(u)= \sin(u)$.
\begin{remark}
\label{rem:R in terms of proj}
    The  $TL_n(q)$-$\check{R}$-matrix is a sum (weighted by functions in the spectral parameters) of the two orthogonal projectors $p_2$ and $\frac{e_1}{[2]_q}$.
\end{remark}

\paragraph{Schur-Weyl Duality}
 A further property of $TL_n(q)$ which we shall use is that it is the centraliser of
$U_q(\mathfrak{sl}_2)$ in its action on $(\CC^2)^{\ot n}$. Precisely, quantum Schur--Weyl duality
states that for generic $q$ the two commuting actions
\be
    U_q(\mathfrak{sl}_2)\ \curvearrowright\ (\CC^2)^{\ot n}\ \curvearrowleft\ TL_n(q)
\ee
generate each other's commutants, and that as a bimodule
\be
\label{eq:SchurWeyl}
    (\CC^2)^{\ot n}\;\cong\;\bigoplus_{j} V_j\ot W_j ,
\ee
where $V_j$ is the $U_q(\mathfrak{sl}_2)$-module of spin $j$ and $W_j$ the corresponding simple
$TL_n(q)$-module, the sum running over $j=\tfrac n2,\tfrac n2-1,\dots$. The Jones--Wenzl idempotent
$p_n$ is the projector onto the single top summand $j=n/2$. In
particular every $U_q(\mathfrak{sl}_2)$-invariant operator on $(\CC^2)^{\ot n}$ lies in $TL_n(q)$, so
that all the fused $\Rc$-matrices constructed below are automatically expressible in the generators
$e_i$. Consider here the Bratteli diagram, describing the decomposition of tensor products of $V=\mathbb{C}^2$ vector spaces, \cite{goodman2002idealstemperleyliebcategory}.

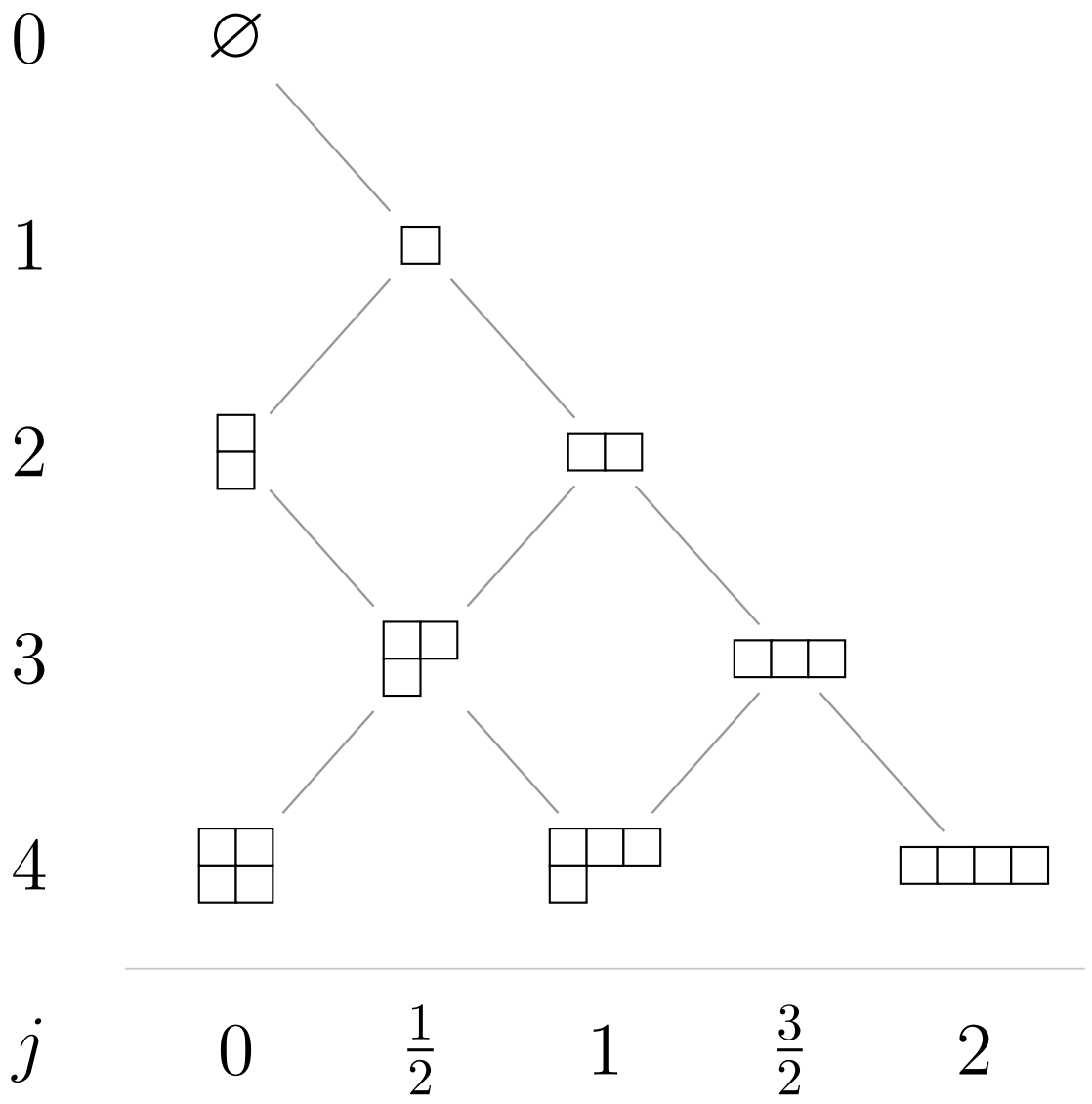
\begin{figure}[H]
    \centering
\begin{tikzpicture}[
  x=1cm, y=1cm,
  baseline=(current bounding box.center),
  branch/.style={draw=black!40,line width=0.45pt},
  young box/.style={draw=black,fill=white,line width=0.4pt},
  axis label/.style={font=\Large,inner sep=0pt}
]
  \def\cell{0.25}

  \def\YoungVertex#1#2#3#4#5{%
    \node[
      minimum width={#3*\cell cm},
      minimum height={#4*\cell cm},
      inner sep=0pt, outer sep=3pt
    ] (#1) at #2 {};
    \begin{scope}[shift={#2}]
      \foreach \rowlength [count=\row from 0] in {#5}{%
        \foreach \col in {1,...,\rowlength}{%
          \draw[young box]
            ({(\col-1-#3/2)*\cell},{(#4/2-\row)*\cell})
            rectangle ++(\cell,-\cell);
        }
      }
    \end{scope}
  }

  \node[font=\Large,inner sep=1pt,outer sep=3pt]
    (v0) at (0.00,5.60) {$\varnothing$};

  \YoungVertex{v1}{(1.25,4.20)}{1}{1}{1}

  \YoungVertex{v20}{(0.00,2.80)}{1}{2}{1,1}
  \YoungVertex{v21}{(2.50,2.80)}{2}{1}{2}

  \YoungVertex{v30}{(1.25,1.40)}{2}{2}{2,1}
  \YoungVertex{v31}{(3.75,1.40)}{3}{1}{3}

  \YoungVertex{v40}{(0.00,0.00)}{2}{2}{2,2}
  \YoungVertex{v41}{(2.50,0.00)}{3}{2}{3,1}
  \YoungVertex{v42}{(5.00,0.00)}{4}{1}{4}

  \foreach \from/\to in {
    v0/v1,
    v1/v20, v1/v21,
    v20/v30, v21/v30, v21/v31,
    v30/v40, v30/v41, v31/v41, v31/v42%
  }{
    \draw[branch] (\from) -- (\to);
  }

  \foreach \level/\height in {0/5.60,1/4.20,2/2.80,3/1.40,4/0.00}{
    \node[axis label] at (-1.40,\height) {$\level$};
  }

  \draw[black!22,line width=0.35pt] (-0.75,-0.70) -- (5.75,-0.70);
  \node[axis label] at (-1.40,-1.25) {$j$};
  \node[axis label] at (0.00,-1.25) {$0$};
  \node[axis label] at (1.25,-1.25) {$\frac{1}{2}$};
  \node[axis label] at (2.50,-1.25) {$1$};
  \node[axis label] at (3.75,-1.25) {$\frac{3}{2}$};
  \node[axis label] at (5.00,-1.25) {$2$};
\end{tikzpicture}
\caption{Bratteli Diagram, showing the decomposition of a tensor product of $n$ simple objects, into its possible decompositions.  }
    \label{fig:young diagrams}
\end{figure}
More generally we will consider the action of the $TL$ algebra on chains built from objects in a category. In such cases we will not have an action by $U_q(\mathfrak{sl}_2)$ on the system, but its Young diagrams are still useful organizational tools. In those cases the Young diagrams may be interpreted as follows: for every box we can associate a strand, a row of length $k$ is attached with $p_k$, while every column is capped with a Temperley-Lieb generator $e_i$.

We will call a spin chain a TL model whenever its local Hamiltonian density satisfies a TL algebra after appropriate normalizations. An integrable model is of TL type if its $R$ matrix is expressible in terms of $TL$ generators.

\paragraph{}  A spin chain model  is called a $TL_n(q)$ model if its Hamiltonian density $\mathcal{H}$ satisfies the $e_i$ relations. This leads in turn also to the $\check{R}$-matrix \eqref{eq: TL R}.

\subsection{Fusion of $R$-matrices}
Consider an integrable model with $R$-matrix $R$, acting on $V\otimes V\rightarrow V\otimes V$, solving the YBE. From \cite{Mezincescu_1992} it is known how to construct a new solution to the YBE acting on a larger space, using the fusion procedure. Here we briefly review the details of the fusion procedure for $R$-matrices. 

We assume that $R$ satisfies braiding unitarity :
\begin{equation}
    \check{R}(u) \check{R}(-u) = \rho(u) \, \unit,
\end{equation}
with $\rho(u)$ a meromorphic function.
As the $R$-matrix is invariant under normalisation as a solution to the YBE, we may without loss of generality always multiply it such that it has no poles. This condition is chosen so that $\check{R}(u)$ is invertible away from the zeros of $\rho(u)$, and it follows that the zeros of $\rho(u)$ are precisely the points at which either $\check{R}(u)$ or  $\check{R}(-u)$ drops in rank. For trigonometric models $\rho(u)$ will have an infinite number of zeros on the complex plane so it is useful to restrict the spectral parameter to a fundamental domain which is a strip on the complex plane. For simplicity we will consider the case where $\rho(u)$ has two zeros on this strip, which we can take to be at the points $\pm \,x\in \mathbb{C}^*$. Generically the number of zeros of $\rho(u)$ is even because the zeros come in pairs $\pm x$.  At a zero of $\rho(u)$, the $R$-matrix defines pairs of orthogonal operators $R(x)=\Pi$ and $R(-x)= \Bar{\Pi}=\unit-\Pi$.
\begin{equation}
    \check{R}(x) \check{R}(-x)\propto\Pi\,\Bar{\Pi}=0.
\end{equation}
From this data and under suitable assumptions we can define a fused $R$ matrix as follows:
\begin{prop}[Fusion]
\label{prop:fusion}
    Let $R$ be a difference form solution to the YBE, with a special point $x\in \mathbf{C}$ at which $R(x)=\Pi$ reduces to a projector $\Pi^2=\Pi$. Then one may define:
    \begin{align}
        \check{R}_{\langle 12 \rangle 3}(u)&= \Pi_{23} \check{R}_{12}(u+x) \check{R}_{23}(u)= \check{R}_{12}(u) \check{R}_{23}(u+x) \Pi_{12}\\
         \check{R}_{1\vev{23}}(u)&= \check{R}_{23}(u-x)\check{R}_{12}(u)\Pi_{23}
    \end{align}
    Which can be seen to solve the following YBE:
    \begin{align}
    \label{fused YBE}
        \check{R}_{\vev{23} 4}(u-v) \check{R}_{\vev{12} 3}(u) \check{R}_{34}(v)=  \check{R}_{12}(v)\check{R}_{\vev{23}4}(u) \check{R}_{\langle12\rangle 3}(u-v)
    \end{align}

Additionally the fused R-matrices satisfy braiding relations of the form:
\begin{align}
    \check{R}_{\vev{12}3}(u) \check{R}_{1\vev{23}}(-u)&= \rho(u) \rho(u+x)\,(\unit_1\otimes  \Pi_{23})\\
    \check{R}_{1\vev{23}}(-u) \check{R}_{\vev{12}3}(u) &=\rho(u) \rho(u+x)\, (\Pi_{12}\otimes \unit).
\end{align}

\end{prop}
\begin{proof}
    Consider the LHS of \eqref{fused YBE} and note the following properties:
    \begin{align}
        \Pi_{23} \check{R}_{12}(u)\check{R}_{23}(u-x)\overline{\Pi}_{12}&=0\\
         \Pi_{23} \check{R}_{12}(u)\check{R}_{23}(u-x)\Pi_{12}&=\Pi_{23} \check{R}_{12}(u)\check{R}_{23}(u-x)
    \end{align}
    Using these relations the result follows by successive applications of the YBE.
\end{proof}
\begin{corollary}
A fused $\check{R}$ may equivalently be defined using $\overline{\Pi}$, denote it $\check{R}_{[12]3}$.
\end{corollary}
\begin{proof}
    The proof is analogous to the one of proposition \ref{prop:fusion}, using $\overline{\Pi}=\unit-\Pi$. 
\end{proof}


Notice that  if there exists a point at which the new fused $R$-matrix becomes a projector itself, the same argument allows us to construct further fused $R$-matrices. The unit of the fused space may be non-trivial.

\paragraph{Diagrams}
 The fusion calculations may be done in terms of diagrams. Where we stack, in accordance with proposition \ref{prop:fusion}, the fused $\check{R}(x)$-matrix at the special point $x\in \mathbb{C}$, the fused $\check{R}$-matrix and finally a single $\check{R}$ on top of each other. Due to the Yang-Baxter equation, we may add a projector compatible with $\check{R}(x)$-fused on either side.

\begin{figure}[H]
    \centering
  \begin{tikzpicture}[
  scale=0.65,
  font=\small,
  line width=0.55pt,
  line cap=round, line join=round,
  baseline=(current bounding box.center),
  operator/.style={draw,fill=white},
  every node/.style={inner sep=1pt}
]
  \path[use as bounding box] (0.55,0) rectangle (25.75,8.00);

  \begin{scope}
  \draw (1.02,7.60) -- (1.02,6.55);
  \draw (1.48,7.60) -- (1.48,6.55);
  \draw (2.60,7.60) -- (2.60,4.80);
  \draw (4.00,7.60) .. controls (4.00,6.25) and (3.98,5.25)
                            .. (3.90,4.65);

  \draw (1.02,5.65) .. controls (0.85,4.70) and (0.58,3.00)
                            .. (1.15,2.23);
  \draw (1.48,5.65) .. controls (1.65,5.25) and (1.82,4.95)
                            .. (2.00,4.58);

  \draw (2.10,3.60) .. controls (2.07,3.10) and (1.75,2.95)
                            .. (1.75,2.40);
  \draw (3.25,3.48) .. controls (3.28,2.90) and (3.25,2.70)
                            .. (3.25,2.20);

  \draw (4.05,3.67) .. controls (4.90,3.10) and (4.85,2.20)
                            .. (4.85,0.25);
  \draw (1.22,1.35) -- (1.22,0.25);
  \draw (3.15,1.35) -- (3.15,0.25);

  \draw (9.00,7.60) -- (9.00,6.75);
  \draw (10.80,7.60) -- (10.80,6.75);
  \draw (7.30,7.60) .. controls (7.25,6.30) and (7.10,4.55)
                            .. (7.95,4.08);

  \draw (9.00,5.60) .. controls (9.03,5.05) and (8.72,4.80)
                            .. (8.72,4.25);
  \draw (10.70,5.60) .. controls (10.75,4.90) and (10.40,4.35)
                             .. (10.00,4.05);

  \draw (11.10,5.80) .. controls (11.40,4.60) and (11.52,3.50)
                             .. (11.53,2.30);
  \draw (10.00,3.10) .. controls (10.35,2.85) and (10.70,2.55)
                             .. (11.05,2.28);

  \draw (8.15,2.98) -- (8.15,0.40);
  \draw (9.70,2.98) -- (9.70,0.40);
  \draw (11.05,1.42) -- (11.05,0.40);
  \draw (11.55,1.42) -- (11.55,0.40);

  \draw[operator] (1.25,6.10) ellipse (0.58cm and 0.52cm);
  \draw[operator] (2.95,4.15) ellipse (1.42cm and 0.78cm);
  \draw[operator] (2.20,1.75) ellipse (1.50cm and 0.78cm);
  \draw[operator] (9.90,6.20) ellipse (1.50cm and 0.78cm);
  \draw[operator] (8.95,3.60) ellipse (1.42cm and 0.78cm);
  \draw[operator] (11.30,1.85) ellipse (0.58cm and 0.52cm);
  \draw[operator] (2.95,7.60) ellipse (1.65cm and 0.28cm);
  \draw[operator] (9.60,0.40) ellipse (1.65cm and 0.28cm);

  \node at (1.25,6.10) {$\check{R}$};
  \node at (2.95,4.15) {$\check{R}$-fused};
  \node at (2.20,1.75) {$\check{R}(x)$-fused};
  \node at (9.90,6.20) {$\check{R}(x)$-fused};
  \node at (8.95,3.60) {$\check{R}$-fused};
  \node at (11.30,1.85) {$\check{R}$};
  \node at (2.95,7.60) {Projector};
  \node at (9.60,0.40) {Projector};

  \node at (3.25,6.05) {$\cdots$};
  \node at (3.25,5.68) {$n-1$};
  \node at (2.55,3.14) {$\cdots$};
  \node at (2.55,2.82) {$n-1$};
  \node at (2.18,0.76) {$\cdots$};
  \node at (2.18,0.42) {$n$};
  \node at (9.90,7.40) {$n$};
  \node at (9.90,7.06) {$\cdots$};
  \node at (9.65,5.10) {$\cdots$};
  \node at (9.65,4.73) {$n-1$};
  \node at (8.95,1.40) {$\cdots$};
  \node at (8.95,1.05) {$n$};
  \node[font=\large] at (5.85,3.95) {$=$};
  \end{scope}

  \node[font=\large] at (13.15,3.95) {$=$};

  \begin{scope}[shift={(13.70,0)}]
  \draw (1.02,7.60) -- (1.02,6.55);
  \draw (1.48,7.60) -- (1.48,6.55);
  \draw (2.60,7.60) -- (2.60,4.80);
  \draw (4.00,7.60) .. controls (4.00,6.25) and (3.98,5.25)
                            .. (3.90,4.65);

  \draw (1.02,5.65) .. controls (0.85,4.70) and (0.58,3.00)
                            .. (1.15,2.23);
  \draw (1.48,5.65) .. controls (1.65,5.25) and (1.82,4.95)
                            .. (2.00,4.58);

  \draw (2.10,3.60) .. controls (2.07,3.10) and (1.75,2.95)
                            .. (1.75,2.40);
  \draw (3.25,3.48) .. controls (3.28,2.90) and (3.25,2.70)
                            .. (3.25,2.20);

  \draw (4.05,3.67) .. controls (4.90,3.10) and (4.85,2.20)
                            .. (4.85,0.25);
  \draw (1.22,1.35) -- (1.22,0.25);
  \draw (3.15,1.35) -- (3.15,0.25);

  \draw (9.00,7.60) -- (9.00,6.75);
  \draw (10.80,7.60) -- (10.80,6.75);
  \draw (7.30,7.60) .. controls (7.25,6.30) and (7.10,4.55)
                            .. (7.95,4.08);

  \draw (9.00,5.60) .. controls (9.03,5.05) and (8.72,4.80)
                            .. (8.72,4.25);
  \draw (10.70,5.60) .. controls (10.75,4.90) and (10.40,4.35)
                             .. (10.00,4.05);

  \draw (11.10,5.80) .. controls (11.40,4.60) and (11.52,3.50)
                             .. (11.53,2.30);
  \draw (10.00,3.10) .. controls (10.35,2.85) and (10.70,2.55)
                             .. (11.05,2.28);

  \draw (8.15,2.98) -- (8.15,0.40);
  \draw (9.70,2.98) -- (9.70,0.40);
  \draw (11.05,1.42) -- (11.05,0.40);
  \draw (11.55,1.42) -- (11.55,0.40);

  \draw[operator] (1.25,6.10) ellipse (0.58cm and 0.52cm);
  \draw[operator] (2.95,4.15) ellipse (1.42cm and 0.78cm);
  \draw[operator] (2.20,1.75) ellipse (1.50cm and 0.78cm);
  \draw[operator] (9.90,6.20) ellipse (1.50cm and 0.78cm);
  \draw[operator] (8.95,3.60) ellipse (1.42cm and 0.78cm);
  \draw[operator] (11.30,1.85) ellipse (0.58cm and 0.52cm);

  \node at (1.25,6.10) {$\check{R}$};
  \node at (2.95,4.15) {$\check{R}$-fused};
  \node at (2.20,1.75) {$\check{R}(x)$-fused};
  \node at (9.90,6.20) {$\check{R}(x)$-fused};
  \node at (8.95,3.60) {$\check{R}$-fused};
  \node at (11.30,1.85) {$\check{R}$};

  \node at (3.25,6.05) {$\cdots$};
  \node at (3.25,5.68) {$n-1$};
  \node at (2.55,3.14) {$\cdots$};
  \node at (2.55,2.82) {$n-1$};
  \node at (2.18,0.76) {$\cdots$};
  \node at (2.18,0.42) {$n$};
  \node at (9.90,7.40) {$n$};
  \node at (9.90,7.06) {$\cdots$};
  \node at (9.65,5.10) {$\cdots$};
  \node at (9.65,4.73) {$n-1$};
  \node at (8.95,1.40) {$\cdots$};
  \node at (8.95,1.05) {$n$};
  \node[font=\large] at (5.85,3.95) {$=$};
  \end{scope}
\end{tikzpicture}

    \caption{Diagrammatic Representation of the fusion procedure. Where $x\in \mathbb{C}$ is a special point at which $\check{R}(x)$ reduces to an irreducible component.}
    \label{fig:diagram fusion procedure}
\end{figure}
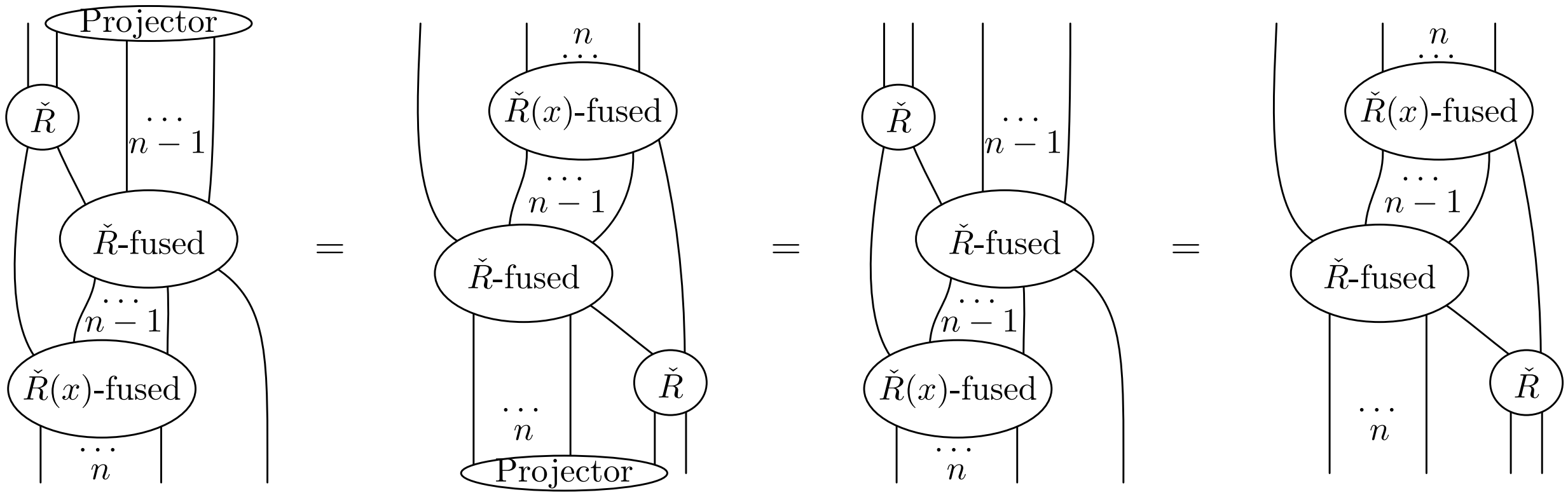

In this paper we concern ourselves with the above case. However, the fusion procedure can be generalised to include cases where the $R$-matrix is not of difference form or when it cannot be written as a sum of projectors, see \cite{Beisert:2015msa}. 

\subsection{Fusion Categories}
A generalization of the above introduced Schur-Weyl duality comes from  category theory. 
In category theory, a \textit{fusion category} is defined as a monoidal category, which is 
\begin{itemize}
\item \textbf{rigid}, granting left and right duals to all its objects,
    \item  \textbf{$\mathbb{C}$-linear}, meaning its morphisms $Hom(\tau,\tau)$ form a $\mathbb{C}$-vector space,
    \item \textbf{semi-simple}, meaning its objects can be expressed as 
    sums over finitely many simple  objects.
\end{itemize}
For a detailed definition see \cite{etingof2017fusioncategories,BakalovKirillov2001} and for some physical motivation consider \cite{ramonawolf,Trebst_2008,beer2018categoriesanyonstravelogue}.
Here we will understand a fusion category over $\mathbb{C}$ to be a set of $n$ simple objects $\{\tau_1,\tau_2,\dots, \tau_n\}$ following a \textit{fusion rule} $\tau_i \otimes \tau_j = \sum_{k=1}^n N_k^{ij} \tau_k$, with multiplicity $N_k^{ij}\in \mathbf{N}$.
The property \textit{rigid} mentioned above will turn out to be very important for our purposes, as it demands the existence of a dual $\tau^*\in \mathcal{C}$  for all objects $\tau\in \mathcal{C}$.
The dual tells us that there are morphisms: 
\begin{align*}
    ev_\tau:\tau^*\otimes \tau \rightarrow 1\\
    coev_\tau : 1 \rightarrow \tau\otimes \tau^*
\end{align*}
which behave appropriately under composition, and which is understood diagrammatically as a simple line:
\tikzset{
  morphism/.style={draw, rounded corners=3pt, fill=gray!25,
    minimum width=1.25cm, minimum height=0.7cm, inner sep=2pt},
  diagram/.style={baseline={([yshift=-0.5ex]current bounding box.center)},
    line width=0.5pt},
  lbl/.style={inner sep=1.5pt},
}
\[
\begin{tikzpicture}[diagram]
  \node[morphism] (f) {$\mathsf{ev}_X$};
  \draw ([xshift=-0.35cm]f.south) -- ++(0,-0.8) node[lbl, anchor=south east] {$X^*$};
  \draw ([xshift= 0.35cm]f.south) -- ++(0,-0.8) node[lbl, anchor=south west] {$X$};
\end{tikzpicture}
\;=\;
\begin{tikzpicture}[diagram]
  \draw (0,0) node[lbl, anchor=east, yshift=-4pt] {$X^*$}
        arc[start angle=180, end angle=0, radius=0.6cm]
        node[lbl, anchor=west, yshift=-4pt] {$X$};
\end{tikzpicture}
\qquad\qquad
\begin{tikzpicture}[diagram]
  \node[morphism] (f) {$\mathsf{coev}_X$};
  \draw ([xshift=-0.35cm]f.north) -- ++(0,0.8)
        node[lbl, anchor=north east] {$X$};
  \draw ([xshift= 0.35cm]f.north) -- ++(0,0.8)
        node[lbl, anchor=north west] {$X^*$};
\end{tikzpicture}
\;=\;
\begin{tikzpicture}[diagram]
  \draw (0,0) node[lbl, anchor=east, yshift=4pt] {$X$}
        arc[start angle=180, end angle=360, radius=0.6cm]
        node[lbl, anchor=west, yshift=4pt] {$X^*$};
\end{tikzpicture}
\]
\paragraph{$\mathcal{F}$-symbols} Consider a number $N$ of such simple objects on a line. Then the causal order in which they fuse, from left to right, defines a basis for our system.
 Changing the fusion order is somewhat the same as a change of basis. The consistency rule for such a change of basis is given in terms of the $\mathcal{F}$-symbols:
\begin{center}
\begin{tikzpicture}
    \draw[black, thick] (0,0) -- (2,0) node[anchor=north](0,0) {$c$};
    \draw[black, thick] node[anchor=north](2,0) {$a$};
    \draw[black, thick] (0,0) -- (1,0) node[anchor=north](1,0) {$b$};
    \draw[black, thick] (0.7,0) -- (0.7,1)node[anchor=south](0.7,1) {$d$};
    \draw[black, thick] (1.4,0) -- (1.4,1) node[anchor=south](1.4,1) {$e$};

\node at (2.5,0.5) {$=$};
  \node at (4,0.4) {$\displaystyle\sum_{\Tilde{b}} (\mathcal{F}^{ade}_c)_{b,\Tilde{b}} $};

    \draw[black, thick] (5,0) -- (7,0) node[anchor=north](7,0) {$c$};
     \draw[black, thick] (7,0) -- (5,0) node[anchor=north](7,0) {$a$};
     \draw[black, thick] (6,0) -- (6,0.7)node[anchor=north west](6,0.5) {$\Tilde{b}$};
    \draw[black, thick] (6,0.7) -- (5.2,1) node[anchor=south](5,1) {$d$};
    \draw[black, thick] (6,0.7) -- (6.8,1) node[anchor=south](7,1) {$e$};
    
\end{tikzpicture}

\end{center}
with $\mathcal{F}\in \mathbf{C}$. 
These $\mathcal{F}$-symbols encode a lot of information about the fusion category. One can find them using a kind of associativity rule for the $\mathcal{F}$-symbols, the pentagon equation,
\begin{align}
\label{pentagon}
  ( \mathcal{F}^{abr}_u )_{ps}(\mathcal{F}_u^{pcd})_{qr}=\sum_{t} (\mathcal{F}^{bcd}_s)_{tr}(\mathcal{F}_u^{atd})_{qs}(\mathcal{F}_q^{abc})_{pt}
\end{align}
which  can be better understood in figure \ref{fig:pentagon}.
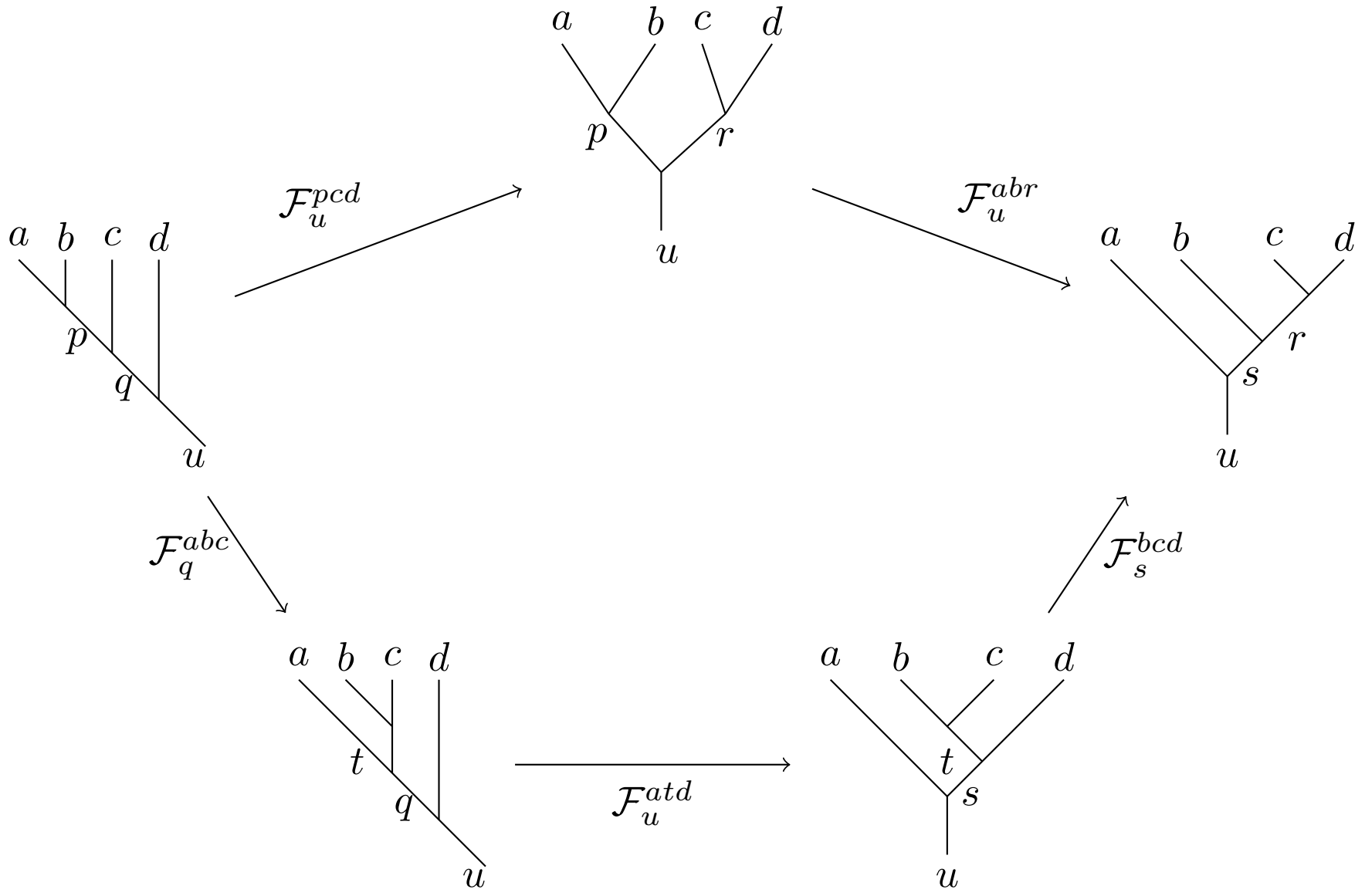
\begin{figure}[H]
    \centering
    \begin{tikzpicture}[scale=1.2, every node/.style={font=\small}]
  \node (A) at (-4,0) {
    \begin{tikzpicture}[baseline=(current bounding box.center)]
      \node (a) at (0,0.2) {$a$};
      \node (b)  at (0.4,0.2) {$b$};
      \node (c) at (0.8,0.2) {$c$};
      \node (d) at (1.2,0.2) {$d$};

       \node (u) at (1.5,-1.7) {$u$};
      \node (p) at (0.5,-0.7) {$p$};
      \node (q) at (0.9,-1.1) {$q$};
      
      \draw (1.6,-1.6) -- (0,0);
      \draw (0.4,-0.4) -- (0.4,0);
      \draw (0.8,-0.8) -- (0.8,0);
      \draw (1.2,-1.2) -- (1.2,0);

    \end{tikzpicture}
  };

  \node (B) at (0,1.5) {
    \begin{tikzpicture}[baseline=(current bounding box.center)]
      \node at (-1.6,1.8) {$a$};
      \node at (-0.8,1.8) {$b$};
      \node at (-0.4,1.8) {$c$};
      \node at (0.2,1.8) {$d$};
      
      \draw (-1.6,1.6) -- (-1.2,1.0);
      \draw (-0.8,1.6) -- (-1.2,1.0);
      
      \draw (-0.4,1.6) -- (-0.2,1.0);
      \draw (0.2,1.6) -- (-0.2,1.0);
      
      \draw (-1.2,1.0) -- (-0.75,0.5);
      \draw (-0.2,1.0) -- (-0.75,0.5);
      \draw (-0.75,0.5) -- (-0.75,0.0);
      
      \node at (-1.3,0.8) {$p$};
      \node at (-0.2,0.8) {$r$};
      \node at (-0.7,-0.2) {$u$};
    \end{tikzpicture}
  };

  \node (C) at (4,0) {
    \begin{tikzpicture}[baseline=(current bounding box.center)]
       \node (a) at (0,0.2) {$a$};
      \node (b)  at (0.6,0.2) {$b$};
      \node (c) at (1.4,0.2) {$c$};
      \node (d) at (2,0.2) {$d$};

       \node (u) at (1,-1.7) {$u$};
      \node (p) at (1.6,-0.7) {$r$};
      \node (q) at (1.2,-1) {$s$};
      
      \draw (0,0) -- (1,-1);
      \draw (0.6,0) -- (1.3,-0.7);
      \draw (1.4,0) -- (1.7,-0.3);
      \draw (1,-1) -- (2,0);
      \draw (1,-1)-- (1,-1.5);
    \end{tikzpicture}
  };

  \node (D) at (2,-3) {
    \begin{tikzpicture}[baseline=(current bounding box.center)]
       \node (a) at (0,0.2) {$a$};
      \node (b)  at (0.6,0.2) {$b$};
      \node (c) at (1.4,0.2) {$c$};
      \node (d) at (2,0.2) {$d$};

       \node (u) at (1,-1.7) {$u$};
      \node (p) at (1,-0.7) {$t$};
      \node (q) at (1.2,-1) {$s$};
      
      \draw (0,0) -- (1,-1);
      \draw (0.6,0) -- (1.3,-0.7);
      \draw (1.4,0) -- (1,-0.4);
      \draw (1,-1) -- (2,0);
      \draw (1,-1)-- (1,-1.5);
    \end{tikzpicture}
  };

  \node (E) at (-2,-3) {
    \begin{tikzpicture}[baseline=(current bounding box.center)]
     \node (a) at (0,0.2) {$a$};
      \node (b)  at (0.4,0.2) {$b$};
      \node (c) at (0.8,0.2) {$c$};
      \node (d) at (1.2,0.2) {$d$};

       \node (u) at (1.5,-1.7) {$u$};
      \node (p) at (0.5,-0.7) {$t$};
      \node (q) at (0.9,-1.1) {$q$};
      
      \draw (1.6,-1.6) -- (0,0);
      \draw (0.8,-0.4) -- (0.4,0);
      \draw (0.8,-0.8) -- (0.8,0);
      \draw (1.2,-1.2) -- (1.2,0);
    \end{tikzpicture}
  };

  \draw[->] (A) -- node[above left] {$\mathcal{F}_u^{pcd}$} (B);
  \draw[->] (B) -- node[above right] {$\mathcal{F}_u^{abr}$} (C);
  \draw[->] (D) -- node[right] {$\mathcal{F}_s^{bcd}$} (C);
  \draw[->] (E) -- node[below] {$\mathcal{F}_u^{atd}$} (D);
  \draw[->] (A) -- node[left] {$\mathcal{F}_q^{abc}$} (E);

\end{tikzpicture}
    \caption{Pentagon equation}
    \label{fig:pentagon}
\end{figure}
Solving this equation is no small feat. For a category with $n$ simple objects, there are $n^6$ different $\mathcal{F}$-symbols, amounting to $n^9$ pentagon equations. 
In order for $\mathcal{F}$ to be a physical operator we need it to be unitary.  
Therefore, one demands: $((\mathcal{F}^{ade}_c)_{b\Tilde{b}})^{-1} = ((\mathcal{F}^{ade}_c)_{b\Tilde{b}})^{\dag}=(\mathcal{F}^{ade}_c)^{*}_{\Tilde{b}b} $.

\paragraph{Projectors}
 Having a basis and a change of basis, we can define a Hamiltonian on this space. Generally the Hamiltonian can be a linear combination of projectors into each of the allowed fusion channels. The simplest class of such Hamiltonians are nearest neighbor projectors.  In order to express such operators in the fusion tree basis, we change into a basis where the projectors act diagonally, and then change the result back into the original basis.
 
\begin{center}
    
\begin{tikzpicture}
    \draw[black, thick] (0,0) -- (2,0) node[anchor=north](0,0) {$x_3$};
    \draw[black, thick] node[anchor=north](2,0) {$x_1$};
    \draw[black, thick] (0,0) -- (1,0) node[anchor=north](1,0) {$x_2$};
    \draw[black, thick] (0.7,0) -- (0.7,1)node[anchor=south](0.7,1) {$\tau$};
    \draw[black, thick] (1.4,0) -- (1.4,1) node[anchor=south](1.4,1) {$\tau$};
\node at (2.5,0.5) {$\longrightarrow$};
  
    \draw[black, thick] (3,0) -- (5,0) node[anchor=north](5,0) {$x_3$};
     \draw[black, thick] (5,0) -- (3,0) node[anchor=north](5,0) {$x_1$};
     \draw[black, thick] (4,0) -- (4,0.7)node[anchor=north west](4,0.5) {$j$};
    \draw[black, thick] (4,0.7) -- (3.2,1) node[anchor=south](3,1) {$\tau$};
    \draw[black, thick] (4,0.7) -- (4.8,1) node[anchor=south](5,1) {$\tau$};
    
    \node at (5.5,0.5) {$\longrightarrow$};
  
   \draw[black, thick] (6,0) -- (8,0) node[anchor=north](6,0) {$x_3$};
    \draw[black, thick] (8,0) -- (6,0) node[anchor=north](8,0) {$x_1$};
    \draw[black, thick] (6,0) -- (7,0) node[anchor=north](7,0) {$\Tilde{x}_2$};
    \draw[black, thick] (6.7,0) -- (6.7,1)node[anchor=south](6.7,1) {$\tau$};
    \draw[black, thick] (7.4,0) -- (7.4,1) node[anchor=south](7.4,1) {$\tau$};
\end{tikzpicture}
\end{center}
A local Hamiltonian density is then chosen to be proportional to a particular channel projector operator $\Pi_{\tau \tau}^j$, or as a linear combination of channel projectors. 
    \begin{align}\label{eq:projfusion}
    P^j_{\tau\tau} | x_1, x_2, x_3 \rangle = \sum_{\Tilde{x}_2}(\mathcal{F}_{x_3}^{x_1 \tau \tau})^{*}_{\Tilde{x}_2 j}(\mathcal{F}^{x_1 \tau \tau}_{x_3})_{x_2 j} | x_1, \Tilde{x}_2, x_3 \rangle
\end{align}
%
These projectors were used for example to define anyonic spin chains, such as the Golden chain \cite{Feiguin:2006ydp}. For a recent review, see \cite{blakeney2026constrainedintegrabilityanyonicchains} and references therein.
 
\begin{example}[Fusion category - $SU(2)_{2k+1}$]
    The simplest family of fusion categories is $SU(2)_{2k+1}$ for integer $k$.
    The fusion rules for $SU(2)_3$ are summarized in the following table:
\begin{table}[H]
\centering
\renewcommand{\arraystretch}{1.5}
\begin{tabular}{c|cccc}
$\otimes$ & $0$ & $\tfrac{1}{2}$ & $1$ & $\tfrac{3}{2}$ \\[4pt]
\hline
$0$ & $0$ & $\tfrac{1}{2}$ & $1$ & $\tfrac{3}{2}$ \\[4pt]
$\tfrac{1}{2}$ & $\tfrac{1}{2}$ & $0\oplus 1$ & $\tfrac{1}{2}\oplus\tfrac{3}{2}$ & $1$ \\[4pt]
$1$ & $1$ & $\tfrac{1}{2}\oplus\tfrac{3}{2}$ & $0\oplus 1$ & $\tfrac{1}{2}$ \\[4pt]
$\tfrac{3}{2}$ & $\tfrac{3}{2}$ & $1$ & $\tfrac{1}{2}$ & $0$
\end{tabular}
\caption{Fusion rules of $\mathrm{SU}(2)_3$.}
\label{tab:su2_3_fusion}
\end{table}

\end{example}
\begin{example}[Fibonacci Category]
The Fibonacci fusion category consists of two simple objects $\boldsymbol{1}, \tau$ with the fusion rules:
\begin{table}[H]
\centering
\renewcommand{\arraystretch}{1.5}
\begin{tabular}{c|cc}
$\otimes$ & $\boldsymbol{1}$ &$ \tau $\\[4pt]
\hline
$\boldsymbol{1}$ & $\boldsymbol{1}$ & $\tau$  \\[4pt]
$\tau$ & $\tau$ & $\boldsymbol{1}\oplus \tau$ 
\end{tabular}
\caption{Fusion rules of $Fib$.}
\label{tab:su2_3_fusion}
\end{table}
It is isomorphic to $PSU(2)_3= SU(2)_3/\mathbb{Z}_2$.
\end{example}
\noindent The spin-chain built from the Fibonacci category is called the \textit{Golden Chain} \cite{Feiguin:2006ydp}. 

\paragraph{Temperley-Lieb models from Fusion Categories}

Recently, it was shown that anyonic chains naturally give rise to integrable models related to Temperley-Lieb algebras
 \cite{Blakeney:2025ext, blakeney2026constrainedintegrabilityanyonicchains}.
Consider the anyonic chain obtained by fusing several copies of an object $\tau$ from a fusion category in which you define the Hilbert space of states by fusion paths allowed by the fusion rules.
 \begin{center}
  \begin{tikzpicture}
    \draw[black, thick] node[anchor=east](-1,0) {$|x_1,\ldots,x_L\rangle ~ = ~ $};
    \draw[black, thick] (0,0) -- (3.5,0) node[anchor=north](0,0) {$x_L$}; 
    \draw[black, thick] node[anchor=north](2,0) {$x_1$};
    \draw[black, thick] (0,0) -- (1,0) node[anchor=north](1,0) {$x_2$};
    \draw[black, thick] (0,0) -- (2.1,0) node[anchor=north](1,0) {$\ldots$};
    \draw[black, thick] (0.7,0) -- (0.7,1)node[anchor=south](0.7,1) {$\tau$};
    \draw[black, thick] (1.4,0) -- (1.4,1) node[anchor=south](1.4,1) {$\tau$};
    \draw[black, thick] (2.8,0) -- (2.8,1) node[anchor=south](2.1,1) {$\tau$};
\end{tikzpicture}
\end{center}
Suppose the fusion rules are such that $\tau \otimes \tau =a \oplus \ldots$ contains an invertible element $a$, then the projector $P^a_{\tau\tau}$ from \eqref{eq:projfusion} satisfies the Temperley-Lieb algebra and defines an integrable Hamiltonian.

\section{Fusion for standard TL Models}\label{sec:TL-fusion}
\label{subsec:TL fusion}

Let us now carefully determine all the $R$-matrices that can be obtained by fusing along one of the channels of a TL model. From the form of the $R$-matrix \eqref{eq: TL R}, we see that at the fundamental level there are two different choices to be made. 
\begin{figure}[H]
    \centering
    \scalebox{0.75}{\begin{tikzpicture}[
  x=1cm, y=1cm,
  baseline=(current bounding box.center),
  branch/.style={draw=black!40,line width=0.45pt},
  fused vertex/.style={font=\large,inner sep=3pt,outer sep=2pt},
  axis label/.style={font=\Large,inner sep=0pt}
]
  \node[fused vertex] (v0) at (0,2.8) {$\mathrm{id}$};

  \node[fused vertex] (v1) at (1.25,1.4) {$\check{R}$};

  \node[fused vertex] (v20) at (0,0) {$\mathrm{id}$};
  \node[fused vertex] (v21) at (2.5,0)
    {$\check{R}_{\langle 12\rangle 3}$};

  \foreach \from/\to in {v0/v1,v1/v20,v1/v21}{
    \draw[branch] (\from) -- (\to);
  }

  \foreach \level/\height in {0/2.8,1/1.4,2/0}{
    \node[axis label] at (-1.4,\height) {$\level$};
  }

  \draw[black!22,line width=0.35pt] (-0.75,-0.7) -- (3.25,-0.7);
  \node[axis label] at (-1.4,-1.25) {$j$};
  \node[axis label] at (0,-1.25)    {$0$};
  \node[axis label] at (1.25,-1.25) {$\frac{1}{2}$};
  \node[axis label] at (2.5,-1.25)  {$1$};
\end{tikzpicture}}
    \caption{Two choices of fusion for $\check{R}$}
    \label{fig:first fusion diagram sym and antisym}
\end{figure}
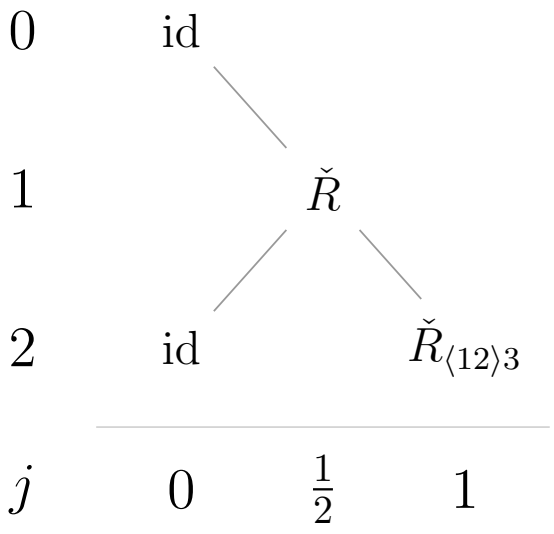

\begin{example}[Triplet Fusion]
     Let $\check{R}(u)$ be the $TL_n(q)$ solution to the YBE, with $\check{R}(x)=p_2$. Then the first symmetrically fused $\check{R}$-matrix is given by:
     \begin{align}
         \check{R}_{\langle 12 \rangle 3}(u)&= \frac{1}{\sin(x+u)}\check{R}_{12}(u)\check{R}_{23}(u+x)\,(p_2\otimes \unit)\\
         &=\sin(2 x+u)\,p_3 - \sin(x-u)\,\frac{[2]}{[3]} (\unit\otimes p_2) 
        e_1 e_2( p_2\otimes\unit) \label{eq:Rtriplet}
     \end{align}
     which reduces to the projector $p_3$ at $u=x$ and to its complementary intertwiner $\propto (1\otimes p_2)e_1 e_2(p_2
     \otimes \unit)$ at $u=-2x$.\footnote{Note that here we are using a different normalization convention for the fused $R$-matrices from the conventions in sec. 2.3. These normalizations here are chosen to simplify the explicit form of the fused $R$-matrices. }
\end{example}
Here we chose the normalization such that $\check{R}_{\vev{12}3}$ does not have any overall multiplicative factors with additional zeros.
We may draw the above example as:
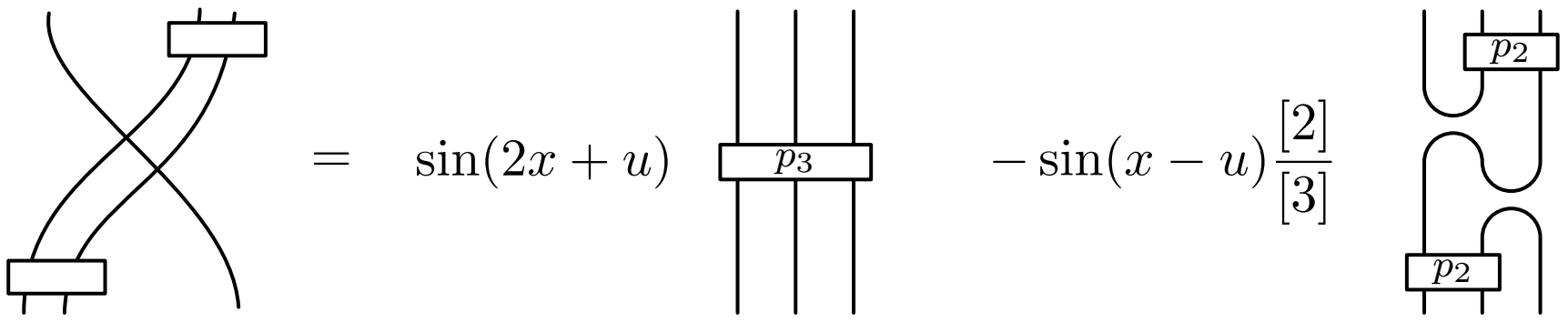
\begin{figure}[H]
    \centering
    \begin{tikzpicture}[
    x=0.80pt,y=0.80pt,
    xscale=0.5,yscale=-0.5,
    line width=0.75pt,
    line cap=round,line join=round
]

\draw (111,369) .. controls (111,290) and (200,279) .. (202,212);
\draw (132,369) .. controls (134,305) and (209,306) .. (220,214);

\draw[fill=white,fill opacity=1]
    (186,219) -- (236,219) -- (236,236) -- (186,236) -- cycle;
\draw[fill=white,fill opacity=1]
    (103,342) -- (153,342) -- (153,359) -- (103,359) -- cycle;

\draw (124,214) .. controls (117,256) and (218,306) .. (222,366);

\node at (270,291) {$=$};

\node at (380,291) {$\sin(2x+u)$};

\begin{scope}[shift={(480,369)},xscale=30,yscale=-30]
    \foreach \x in {0,1,2} {
        \draw (\x,0) -- (\x,5.2);
    }
    \draw[fill=white] (-0.3,2.3) rectangle (2.3,2.9);
    \node[inner sep=0pt] at (1,2.6) {$\scriptstyle p_3$};
\end{scope}

\node at (700,291)
    {$\displaystyle-\sin(x-u)\frac{[2]}{[3]}$};

\begin{scope}[shift={(835,369)},xscale=30,yscale=-30]

    \draw (1,1.0) -- (1,1.3)
        arc (180:0:0.5)
        -- (2,0);

    \draw (0,1.0) -- (0,2.6)
        arc (180:0:0.5)
        arc (180:360:0.5)
        -- (2,4.2);

    \draw (1,4.2) -- (1,3.9)
        arc (0:-180:0.5)
        -- (0,5.2);

    \foreach \x in {0,1} {
        \draw (\x,0) -- (\x,0.4);
    }
    \foreach \x in {1,2} {
        \draw (\x,4.8) -- (\x,5.2);
    }

    \draw[fill=white] (-0.3,0.4) rectangle (1.3,1.0);
    \draw[fill=white] (0.7,4.2) rectangle (2.3,4.8);
    \node[inner sep=0pt] at (0.5,0.7) {$\scriptstyle p_2$};
    \node[inner sep=0pt] at (1.5,4.5) {$\scriptstyle p_2$};
\end{scope}

\end{tikzpicture}
    \caption{Diagrammatic fused $\check{R}_{\langle 12\rangle 3}$}
    \label{fig:fused R}
\end{figure}
In figure \ref{fig:fused R} the Jones-Wenzl projectors are abbreviated by a rectangle.
The way to draw the TL generators was shown in \ref{par:TL diag}. 
The other option is to fuse along the complement. 
\begin{example}[First Anti-symmetric Fusion]
\label{antisymetric example 1}
     Let $\check{R}(u)$ be the $TL_n(q)$ solution to the YBE, with $\check{R}(-x)=e_1$. Then:
     \begin{align}
         \check{R}_{\bold[ 12] 3}&=  e_2 \check{R}_{12}(u)\check{R}_{23}(u+x)e_1= f(u) e_2e_1\label{eq:Rsinglet}
     \end{align}
     this acts as an identity on the anti-symmetrically fused space.
\end{example}
\begin{figure}[H]
    \centering
   \begin{tikzpicture}[
  x=0.8cm, y=0.8cm,
  line width=0.75pt,
  line cap=round, line join=round,
  baseline=(current bounding box.center)
]

  \begin{scope}
    \draw (0,2.60) -- (1.90,0);

    \draw (0.125,0) -- (1.15,2.05)
      .. controls (1.25,2.25) and (1.55,2.10) .. (1.45,1.90)
      -- (0.50,0);

    \draw (1.35,2.60)
      .. controls (1.35,2.10) and (1.80,2.10) .. (1.80,2.60);
  \end{scope}

  \begin{scope}[shift={(2.90,0)}]
    \draw (0,2.60) -- (1.90,0);

    \draw (1.425,2.60) -- (0.45,0.65)
      .. controls (0.35,0.45) and (0.65,0.30) .. (0.75,0.50)
      -- (1.80,2.60);

    \draw (0.10,0)
      .. controls (0.10,0.45) and (0.55,0.45) .. (0.55,0);
  \end{scope}

  \begin{scope}[shift={(5.80,0)}]
    \draw (0,2.60) -- (1.90,0);

    \draw (0.45,0.65) -- (1.15,2.05)
      .. controls (1.25,2.25) and (1.55,2.10) .. (1.45,1.90)
      -- (0.75,0.50)
      .. controls (0.65,0.30) and (0.35,0.45) .. (0.45,0.65)
      -- cycle;

    \draw (1.35,2.60)
      .. controls (1.35,2.10) and (1.80,2.10) .. (1.80,2.60);
    \draw (0.10,0)
      .. controls (0.10,0.45) and (0.55,0.45) .. (0.55,0);
  \end{scope}

  \begin{scope}[shift={(8.70,0)}]
    \draw (0,2.60) -- (1.90,0);
    \draw (1.35,2.60)
      .. controls (1.35,2.10) and (1.80,2.10) .. (1.80,2.60);
    \draw (0.10,0)
      .. controls (0.10,0.45) and (0.55,0.45) .. (0.55,0);
  \end{scope}

  \foreach \x in {2.40,5.30}
    \node at (\x,1.30) {$=$};

\node at (8.20,1.30) {$\approx$};

\end{tikzpicture}
    \caption{First anti-symmetric fusion}
    \label{fig:first Anti-symmetric fusion }
\end{figure}
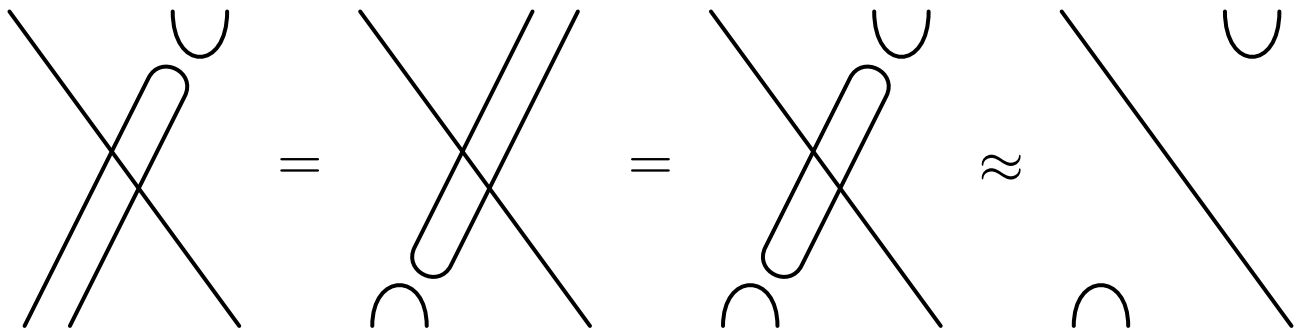
Combining the two cases above, we see fusing the $TL_n(q)$ $\check{R}$-matrix iteratively may be done in multiple different ways. The fusion paths into the symmetric and anti-symmetric fusion paths follow the  decomposition in the Bratteli diagram fig.\ref{fig:young diagrams}.
More precisely, we denote a 
\begin{itemize}
\item \textit{symmetric} fusion using the Jones-Wenzl projectors $p_n$,
    \item \textit{anti-symmetric} fusion when using its complement.
\end{itemize}

Below, we re-derive these results and extend them by a derivation of all possible fused $\check{R}$ matrices in a single channel.

\subsection{Symmetric Fusion}

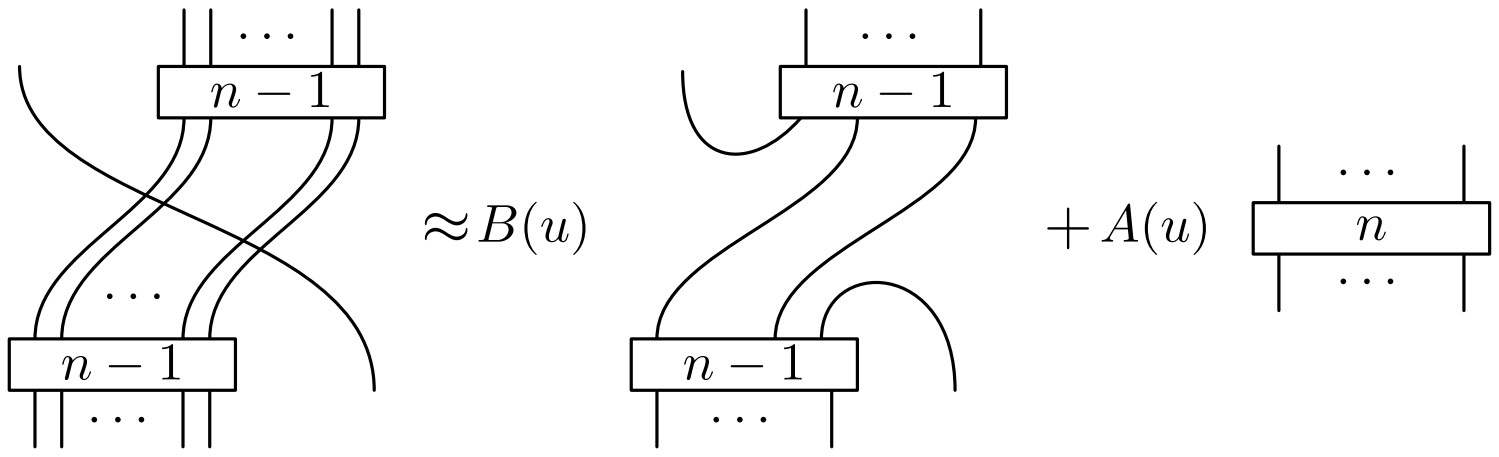
\begin{figure}[H]
    \centering
    
\begin{tikzpicture}[
  x=0.68cm,
  y=0.68cm,
  line width=0.6pt,
  line cap=round,
  line join=round,
  baseline=(current bounding box.center),
  every node/.style={font=\small},
  box/.style={draw=black,fill=white},
  dots/.style={inner sep=0pt},
  operation/.style={font=\large,inner sep=0pt}
]

  \begin{scope}[shift={(-0.25,0)}]

    \foreach \bottom/\top in {
      0.50/1.95,
      0.76/2.21,
      1.94/3.39,
      2.20/3.65
    }{
      \draw (\bottom,1.15)
        .. controls (\bottom,2.05) and (\top,2.40)
        .. (\top,3.30);
    }

    \node[dots] at (1.50,1.55) {$\cdots$};

    \draw (0.35,3.80)
      .. controls (0.35,2.35) and (3.80,2.35)
      .. (3.80,0.65);

    \foreach \strandX in {1.95,2.21,3.39,3.65}{
      \draw (\strandX,3.80) -- (\strandX,4.35);
    }
    \node[dots] at (2.80,4.08) {$\cdots$};

    \foreach \strandX in {0.50,0.76,1.94,2.20}{
      \draw (\strandX,0.65) -- (\strandX,0.10);
    }
    \node[dots] at (1.35,0.35) {$\cdots$};

    \draw[box] (0.25,0.65) rectangle (2.45,1.15);
    \node at (1.35,0.90) {$n-1$};

    \draw[box] (1.70,3.30) rectangle (3.90,3.80);
    \node at (2.80,3.55) {$n-1$};

  \end{scope}

  \node[operation] at (4.25,2.225) {$\approx$};
  \node[dots] at (5.10,2.225) {$B(u)$};

  \begin{scope}[shift={(5.80,0)}]

    \draw (0.50,1.15)
      .. controls (0.50,2.05) and (2.45,2.40)
      .. (2.45,3.30);

    \draw (1.65,1.15)
      .. controls (1.65,2.05) and (3.60,2.40)
      .. (3.60,3.30);

    \draw (0.75,3.75)
      .. controls (0.75,2.80) and (1.42,2.75)
      .. (1.90,3.30);

    \draw (2.10,1.15)
      .. controls (2.10,1.95) and (3.40,1.95)
      .. (3.40,0.65);

    \draw (1.95,3.80) -- (1.95,4.35);
    \draw (3.65,3.80) -- (3.65,4.35);
    \node[dots] at (2.80,4.08) {$\cdots$};

    \draw (0.50,0.65) -- (0.50,0.10);
    \draw (2.20,0.65) -- (2.20,0.10);
    \node[dots] at (1.35,0.35) {$\cdots$};

    \draw[box] (0.25,0.65) rectangle (2.45,1.15);
    \node at (1.35,0.90) {$n-1$};

    \draw[box] (1.70,3.30) rectangle (3.90,3.80);
    \node at (2.80,3.55) {$n-1$};

  \end{scope}

  \node[operation] at (10.30,2.225) {$+$};
  \node[dots] at (11.15,2.225) {$A(u)$};

  \begin{scope}[shift={(11.90,0.075)}]

    \foreach \strandX in {0.45,2.25}{
      \draw (\strandX,2.40) -- (\strandX,2.95);
      \draw (\strandX,1.90) -- (\strandX,1.35);
    }

    \node[dots] at (1.35,2.68) {$\cdots$};
    \node[dots] at (1.35,1.62) {$\cdots$};

    \draw[box] (0.20,1.90) rectangle (2.50,2.40);
    \node at (1.35,2.15) {$n$};

  \end{scope}

\end{tikzpicture}
\caption{$n$th symmetric fusion of TL}
\label{fig: symmetric fusion}
\end{figure}

From the first fused symmetric $R$-matrix \eqref{eq:Rtriplet}, we see that at the special point it reduces to a Jones-Wenzl projector again. It is easy to see that this holds inductively and we find the following expression for the $R$-matrix fused along the symmetric channel. This was already studied in \cite{Morin_Duchesne_2014}.
\begin{definition}
    For a $TL_n(q)$ $R$-matrix solving the YBE, its $n$-symmetric fusion is 
    \begin{align*}
       \check{R}_{\langle 12 \dots n\rangle n+1}(u)&= \Lambda_n(u)\check{R}_{12}(u)\check{R}_{23}(u+x)\dots \check{R}_{n,n+1}(u+(n-1)x)\, (p_n \otimes \unit)\\     \Lambda_n(u)^{-1}&=\prod_{j=1}^{n-1} \sin (jx+u)
    \end{align*}
\end{definition}
\begin{prop}[$n$-symmetric fusion]
    Let $\check{R}(u)$ be the $TL(q)$ solution to the YBE. The $n$th symmetric fused $\check{R}$-matrix is given by:
    \begin{align}
        \check{R}_{\langle 1\dots n \rangle n+1}(u) &=  \sin(n x+u) \,p_{n+1}+ \sin(x-u) Q_n\\
Q_n&= (-1)^{n+1} \frac{[n]}{[n+1]}(\unit\otimes p_n)\,e_{1}e_2\dots e_n \,(p_{n}\otimes \unit).\\
p_{n+1} Q_n&=Q_n p_{n+1}=0,
    \end{align}
    which reduces to $p_{n+1}$ at $u=x$ and to its complement $Q_n$ at $u=-nx$. 
\end{prop}
The $n$th symmetric fused $\check{R}$ matrix proposed above can be visualized as in figure \ref{fig: symmetric fusion}, where we see that resolving the crossings, depicting individual simple $\check{R}$-matrices, yields the decomposition into two terms.

\begin{proof}
From the TL relations the most general form the fused $\check{R}$-matrix can take is
\begin{equation}
   \Lambda_n(u)^{-1} \check{R}_{\langle 1\dots n \rangle n+1}(u) =  A_n(u) \,p_{n+1}+ B_n(u) Q_n.
\end{equation}
The coefficient $A_n(u)$ can be read off from the definition by applying $p_{n+1}$.
\begin{equation}
    \Lambda_n(u)^{-1}  p_{n+1} \check{R}_{\langle 1\dots n \rangle n+1}(u)= \prod_{j=1}^n \sin(jx+u)\, p_{n+1}.
\end{equation}
To obtain $B_n(u)$ we apply $e_1$ on the left. 
\begin{equation}
   \Lambda_n(u)^{-1}  e_1 \check{R}_{\vev{12\dots n},n+1}(u)= \sin(x-u) e_1 \check{R}_{23}(u+x)\dots \check{R}_{n,n+1}(u+(n-1)x)  \,(p_n\otimes \unit).
\end{equation}
Using the fact that $\check{R}(0)\propto\unit$ we find that this expression has zeros at $u=x, -x,-2x,\dots -(n-1)x$ modulo $\pi$. This implies that 
\begin{equation}
    B_n(u)= b_n\times \sin(x-u) \prod_{j=1}^{n-1} \sin(jx+u).
\end{equation}
The constant $b_n$ is fixed to one by evaluating $ e_1 \check{R}_{\vev{12\dots n},n+1}(0)$ and using induction for lower fusion. 
\end{proof}

The operators $Q_n$ are normalized intertwiners; defining their conjugates $Q_n^\dagger$ by reflecting the TL diagrams along a horizontal line:
\begin{align}
Q_n^\dagger&= [n]\left[(p_n\otimes \unit)(\unit\otimes p_n)- p_{n+1}\right]\\
    Q_n^\dagger Q_n&= (p_n\otimes \unit)- p_{n+1}\\
    Q_n Q_n^\dagger &= (\unit\otimes p_n)- p_{n+1}.
\end{align}

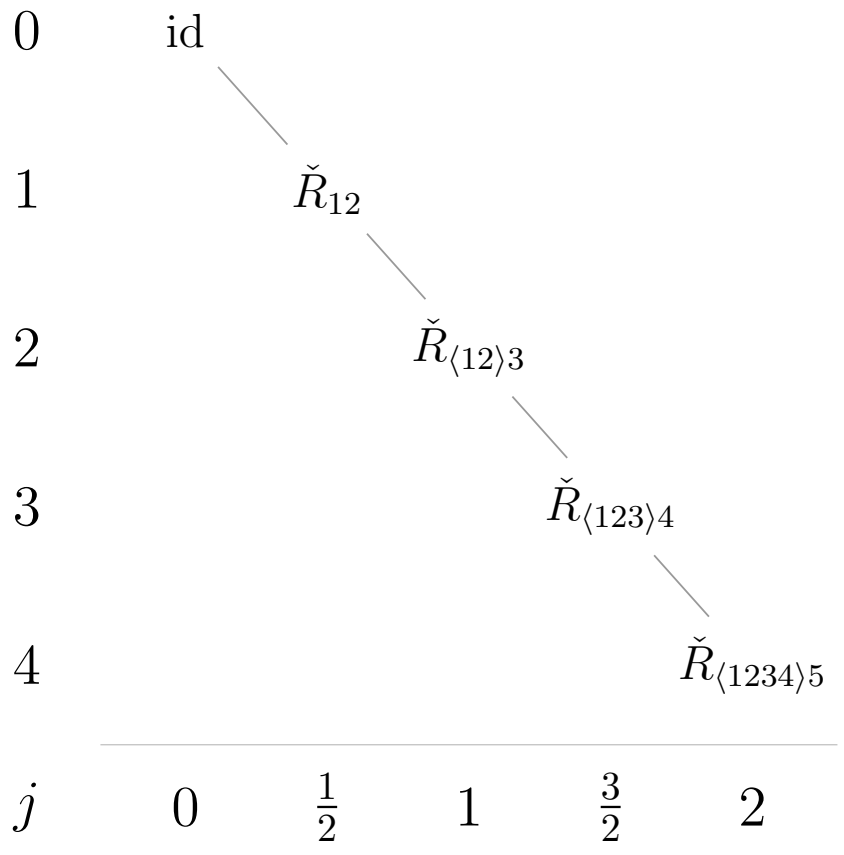
\begin{figure}[H]
    \centering
    \scalebox{0.75}{
    \begin{tikzpicture}[
  x=1cm,
  y=1cm,
  baseline=(current bounding box.center),
  branch/.style={
    draw=black!40,
    line width=0.45pt
  },
  fused vertex/.style={
    font=\large,
    inner sep=3pt,
    outer sep=2pt
  },
  axis label/.style={
    font=\Large,
    inner sep=0pt
  }
]

  \node[fused vertex] (v0)
    at (0,5.6) {$\mathrm{id}$};

  \node[fused vertex] (v1)
    at (1.25,4.2) {$\check{R}_{12}$};

  \node[fused vertex] (v2)
    at (2.5,2.8) {$\check{R}_{\langle 12\rangle 3}$};

  \node[fused vertex] (v3)
    at (3.75,1.4) {$\check{R}_{\langle 123\rangle 4}$};

  \node[fused vertex] (v4)
    at (5,0) {$\check{R}_{\langle 1234\rangle 5}$};

  \foreach \from/\to in {v0/v1,v1/v2,v2/v3,v3/v4}{
    \draw[branch] (\from) -- (\to);
  }

  \foreach \level/\height in {
    0/5.6,
    1/4.2,
    2/2.8,
    3/1.4,
    4/0
  }{
    \node[axis label] at (-1.4,\height) {$\level$};
  }

  \draw[black!22,line width=0.35pt]
    (-0.75,-0.7) -- (5.75,-0.7);

  \node[axis label] at (-1.4,-1.25) {$j$};
  \node[axis label] at (0,-1.25)    {$0$};
  \node[axis label] at (1.25,-1.25) {$\frac{1}{2}$};
  \node[axis label] at (2.5,-1.25)  {$1$};
  \node[axis label] at (3.75,-1.25) {$\frac{3}{2}$};
  \node[axis label] at (5,-1.25)    {$2$};
\end{tikzpicture}}
    \caption{Recursive construction of symmetrically fused $\check{R}$-matrices}
    \label{fig:symmetric fused R matrix diagram}
\end{figure}

An alternative form of the fused $R$-matrices is in terms of projectors and the unit intertwiner on the fused space and the Jones-Wenzl projectors:
\begin{align}
     \check{R}_{\langle 1\dots n \rangle n+1}(u)\propto (\unit\otimes p_n)( p_n\otimes \unit)+\frac{\sin(u)}{\sin(x-u)}\frac{[n+1]}{[n]}\,p_{n+1}.
\end{align}
From this form of the checked $R$-matrix it is straightforward to obtain the unchecked versions of the fused $R$ matrices. When compared to the decomposition in figure \ref{fig:young diagrams}, we have found the $\check{R}$-matrices corresponding to the outer right edge, see figure \ref{fig:symmetric fused R matrix diagram}
.
\subsection{Anti-symmetric Fusion}
Knowing all symmetrically fused $\check{R}$-matrices, we are interested in fusing anti-symmetrically as well.

From the first fused $\check{R}$-matrix in the anti-symmetric channel \eqref{eq:Rsinglet} we find that the $R$-matrix has a very trivial expression. It is just given in terms of the TL generator. Because of this, the anti-symmetric fusion will in general not lead to a new $\check{R}$-matrix, but rather set it back one fusion step.
\begin{example}
    [Anti-symmetric Fusion]
    \label{antisymetric example}
     Let $\check{R}(u)$ be the $TL(q)$ solution to the YBE and $\check{R}_{\langle 1\dots n-1\rangle n}(u)$ the $n-1$ symmetric fused matrix built from it. Then the anti-symmetric fused $\check{R}$-matrix is given by:
     \begin{align*}
        \check{R}_{\langle 1\dots [ n-1 \rangle n ] n+1 }
        &=  f(u)(\unit^{\otimes 2} \otimes p_{n-1} )e_2\dots e_{n-1}\check{R}_{\vev{1\dots n-2}n-1} e_n e_{n-1} (p_{n-1}\otimes \unit^{\otimes 2})
     \end{align*}
     which is isomorphic to the previous fusion step $\check{R}_{\vev{1\dots n-2}n-1}$.
\end{example}
\begin{figure}[H]
    \centering
   \begin{tikzpicture}[
  x=0.80cm,y=0.80cm,
  line cap=round,line join=round,
  baseline=(current bounding box.center),
  strand/.style={draw=black,line width=0.6pt},
  box/.style={draw=black,fill=white,line width=0.6pt},
  dots/.style={font=\small,inner sep=0pt}
]
\begin{scope}
\draw[strand] (1.55,2.82)
  .. controls (1.85,3.30) and (2.60,4.10) .. (2.65,4.65);
\draw[strand] (2.25,2.82)
  .. controls (2.60,3.20) and (3.65,4.10) .. (3.65,4.65);

\draw[strand] (0.75,1.02)
  .. controls (0.85,1.40) and (1.03,1.90) .. (1.15,2.30);
\draw[strand] (1.85,1.02)
  .. controls (1.95,1.35) and (2.17,1.95) .. (2.25,2.30);

\draw[strand] (1.05,2.82)
  .. controls (1.18,3.10) and (2.10,3.85) .. (2.12,4.03)
  .. controls (2.16,4.20) and (1.93,4.27) .. (1.76,4.10)
  .. controls (1.25,3.66) and (0.30,3.05) .. (0.18,2.73)
  .. controls (0.02,2.40) and (0.31,2.09) .. (0.53,2.10)
  .. controls (0.68,2.10) and (0.76,2.18) .. (0.83,2.30);

\draw[strand] (2.05,5.17)
  .. controls (1.98,4.70) and (1.96,4.38) .. (2.15,4.35)
  .. controls (2.29,4.33) and (2.36,4.49) .. (2.45,4.65);

\draw[strand] (2.27,1.02)
  .. controls (2.40,1.40) and (2.70,1.45) .. (2.91,1.24)
  .. controls (3.06,1.08) and (3.10,0.76) .. (3.10,0.50);

\draw[strand] (0.45,5.17)
  .. controls (0.35,4.45) and (0.55,4.08) .. (1.20,3.84)
  .. controls (2.15,3.50) and (3.25,3.37) .. (3.65,2.72)
  .. controls (4.13,1.98) and (4.20,1.10) .. (4.20,0.50);

\node[dots] at (2.10,3.10) {$\cdots$};
\node[dots] at (1.52,1.65) {$\cdots$};

\draw[box] (0.30,0.50) rectangle (2.45,1.02);
\node[font=\small] at (1.375,0.76) {$n-1$};
\draw[box] (0.60,2.30) rectangle (2.75,2.82);
\node[font=\small] at (1.675,2.56) {$n-1$};
\draw[box] (2.25,4.65) rectangle (4.10,5.17);
\node[font=\small] at (3.175,4.91) {$n-1$};
\end{scope}

\node[font=\large,inner sep=0pt] at (4.95,2.835) {$\approx$};

\begin{scope}[shift={(5.40,0.60)}]
\draw[strand] (0.65,1.17)
  .. controls (0.75,1.90) and (2.30,2.55) .. (2.30,3.30);
\draw[strand] (1.95,1.17)
  .. controls (2.02,1.95) and (3.15,2.50) .. (3.15,3.30);

\draw[strand] (1.48,3.82)
  .. controls (1.42,3.25) and (1.37,2.97) .. (1.70,3.00)
  .. controls (1.85,3.00) and (1.90,3.13) .. (1.95,3.30);

\draw[strand] (2.28,1.17)
  .. controls (2.34,1.53) and (2.62,1.63) .. (2.83,1.45)
  .. controls (3.02,1.29) and (3.02,0.96) .. (2.98,0.65);

\draw[strand] (0.65,3.82)
  .. controls (0.55,2.90) and (1.00,2.60) .. (1.85,2.48)
  .. controls (3.20,2.25) and (4.00,1.40) .. (4.00,0.65);

\node[dots] at (1.65,1.95) {$\cdots$};

\draw[box] (0.30,0.65) rectangle (2.45,1.17);
\node[font=\small] at (1.375,0.91) {$n-1$};
\draw[box] (1.70,3.30) rectangle (3.85,3.82);
\node[font=\small] at (2.775,3.56) {$n-1$};
\end{scope}
\end{tikzpicture}
    \caption{Antisymmetric fusion }
    \label{fig:antisymmetric fusion}
\end{figure}
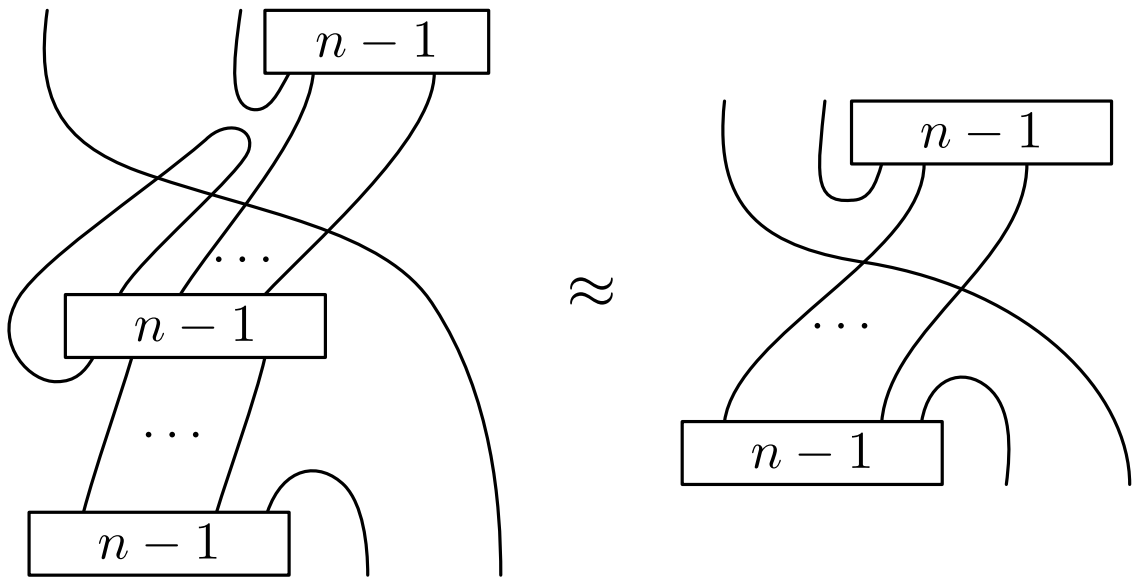
\begin{proof}
The proof can be most easily understood by considering figure \ref{fig:antisymmetric fusion}. We can also see it by explicit calculation:
     \begin{align*}
         \check{R}_{\langle 1\dots [ n-1 \rangle n]n+1 }
        &= (\unit \otimes Q_{n-1} )\check{R}_{12}(u-(n-1)x)\dots \check{R}_{n-1 n}(u) \check{R}_{n n+1}(u+x)
        \\
        &=\frac{[n-1]}{[n]}(\unit \otimes Q_{n-1} )\check{R}_{12}(u-(n-1)x)\dots \check{R}_{n-1 n}(u) \check{R}_{n n+1}(u+x) e_{n-1} (p_{n-1}\otimes\unit)
        \\
        &= f(u)(\unit^{\otimes 2}  \otimes p_{n-1} )e_2\dots e_{n-1}\check{R}_{\vev{1\dots n-2}n-1} e_n e_{n-1} (p_{n-1}\otimes \unit^{\otimes 2})
     \end{align*}
\end{proof}

\begin{prop}[$k$th Anti-symmetric Fusion]
     Let $\check{R}(u)$ be the $TL(q)$ solution to the YBE and $\check{R}_{\langle 1\dots n-1\rangle n}(u)$ the $n-1$ symmetric fused matrix built from it. Then the $k$th anti-symmetric fused $\check{R}$-matrix is given by figure \ref{fig:decomposition antisymmetric fusion}:
     
\end{prop}
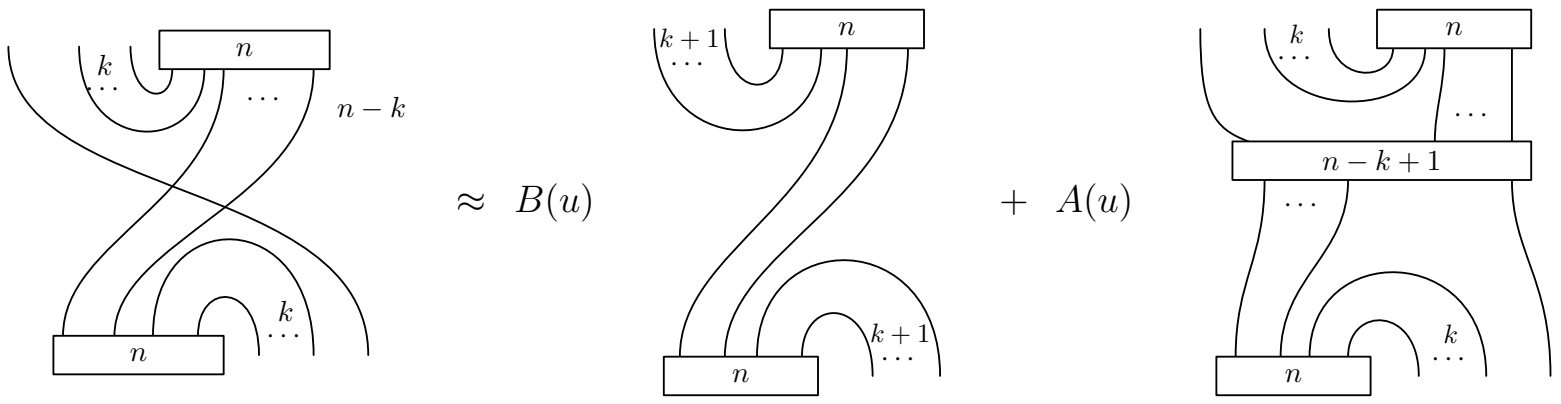
\begin{figure}[H]
    \centering
 \scalebox{0.5}{%
\begin{tikzpicture}[
  x=0.85cm,
  y=0.85cm,
  line width=0.7pt,
  line cap=round,
  line join=round,
  baseline=(current bounding box.center),
  bundle label/.style={
    font=\small,
    inner sep=1pt
  },
  coefficient/.style={
    font=\Large,
    inner sep=0pt
  }
]

  \begin{scope}[shift={(0,0.325)}]

    \draw (0.95,0.60)
      .. controls (0.95,2.10) and (3.45,2.70)
      .. (3.45,4.75);

    \draw (1.75,0.60)
      .. controls (1.75,2.10) and (4.85,2.70)
      .. (4.85,4.75);

    \node at (4.10,4.28) {$\cdots$};
    \node[anchor=west] at (5.05,4.15) {$n-k$};

    \draw (1.20,5.10)
      .. controls (1.20,3.40) and (3.15,3.40)
      .. (3.15,4.75);

    \draw (2.00,5.10)
      .. controls (2.00,4.25) and (2.65,4.15)
      .. (2.65,4.75);

    \node at (1.60,4.82) {$k$};
    \node at (1.60,4.43) {$\cdots$};

    \draw (2.35,0.60)
      .. controls (2.35,2.65) and (4.85,2.65)
      .. (4.85,0.30);

    \draw (3.05,0.60)
      .. controls (3.05,1.45) and (4.00,1.45)
      .. (4.00,0.30);

    \node at (4.42,0.98) {$k$};
    \node at (4.42,0.59) {$\cdots$};

    \draw (0.10,5.10)
      .. controls (0.10,2.65) and (5.70,3.10)
      .. (5.70,0.30);

    \draw[fill=white]
      (0.80,0.00) rectangle (3.45,0.60);
    \node at (2.125,0.30) {$n$};

    \draw[fill=white]
      (2.45,4.75) rectangle (5.10,5.35);
    \node at (3.775,5.05) {$n$};

  \end{scope}

  \node[font=\Large] at (7.30,3.00) {$\approx$};
  \node[coefficient] at (8.60,3.00) {$B(u)$};

  \begin{scope}[shift={(9.60,0)}]

    \draw (0.95,0.60)
      .. controls (0.95,2.30) and (3.55,3.00)
      .. (3.55,5.40);

    \draw (1.65,0.60)
      .. controls (1.65,2.30) and (4.50,3.00)
      .. (4.50,5.40);

    \draw (0.55,5.70)
      .. controls (0.55,3.65) and (3.15,3.65)
      .. (3.15,5.40);

    \draw (1.65,5.70)
      .. controls (1.65,4.60) and (2.55,4.60)
      .. (2.55,5.40);

    \node[bundle label] at (1.10,5.55) {$k+1$};
    \node at (1.10,5.15) {$\cdots$};

    \draw (2.15,0.60)
      .. controls (2.15,2.65) and (5.00,2.65)
      .. (5.00,0.30);

    \draw (2.85,0.60)
      .. controls (2.85,1.55) and (3.95,1.55)
      .. (3.95,0.30);

    \node[bundle label] at (4.38,0.95) {$k+1$};
    \node at (4.38,0.55) {$\cdots$};

    \draw[fill=white]
      (0.70,0.00) rectangle (3.10,0.60);
    \node at (1.90,0.30) {$n$};

    \draw[fill=white]
      (2.35,5.40) rectangle (4.75,6.00);
    \node at (3.55,5.70) {$n$};

  \end{scope}

  \node[font=\Large] at (15.75,3.00) {$+$};
  \node[coefficient] at (17.00,3.00) {$A(u)$};

  \begin{scope}[shift={(18.30,0)}]

    \draw (1.35,5.70)
      .. controls (1.35,4.25) and (3.85,4.25)
      .. (3.85,5.40);

    \draw (2.35,5.70)
      .. controls (2.35,4.85) and (3.35,4.85)
      .. (3.35,5.40);

    \node[bundle label] at (1.85,5.62) {$k$};
    \node at (1.85,5.24) {$\cdots$};

    \draw (0.35,5.70)
      .. controls (0.35,4.45) and (0.55,4.15)
      .. (1.10,3.95);

    \draw (4.15,5.40)
      .. controls (4.15,4.80) and (4.00,4.45)
      .. (4.00,3.95);

    \draw (5.20,5.40) -- (5.20,3.95);

    \node at (4.60,4.35) {$\cdots$};

    \draw (0.90,0.60)
      .. controls (0.90,1.80) and (1.35,2.10)
      .. (1.35,3.35);

    \draw (1.60,0.60)
      .. controls (1.60,1.85) and (2.65,2.15)
      .. (2.65,3.35);

    \node at (1.95,2.95) {$\cdots$};

    \draw (2.05,0.60)
      .. controls (2.05,2.40) and (4.80,2.40)
      .. (4.80,0.30);

    \draw (2.65,0.60)
      .. controls (2.65,1.40) and (3.75,1.40)
      .. (3.75,0.30);

    \node[bundle label] at (4.25,0.95) {$k$};
    \node at (4.25,0.55) {$\cdots$};

    \draw (5.20,3.35)
      .. controls (5.20,2.20) and (5.80,1.85)
      .. (5.80,0.30);

    \draw[fill=white]
      (0.60,0.00) rectangle (3.00,0.60);
    \node at (1.80,0.30) {$n$};

    \draw[fill=white]
      (0.85,3.35) rectangle (5.50,3.95);
    \node at (3.175,3.65) {$n-k+1$};

    \draw[fill=white]
      (3.10,5.40) rectangle (5.50,6.00);
    \node at (4.30,5.70) {$n$};

  \end{scope}

\end{tikzpicture}%
}
    \caption{Diagrammatic decomposition of an anti-symmetrically fused $\check{R}$-matrix}
    \label{fig:decomposition antisymmetric fusion}
\end{figure}

 In figure \ref{fig:decomposition antisymmetric fusion},  as in the symmetric setting, the right diagram of the sum corresponds to a symmetric projector, (it has the Jones-Wenzl at its center), and the left diagram corresponds to its complement, related to anti-symmetric fusion.
\begin{proof}
    For $k=1$ we have seen this to be true in example \ref{antisymetric example}. Now assume it holds for $k$. 
    Again this proof is most easily seen in figure \ref{fig:kth antisymmetric fusion}. 

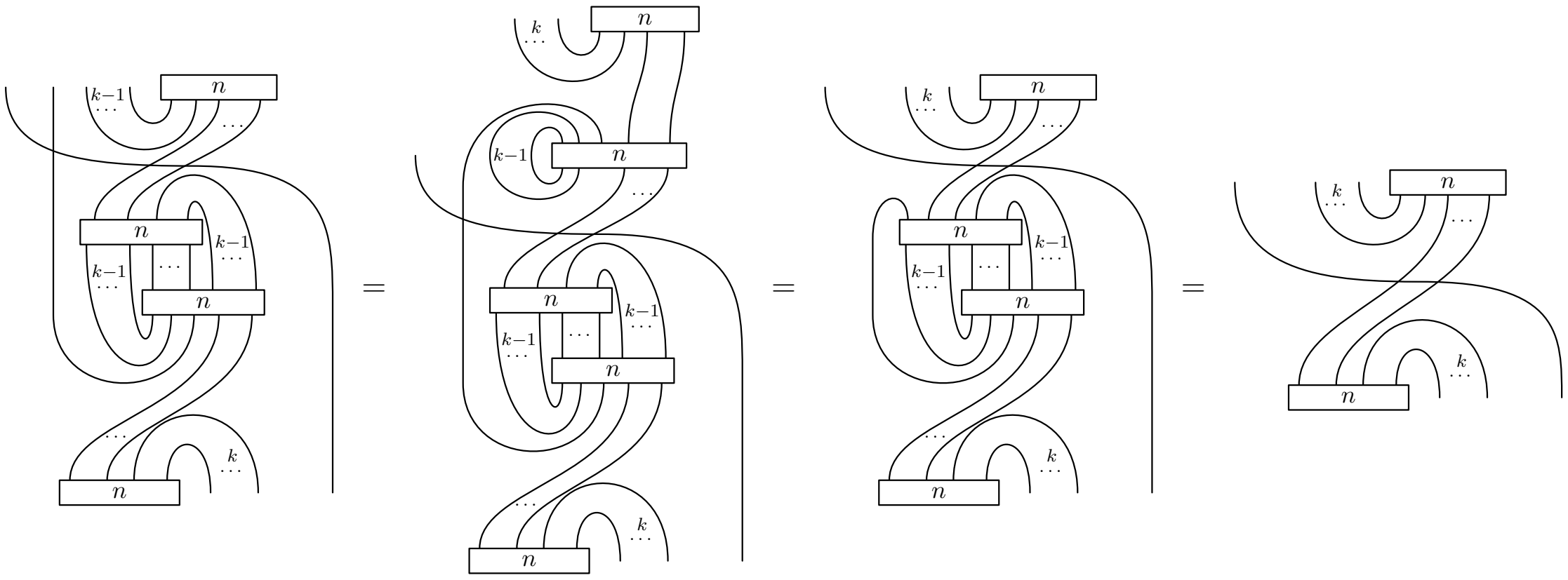
\begin{figure}[H]
    \centering
  \scalebox{0.6}{%
\begin{tikzpicture}[
  x=0.65cm, y=0.65cm,
  line width=0.7pt, line cap=round, line join=round,
  baseline=(current bounding box.center),
  bundle label/.style={font=\scriptsize,inner sep=1pt},
  dots/.style={font=\scriptsize,inner sep=0pt},
  relation/.style={font=\Large,inner sep=1pt}
]

  \begin{scope}[shift={(0.00,1.65)}]
    \draw (1.35,10.10)
      .. controls (1.35,8.15) and (4.00,8.15) .. (4.00,9.80);
    \draw (2.40,10.10)
      .. controls (2.40,9.00) and (3.40,9.00) .. (3.40,9.80);
    \node[bundle label] at (1.87,9.92) {$k{-}1$};
    \node[dots] at (1.87,9.55) {$\cdots$};
    \draw (1.55,6.90)
      .. controls (1.55,8.10) and (4.55,8.50) .. (4.55,9.80);
    \draw (2.35,6.90)
      .. controls (2.35,8.10) and (5.55,8.50) .. (5.55,9.80);
    \node[dots] at (4.93,9.16) {$\cdots$};
    \draw (3.05,6.90)
      .. controls (3.05,8.55) and (5.45,8.55) .. (5.45,5.20);
    \draw (3.80,6.90)
      .. controls (3.80,7.65) and (4.40,7.65) .. (4.40,5.20);
    \node[bundle label] at (4.88,6.35) {$k{-}1$};
    \node[dots] at (4.90,5.95) {$\cdots$};
    \draw (1.35,6.30)
      .. controls (1.35,2.75) and (3.40,2.75) .. (3.40,4.60);
    \draw (2.40,6.30)
      .. controls (2.40,3.65) and (2.95,3.65) .. (2.95,4.60);
    \node[bundle label] at (1.90,5.65) {$k{-}1$};
    \node[dots] at (1.90,5.25) {$\cdots$};
    \draw (2.95,6.30) -- (2.95,5.20);
    \draw (3.85,6.30) -- (3.85,5.20);
    \node[dots] at (3.40,5.75) {$\cdots$};
    \draw (0.55,10.10) -- (0.55,4.60)
      .. controls (0.55,2.40) and (3.95,2.40) .. (3.95,4.60);
    \draw (4.55,4.60)
      .. controls (4.55,2.30) and (0.95,2.10) .. (0.95,0.60);
    \draw (5.35,4.60)
      .. controls (5.35,2.30) and (1.85,2.10) .. (1.85,0.60);
    \node[dots] at (2.10,1.65) {$\cdots$};
    \draw (2.50,0.60)
      .. controls (2.50,2.75) and (5.50,2.75) .. (5.50,0.30);
    \draw (3.30,0.60)
      .. controls (3.30,1.80) and (4.35,1.80) .. (4.35,0.30);
    \node[bundle label] at (4.88,1.20) {$k$};
    \node[dots] at (4.88,0.82) {$\cdots$};
    \draw (-0.60,10.10)
      .. controls (-0.60,8.45) and (1.20,8.20) .. (3.90,8.20)
      .. controls (7.30,8.20) and (7.30,6.70) .. (7.30,4.80) -- (7.30,0.30);
    \draw[fill=white] (0.70,0.00) rectangle (3.60,0.60);
    \node[inner sep=0pt] at (2.15,0.30) {$n$};
    \draw[fill=white] (2.70,4.60) rectangle (5.65,5.20);
    \node[inner sep=0pt] at (4.18,4.90) {$n$};
    \draw[fill=white] (1.20,6.30) rectangle (4.15,6.90);
    \node[inner sep=0pt] at (2.68,6.60) {$n$};
    \draw[fill=white] (3.15,9.80) rectangle (5.95,10.40);
    \node[inner sep=0pt] at (4.55,10.10) {$n$};
  \end{scope}
    \node[relation] at (8.30,6.85) {$=$};

  \begin{scope}[shift={(9.90,0.00)}]
    \draw (1.80,13.40)
      .. controls (1.80,11.45) and (4.45,11.45) .. (4.45,13.10);
    \draw (2.85,13.40)
      .. controls (2.85,12.30) and (3.85,12.30) .. (3.85,13.10);
    \node[bundle label] at (2.32,13.22) {$k$};
    \node[dots] at (2.32,12.85) {$\cdots$};
    \draw (5.00,13.10)
      .. controls (5.00,11.85) and (4.55,11.65) .. (4.55,10.40);
    \draw (5.90,13.10)
      .. controls (5.90,11.85) and (5.55,11.65) .. (5.55,10.40);
    \draw (2.95,10.40)
      .. controls (2.95,10.95) and (2.20,10.95) .. (2.20,10.10)
      .. controls (2.20,9.25) and (2.95,9.25) .. (2.95,9.80);
    \draw (3.35,10.40)
      .. controls (3.35,11.45) and (1.20,11.45) .. (1.20,10.10)
      .. controls (1.20,8.75) and (3.35,8.75) .. (3.35,9.80);
    \node[bundle label] at (1.70,10.10) {$k{-}1$};
    \draw (3.90,10.40)
      .. controls (3.90,11.80) and (0.55,11.80) .. (0.55,9.35) -- (0.55,4.60)
      .. controls (0.55,2.40) and (3.95,2.40) .. (3.95,4.60);
    \draw (1.55,6.90)
      .. controls (1.55,8.10) and (4.45,8.50) .. (4.45,9.80);
    \draw (2.35,6.90)
      .. controls (2.35,8.10) and (5.50,8.50) .. (5.50,9.80);
    \node[dots] at (4.93,9.16) {$\cdots$};
    \draw (3.05,6.90)
      .. controls (3.05,8.55) and (5.45,8.55) .. (5.45,5.20);
    \draw (3.80,6.90)
      .. controls (3.80,7.65) and (4.40,7.65) .. (4.40,5.20);
    \node[bundle label] at (4.88,6.35) {$k{-}1$};
    \node[dots] at (4.90,5.95) {$\cdots$};
    \draw (1.35,6.30)
      .. controls (1.35,2.75) and (3.40,2.75) .. (3.40,4.60);
    \draw (2.40,6.30)
      .. controls (2.40,3.65) and (2.95,3.65) .. (2.95,4.60);
    \node[bundle label] at (1.90,5.65) {$k{-}1$};
    \node[dots] at (1.90,5.25) {$\cdots$};
    \draw (2.95,6.30) -- (2.95,5.20);
    \draw (3.85,6.30) -- (3.85,5.20);
    \node[dots] at (3.40,5.75) {$\cdots$};
    \draw (4.55,4.60)
      .. controls (4.55,2.30) and (0.95,2.10) .. (0.95,0.60);
    \draw (5.35,4.60)
      .. controls (5.35,2.30) and (1.85,2.10) .. (1.85,0.60);
    \node[dots] at (2.10,1.65) {$\cdots$};
    \draw (2.50,0.60)
      .. controls (2.50,2.75) and (5.50,2.75) .. (5.50,0.30);
    \draw (3.30,0.60)
      .. controls (3.30,1.80) and (4.35,1.80) .. (4.35,0.30);
    \node[bundle label] at (4.88,1.20) {$k$};
    \node[dots] at (4.88,0.82) {$\cdots$};
    \draw (-0.60,10.10)
      .. controls (-0.60,8.45) and (1.20,8.20) .. (3.90,8.20)
      .. controls (7.30,8.20) and (7.30,6.70) .. (7.30,4.80) -- (7.30,0.30);
    \draw[fill=white] (0.70,0.00) rectangle (3.60,0.60);
    \node[inner sep=0pt] at (2.15,0.30) {$n$};
    \draw[fill=white] (2.70,4.60) rectangle (5.65,5.20);
    \node[inner sep=0pt] at (4.18,4.90) {$n$};
    \draw[fill=white] (1.20,6.30) rectangle (4.15,6.90);
    \node[inner sep=0pt] at (2.68,6.60) {$n$};
    \draw[fill=white] (2.70,9.80) rectangle (5.95,10.40);
    \node[inner sep=0pt] at (4.33,10.10) {$n$};
    \draw[fill=white] (3.65,13.10) rectangle (6.25,13.70);
    \node[inner sep=0pt] at (4.95,13.40) {$n$};
  \end{scope}
    \node[relation] at (18.20,6.85) {$=$};

  \begin{scope}[shift={(19.80,1.65)}]
    \draw (1.35,10.10)
      .. controls (1.35,8.15) and (4.00,8.15) .. (4.00,9.80);
    \draw (2.40,10.10)
      .. controls (2.40,9.00) and (3.40,9.00) .. (3.40,9.80);
    \node[bundle label] at (1.87,9.92) {$k$};
    \node[dots] at (1.87,9.55) {$\cdots$};
    \draw (1.90,6.90)
      .. controls (1.90,8.10) and (4.55,8.50) .. (4.55,9.80);
    \draw (2.55,6.90)
      .. controls (2.55,8.10) and (5.55,8.50) .. (5.55,9.80);
    \node[dots] at (4.93,9.16) {$\cdots$};
    \draw (3.05,6.90)
      .. controls (3.05,8.55) and (5.45,8.55) .. (5.45,5.20);
    \draw (3.80,6.90)
      .. controls (3.80,7.65) and (4.40,7.65) .. (4.40,5.20);
    \node[bundle label] at (4.88,6.35) {$k{-}1$};
    \node[dots] at (4.90,5.95) {$\cdots$};
    \draw (1.35,6.30)
      .. controls (1.35,2.75) and (3.40,2.75) .. (3.40,4.60);
    \draw (2.40,6.30)
      .. controls (2.40,3.65) and (2.95,3.65) .. (2.95,4.60);
    \node[bundle label] at (1.90,5.65) {$k{-}1$};
    \node[dots] at (1.90,5.25) {$\cdots$};
    \draw (2.95,6.30) -- (2.95,5.20);
    \draw (3.85,6.30) -- (3.85,5.20);
    \node[dots] at (3.40,5.75) {$\cdots$};
    \draw (1.40,6.90)
      .. controls (1.40,7.65) and (0.55,7.65) .. (0.55,6.45) -- (0.55,4.60)
      .. controls (0.55,2.40) and (3.95,2.40) .. (3.95,4.60);
    \draw (4.55,4.60)
      .. controls (4.55,2.30) and (0.95,2.10) .. (0.95,0.60);
    \draw (5.35,4.60)
      .. controls (5.35,2.30) and (1.85,2.10) .. (1.85,0.60);
    \node[dots] at (2.10,1.65) {$\cdots$};
    \draw (2.50,0.60)
      .. controls (2.50,2.75) and (5.50,2.75) .. (5.50,0.30);
    \draw (3.30,0.60)
      .. controls (3.30,1.80) and (4.35,1.80) .. (4.35,0.30);
    \node[bundle label] at (4.88,1.20) {$k$};
    \node[dots] at (4.88,0.82) {$\cdots$};
    \draw (-0.60,10.10)
      .. controls (-0.60,8.45) and (1.20,8.20) .. (3.90,8.20)
      .. controls (7.30,8.20) and (7.30,6.70) .. (7.30,4.80) -- (7.30,0.30);
    \draw[fill=white] (0.70,0.00) rectangle (3.60,0.60);
    \node[inner sep=0pt] at (2.15,0.30) {$n$};
    \draw[fill=white] (2.70,4.60) rectangle (5.65,5.20);
    \node[inner sep=0pt] at (4.18,4.90) {$n$};
    \draw[fill=white] (1.20,6.30) rectangle (4.15,6.90);
    \node[inner sep=0pt] at (2.68,6.60) {$n$};
    \draw[fill=white] (3.15,9.80) rectangle (5.95,10.40);
    \node[inner sep=0pt] at (4.55,10.10) {$n$};
  \end{scope}
    \node[relation] at (28.10,6.85) {$=$};

  \begin{scope}[shift={(29.70,3.95)}]
    \draw (0.95,0.60)
      .. controls (0.95,2.35) and (4.55,2.80) .. (4.55,5.20);
    \draw (1.85,0.60)
      .. controls (1.85,2.35) and (5.55,2.80) .. (5.55,5.20);
    \node[dots] at (4.93,4.56) {$\cdots$};
    \draw (1.35,5.50)
      .. controls (1.35,3.55) and (4.00,3.55) .. (4.00,5.20);
    \draw (2.40,5.50)
      .. controls (2.40,4.40) and (3.40,4.40) .. (3.40,5.20);
    \node[bundle label] at (1.87,5.32) {$k$};
    \node[dots] at (1.87,4.95) {$\cdots$};
    \draw (2.50,0.60)
      .. controls (2.50,2.75) and (5.50,2.75) .. (5.50,0.30);
    \draw (3.30,0.60)
      .. controls (3.30,1.80) and (4.35,1.80) .. (4.35,0.30);
    \node[bundle label] at (4.88,1.20) {$k$};
    \node[dots] at (4.88,0.82) {$\cdots$};
    \draw (-0.60,5.50)
      .. controls (-0.60,3.25) and (1.80,3.10) .. (3.90,3.10)
      .. controls (7.30,3.10) and (7.30,1.80) .. (7.30,0.30);
    \draw[fill=white] (0.70,0.00) rectangle (3.60,0.60);
    \node[inner sep=0pt] at (2.15,0.30) {$n$};
    \draw[fill=white] (3.15,5.20) rectangle (5.95,5.80);
    \node[inner sep=0pt] at (4.55,5.50) {$n$};
  \end{scope}
\end{tikzpicture}
}
    \caption{$k$th anti-symmetric fusion}
    \label{fig:kth antisymmetric fusion}
\end{figure}
\end{proof}
\subsection{Generic Fusion}
With everything proposed and proven in this section we give the explicitly fused $\check{R}$-matrix for any suggested fusion path.

\begin{example}
     Let $\check{R}(u)$ be the $TL(q)$ solution to the YBE and $\check{R}_{\langle 1\dots [n\rangle n+1\dots n+k]}(u)$ the result from  $n-1$ times symmetric  followed by $k$ times anti-symmetric fusion. Following this by another symmetric fusion leads to:
   
\end{example}

    \begin{figure}[H]
        \centering
        \scalebox{0.7}{%
\begin{tikzpicture}[
  x=0.65cm, y=0.65cm,
  line width=0.7pt, line cap=round, line join=round,
  baseline=(current bounding box.center),
  bundle label/.style={font=\scriptsize,inner sep=1pt},
  dots/.style={font=\scriptsize,inner sep=0pt},
  relation/.style={font=\Large,inner sep=1pt}
]

  \begin{scope}[shift={(0.00,0.00)}]
    \draw (1.80,11.60)
      .. controls (1.80,9.65) and (4.45,9.65) .. (4.45,11.30);
    \draw (2.85,11.60)
      .. controls (2.85,10.50) and (3.85,10.50) .. (3.85,11.30);
    \node[bundle label] at (2.32,11.42) {$k$};
    \node[dots] at (2.32,11.05) {$\cdots$};
    \draw (1.85,7.90)
      .. controls (1.85,9.45) and (5.00,9.85) .. (5.00,11.30);
    \draw (2.65,7.90)
      .. controls (2.65,9.45) and (6.00,9.85) .. (6.00,11.30);
    \node[dots] at (5.40,10.70) {$\cdots$};
    \draw (3.35,7.90)
      .. controls (3.35,9.85) and (5.75,9.85) .. (5.75,7.30);
    \draw (4.10,7.90)
      .. controls (4.10,8.95) and (4.75,8.95) .. (4.75,7.30);
    \node[bundle label] at (5.25,8.10) {$k$};
    \node[dots] at (5.25,7.70) {$\cdots$};
    \draw (1.75,7.30)
      .. controls (1.75,4.75) and (3.75,4.75) .. (3.75,6.70);
    \draw (2.80,7.30)
      .. controls (2.80,5.90) and (3.25,5.90) .. (3.25,6.70);
    \node[bundle label] at (2.25,6.60) {$k$};
    \node[dots] at (2.25,6.20) {$\cdots$};
    \draw (4.50,6.70)
      .. controls (4.50,5.40) and (3.00,4.90) .. (3.00,4.00);
    \draw (5.60,6.70)
      .. controls (5.60,5.40) and (4.30,4.90) .. (4.30,4.00);
    \node[dots] at (3.92,4.80) {$\cdots$};
    \draw (0.55,11.60) -- (0.55,5.20)
      .. controls (0.55,4.80) and (1.80,4.80) .. (1.80,4.00);
    \draw (1.80,3.40)
      .. controls (1.80,2.50) and (0.95,1.70) .. (0.95,0.60);
    \draw (2.80,3.40)
      .. controls (2.80,2.50) and (1.85,1.70) .. (1.85,0.60);
    \node[dots] at (1.92,2.56) {$\cdots$};
    \draw (4.40,3.40)
      .. controls (4.40,2.40) and (6.40,2.10) .. (6.40,0.30);
    \draw (2.50,0.60)
      .. controls (2.50,2.75) and (5.50,2.75) .. (5.50,0.30);
    \draw (3.30,0.60)
      .. controls (3.30,1.80) and (4.35,1.80) .. (4.35,0.30);
    \node[bundle label] at (4.88,1.20) {$k$};
    \node[dots] at (4.88,0.82) {$\cdots$};
    \draw (-0.60,11.60)
      .. controls (-0.60,10.05) and (1.50,9.60) .. (4.25,9.60)
      .. controls (7.80,9.60) and (7.80,7.60) .. (7.80,5.50) -- (7.80,0.30);
    \draw[fill=white] (0.70,0.00) rectangle (3.60,0.60);
    \node[inner sep=0pt] at (2.15,0.30) {$n$};
    \draw[fill=white] (1.50,3.40) rectangle (4.70,4.00);
    \node[inner sep=0pt] at (3.10,3.70) {$n-k+1$};
    \draw[fill=white] (3.00,6.70) rectangle (5.95,7.30);
    \node[inner sep=0pt] at (4.47,7.00) {$n$};
    \draw[fill=white] (1.50,7.30) rectangle (4.45,7.90);
    \node[inner sep=0pt] at (2.98,7.60) {$n$};
    \draw[fill=white] (3.60,11.30) rectangle (6.40,11.90);
    \node[inner sep=0pt] at (5.00,11.60) {$n$};
  \end{scope}
    \node[relation] at (8.80,5.95) {$=$};

  \begin{scope}[shift={(10.40,0.00)}]
    \draw (1.80,11.60)
      .. controls (1.80,9.65) and (4.45,9.65) .. (4.45,11.30);
    \draw (2.85,11.60)
      .. controls (2.85,10.50) and (3.85,10.50) .. (3.85,11.30);
    \node[bundle label] at (2.32,11.42) {$k$};
    \node[dots] at (2.32,11.05) {$\cdots$};
    \draw (5.00,11.30)
      .. controls (5.00,10.00) and (4.35,9.50) .. (4.35,8.40);
    \draw (6.00,11.30)
      .. controls (6.00,10.00) and (5.65,9.50) .. (5.65,8.40);
    \node[dots] at (5.10,9.20) {$\cdots$};
    \draw (1.15,11.60)
      .. controls (1.15,10.15) and (2.25,9.35) .. (3.05,8.40);
    \draw (3.05,7.80)
      .. controls (3.05,6.50) and (1.80,5.10) .. (1.80,4.00);
    \draw (5.65,7.80)
      .. controls (5.65,6.50) and (4.40,5.10) .. (4.40,4.00);
    \node[dots] at (3.20,4.65) {$\cdots$};
    \draw (1.80,3.40)
      .. controls (1.80,2.50) and (0.95,1.70) .. (0.95,0.60);
    \draw (2.80,3.40)
      .. controls (2.80,2.50) and (1.85,1.70) .. (1.85,0.60);
    \node[dots] at (1.92,2.56) {$\cdots$};
    \draw (4.40,3.40)
      .. controls (4.40,2.40) and (6.40,2.10) .. (6.40,0.30);
    \draw (2.50,0.60)
      .. controls (2.50,2.75) and (5.50,2.75) .. (5.50,0.30);
    \draw (3.30,0.60)
      .. controls (3.30,1.80) and (4.35,1.80) .. (4.35,0.30);
    \node[bundle label] at (4.88,1.20) {$k$};
    \node[dots] at (4.88,0.82) {$\cdots$};
    \draw (-0.60,11.60) -- (-0.60,8.40)
      .. controls (-0.60,6.40) and (2.80,6.10) .. (4.50,5.70)
      .. controls (7.80,5.30) and (7.80,2.90) .. (7.80,0.30);
    \draw[fill=white] (0.70,0.00) rectangle (3.60,0.60);
    \node[inner sep=0pt] at (2.15,0.30) {$n$};
    \draw[fill=white] (1.50,3.40) rectangle (4.70,4.00);
    \node[inner sep=0pt] at (3.10,3.70) {$n-k+1$};
    \draw[fill=white] (2.80,7.80) rectangle (6.00,8.40);
    \node[inner sep=0pt] at (4.40,8.10) {$n-k+1$};
    \draw[fill=white] (3.60,11.30) rectangle (6.40,11.90);
    \node[inner sep=0pt] at (5.00,11.60) {$n$};
  \end{scope}
\end{tikzpicture}
}
        \caption{Following anti-symmetric fusion with symmetric fusion}
        \label{fig:placeholder}
    \end{figure}
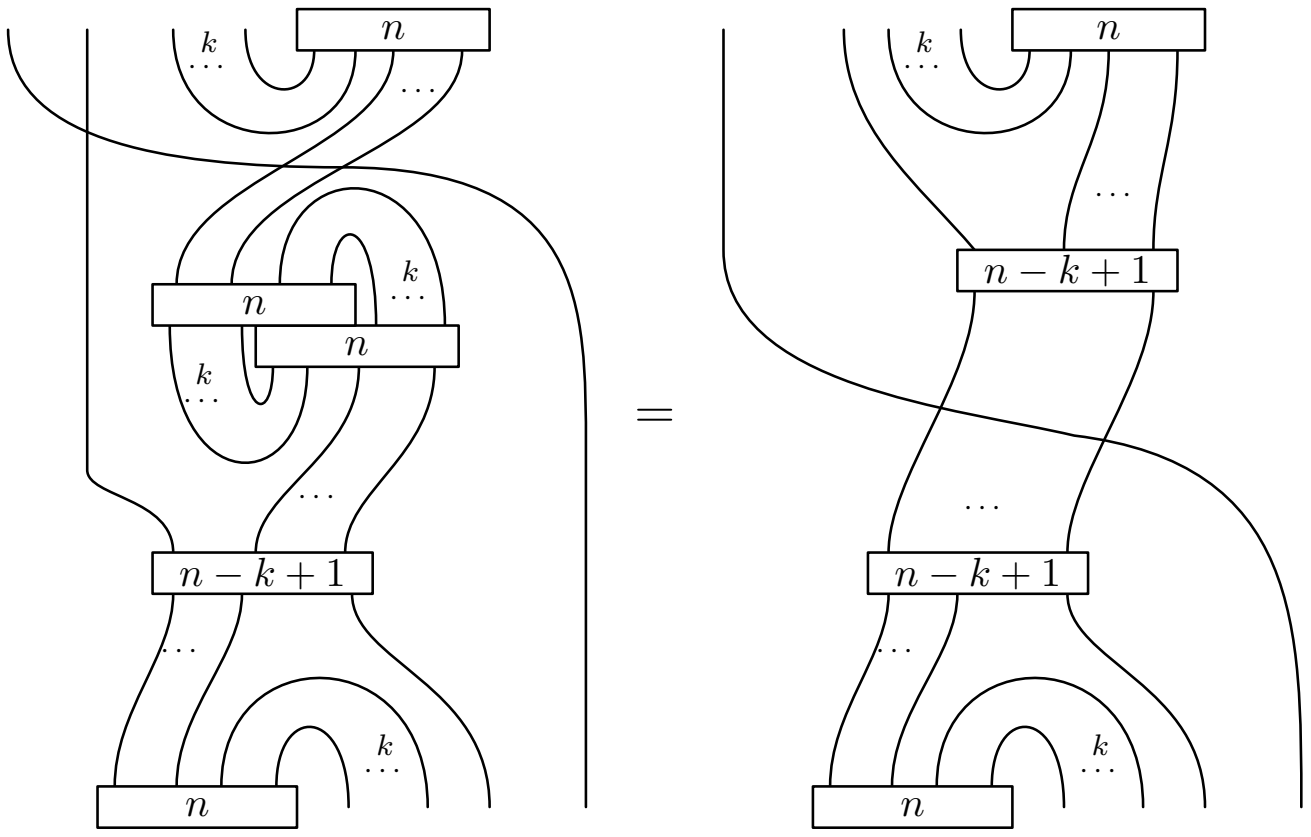

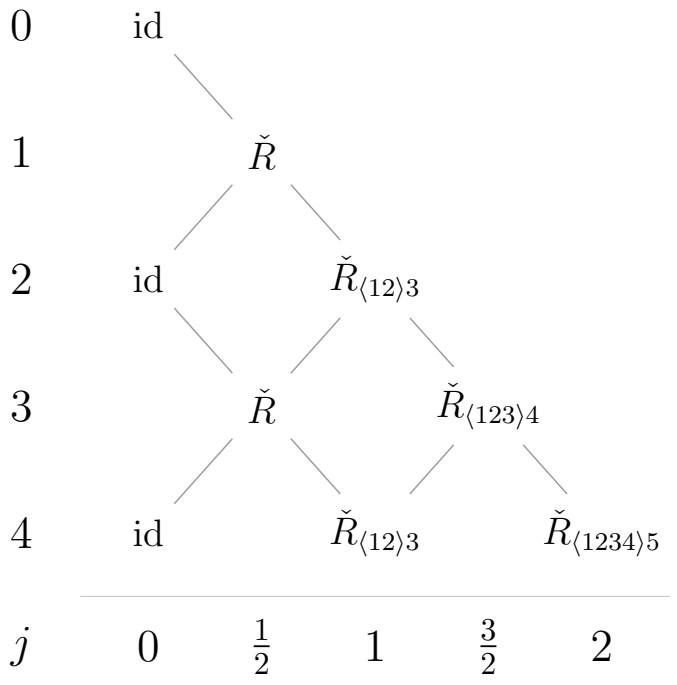
\begin{figure}[H]
    \centering
 \scalebox{0.6}{\begin{tikzpicture}[
  x=1cm,
  y=1cm,
  baseline=(current bounding box.center),
  branch/.style={
    draw=black!40,
    line width=0.45pt
  },
  fused vertex/.style={
    font=\large,
    inner sep=3pt,
    outer sep=2pt
  },
  axis label/.style={
    font=\Large,
    inner sep=0pt
  }
]

  \node[fused vertex] (v0)
    at (0,5.6) {$\mathrm{id}$};

  \node[fused vertex] (v1)
    at (1.25,4.2) {$\check{R}$};

  \node[fused vertex] (v20)
    at (0,2.8) {$\mathrm{id}$};

  \node[fused vertex] (v21)
    at (2.5,2.8) {$\check{R}_{\langle 12\rangle 3}$};

  \node[fused vertex] (v30)
    at (1.25,1.4) {$\check{R}$};

  \node[fused vertex] (v31)
    at (3.75,1.4) {$\check{R
}_{\langle 123\rangle 4}$};

  \node[fused vertex] (v40)
    at (0,0) {$\mathrm{id}$};

  \node[fused vertex] (v41)
    at (2.5,0) {$\check{R}_{\langle 12\rangle 3}$};

  \node[fused vertex] (v42)
    at (5,0) {$\check{R
    }_{\langle 1234\rangle 5}$};

  \foreach \from/\to in {
    v0/v1,
    v1/v20, v1/v21,
    v20/v30, v21/v30, v21/v31,
    v30/v40, v30/v41, v31/v41, v31/v42%
  }{
    \draw[branch] (\from) -- (\to);
  }

  \foreach \level/\height in {
    0/5.6,
    1/4.2,
    2/2.8,
    3/1.4,
    4/0
  }{
    \node[axis label] at (-1.4,\height) {$\level$};
  }

  \draw[black!22,line width=0.35pt]
    (-0.75,-0.7) -- (5.75,-0.7);

  \node[axis label] at (-1.4,-1.25) {$j$};
  \node[axis label] at (0,-1.25)    {$0$};
  \node[axis label] at (1.25,-1.25) {$\frac{1}{2}$};
  \node[axis label] at (2.5,-1.25)  {$1$};
  \node[axis label] at (3.75,-1.25) {$\frac{3}{2}$};
  \node[axis label] at (5,-1.25)    {$2$};

\end{tikzpicture}}
    \caption{Bratteli diagram of fused $\check{R}$ matrices }
    \label{fig:full r matrix bratteli}
\end{figure}

We have gathered all building blocks, to be able to recursively define any fused Temperley-Lieb $\check{R}$-matrix.
   Any fused $\check{R}$-matrix can be obtained  by taking the expression at the special point $\check{R}(x)$ and drawing a line through its center. The general structure of any such object will have a symmetrically fused $\check{R}$ at its center, bracketed by the accumulated complement projectors, keeping track of the fusion path. The left and right brackets are each other's inverses up to transposition, which formalizes the similarity between the vertical vertices in figure \ref{fig:full r matrix bratteli}.  

\begin{remark}
    It is interesting to note that most fusion paths will lead to trivial $\check{R}$ matrices, that are either themselves equal to zero or solve a YBE equal to zero.
\end{remark}
Below, fusion path restrictions are listed which will lead to non-trivial fused $\check{R}$-matrices.

\paragraph{Restrictions}

As a starting point, we considered the anti-symmetric fusion in example \ref{antisymetric example 1} and ask now how a possible fusion path may be continued. As we will see, introducing anti-symmetric fusion in any fusion path drastically limits the possibilities. 
It will also not lead to new $\check{R}$ matrices, it will lead us to prior solutions embedded in fused spaces.
\begin{example}
\label{example: fusion initialized by antisymm}
    Let $\check{R}$ be the $TL(q)$ solution to the YBE and $\check{R}_{[12]3}$ the anti-symmetrically fused matrix built from it. Using this as a starting point there is only one possible fusion path. At each odd level we find:
    \begin{align}
        \label{eq:R when antisymm fused}\check{R}_{[1\langle2]\dots  ]2n+1\rangle2n+2}= \check{R}_{12}(u)e_{2n+1}\dots e_3\;e_{2n}\dots e_2\; e_{2n-1}\dots e_1
    \end{align}
    Which is isomorphic to $\check{R}_{12}.$\\
    At each even level we find:
    \begin{align}
    \label{eq:unit}
        \check{R}_{[1\langle2]\dots \rangle2n ]2n+1}= e_{2n}\dots e_2\; e_{2n-1}\dots e_1
    \end{align}
    which is the identity in the fused space.
\end{example}
\begin{proof}
    The exact forms \ref{eq:unit}, \ref{eq:R when antisymm fused} follow immediately from the definition. They can also be seen  diagrammatically in figures \ref{fig:antisymetric fused R} and \ref{fig:unit antisymmetric}, which follow the construction \ref{fig:diagram fusion procedure}.

\par\medskip
\begingroup

\captionsetup{
  font=small,
  skip=5pt,
  justification=centering
}

\edef\FusionLeftWidth{\the\dimexpr0.66\linewidth\relax}
\edef\FusionRightWidth{\the\dimexpr0.30\linewidth\relax}
\edef\FusionFigureGap{\the\dimexpr0.025\linewidth\relax}

\noindent
\makebox[\linewidth][c]{%
%
\begin{minipage}[c]{\FusionLeftWidth}
  \centering

  \scalebox{0.5}{%
    \begin{tikzpicture}[
      x=0.9cm,
      y=0.9cm,
      line width=0.75pt,
      line cap=round,
      line join=round,
      baseline=(current bounding box.center)
    ]

      \foreach \panelX in {0,7.2}{
        \begin{scope}[shift={(\panelX,0)}]

          \draw (1.50,5.80)
            .. controls (1.50,5.00) and (2.20,5.00)
            .. (2.20,5.80);

          \draw (4.25,5.80)
            .. controls (4.25,5.00) and (4.95,5.00)
            .. (4.95,5.80);

          \node at (3.22,5.40) {$\cdots$};

          \draw (0.55,0)
            .. controls (0.55,0.80) and (1.25,0.80)
            .. (1.25,0);

          \draw (3.20,0)
            .. controls (3.20,0.80) and (3.90,0.80)
            .. (3.90,0);

          \node at (2.22,0.28) {$\cdots$};

        \end{scope}
      }

      \draw (0,5.80)
        .. controls (0,3.65) and (1.85,3.75)
        .. (3.80,3.75)
        .. controls (5.15,3.75) and (5.30,3.10)
        .. (5.30,0);

      \draw (0.70,5.80) -- (0.70,2.15)
        .. controls (0.70,1.15) and (4.55,1.90)
        .. (4.55,0);

      \draw (1.80,2.70)
        ellipse [x radius=0.34,y radius=0.43];

      \node at (2.95,2.70) {$\cdots$};

      \draw (4.10,2.70)
        ellipse [x radius=0.34,y radius=0.43];

      \node[font=\Large] at (6.25,2.90) {$\approx$};

      \begin{scope}[shift={(7.2,0)}]

        \draw (0,5.80)
          .. controls (0,3.10) and (0.45,2.75)
          .. (1.70,2.75)
          .. controls (2.55,2.75) and (3.00,3.30)
          .. (3.70,3.05)
          .. controls (4.90,2.62) and (5.30,1.55)
          .. (5.30,0);

        \draw (0.70,5.80)
          .. controls (0.70,4.10) and (1.00,3.80)
          .. (2.30,3.05)
          .. controls (3.65,2.30) and (4.55,2.20)
          .. (4.55,0);

      \end{scope}

    \end{tikzpicture}%
  }

  
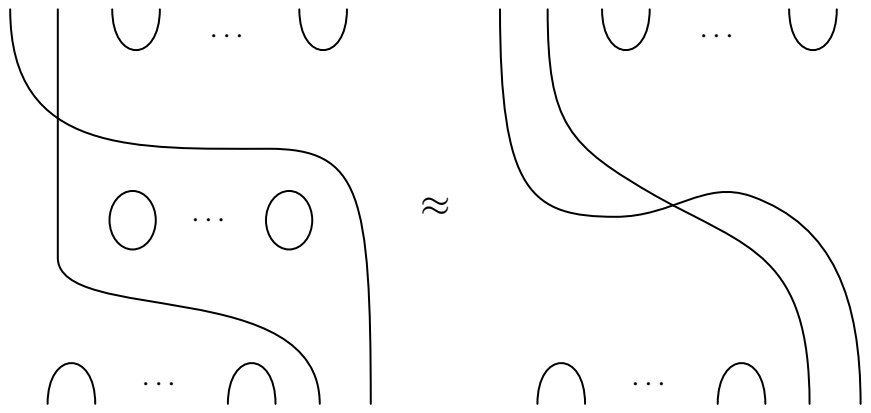
\captionof{figure}{
    Diagrammatic calculation of
    $\check{R}_{[1\langle2]\dots]2n+1\rangle2n+2}$
  }
  \label{fig:antisymetric fused R}

  \par\vspace{1.2em}

  \scalebox{0.5}{%
    \begin{tikzpicture}[
      x=0.9cm,
      y=0.9cm,
      line width=0.75pt,
      line cap=round,
      line join=round,
      baseline=(current bounding box.center)
    ]

      \foreach \panelX in {0,7.2}{
        \begin{scope}[shift={(\panelX,0)}]

          \foreach \capX in {0.55,3.70}{
            \draw (\capX,0)
              .. controls (\capX,0.80)
                      and ({\capX+0.70},0.80)
              .. ({\capX+0.70},0);
          }

          \node at (2.47,0.28) {$\cdots$};

        \end{scope}
      }

      \foreach \cupX in {2.15,4.25}{
        \draw (\cupX,5.80)
          .. controls (\cupX,5.00)
                  and ({\cupX+0.70},5.00)
          .. ({\cupX+0.70},5.80);
      }

      \node at (3.55,5.40) {$\cdots$};

      \draw (0,5.80)
        .. controls (0,4.55) and (0.95,4.10)
        .. (1.70,3.95)
        .. controls (2.45,3.80) and (3.15,4.10)
        .. (3.70,3.95)
        .. controls (5.10,3.55) and (5.30,2.50)
        .. (5.30,0);

      \draw (0.75,5.80) -- (0.75,2.15)
        .. controls (0.75,1.35) and (1.45,1.35)
        .. (1.45,2.15)
        .. controls (1.45,2.95) and (2.15,2.95)
        .. (2.15,2.15);

      \draw (1.55,5.80)
        .. controls (1.55,4.60) and (2.05,4.45)
        .. (3.20,4.05)
        .. controls (4.10,3.73) and (4.35,3.35)
        .. (4.35,2.15)
        .. controls (4.35,1.35) and (3.65,1.35)
        .. (3.65,2.15)
        .. controls (3.65,2.95) and (2.95,2.95)
        .. (2.95,2.15);

      \node at (2.55,2.42) {$\cdots$};
      \node at (2.55,1.80) {$\cdots$};

      \node[font=\Large] at (6.25,2.90) {$\approx$};

      \begin{scope}[shift={(7.2,0)}]

        \foreach \cupX in {1.45,4.25}{
          \draw (\cupX,5.80)
            .. controls (\cupX,5.00)
                    and ({\cupX+0.70},5.00)
            .. ({\cupX+0.70},5.80);
        }

        \node at (3.20,5.40) {$\cdots$};

        \draw (0,5.80)
          .. controls (0,3.65) and (0.75,3.55)
          .. (2.75,2.95)
          .. controls (4.75,2.35) and (5.30,1.80)
          .. (5.30,0);

      \end{scope}

    \end{tikzpicture}%
  }

  \captionof{figure}{
    Diagrammatic calculation of
    $\check{R}_{[1\langle2]\dots\rangle 2n]2n+1}$
  }
  \label{fig:unit antisymmetric}

\end{minipage}%
\hspace{\FusionFigureGap}%

\begin{minipage}[c]{\FusionRightWidth}
  \centering

  \scalebox{0.75}{%
    \begin{tikzpicture}[
      x=1cm,
      y=1cm,
      baseline=(current bounding box.center),
      branch/.style={
        draw=black!40,
        line width=0.45pt
      },
      fused vertex/.style={
        font=\large,
        inner sep=3pt,
        outer sep=2pt
      },
      axis label/.style={
        font=\Large,
        inner sep=0pt
      }
    ]

      \node[fused vertex] (v0) at (0,5.6)
        {$\mathrm{id}$};

      \node[fused vertex] (v1) at (1.25,4.2)
        {$\check{R}$};

      \node[fused vertex] (v2) at (0,2.8)
        {$\mathrm{id}$};

      \node[fused vertex] (v3) at (1.25,1.4)
        {$\check{R}$};

      \node[fused vertex] (v4) at (0,0)
        {$\mathrm{id}$};

      \foreach \from/\to in {
        v0/v1,
        v1/v2,
        v2/v3,
        v3/v4%
        }{
        \draw[branch] (\from) -- (\to);
      }

      \foreach \level/\height in {
        0/5.6,
        1/4.2,
        2/2.8,
        3/1.4,
        4/0
      }{
        \node[axis label] at (-1.4,\height) {$\level$};
      }

      \draw[black!22,line width=0.35pt]
        (-0.75,-0.7) -- (2,-0.7);

      \node[axis label] at (-1.4,-1.25) {$j$};
      \node[axis label] at (0,-1.25) {$0$};
      \node[axis label] at (1.25,-1.25) {$\frac{1}{2}$};

    \end{tikzpicture}%
  }

  \captionof{figure}{
    The only possible fusion path, when starting
    with an anti-symmetric fusion.
  }
  \label{fig:fusion path initial antisym}

\end{minipage}%
}

\par
\endgroup
\medskip

Finally to argue why there cannot be another fusion path.
At even levels, there is trivially only one way and that is
symmetric fusion. At each odd level one might also define a
symmetric fusion leading to
$\check{R}_{[1\langle 2]34\rangle5}$, this matrix however is a
trivial solution to the YBE, as it sets the equation to zero.
No further fusion is possible from there.
\end{proof}
This holds in general, whenever the identity is reached, there is only one fusion path going forward.
Even when we do not fuse all the way down, every antisymmetric fusion comes with restrictions to non-trivial $\check{R}$-matrices, as it has the potential to annihilate coming symmetric projectors.
A general rule is the following: Let $k$ be the lowest number of  symmetrically fused strands, then $k$ is the maximum number of strands that may be added symmetrically.

\section{Fusion Hierarchies}\label{sec:Fusion-hierarchy}

By considering the fused $R$-matrices, one can generate a larger set of commuting operators that can often be used to solve the original model. 

\subsection{Lax and Monodromy matrices}
To define Lax operators and monodromy matrices we need to introduce unchecked $R$-matrices
\begin{align}
  \label{eq:56}
  R_{\vev{1\dots k},k+1}(u) = P_{k+1,\vev{1\dots k}} \Rc_{\vev{1\dots k},k+1}(u),
\end{align}
where
\begin{align}
  \label{eq:57}
  P_{\vev{1\dots k},k+1} = (\unit \ot p_k)\prod_{j=1}^{k}  P_{j,j+1} (p_k\ot \unit), \qquad P_{k+1,\vev{1\dots k}} = (p_k\ot \unit)\prod_{j=k}^{1}  P_{j,j+1} (\unit \ot p_k).
\end{align}
These $R$-matrices can be interpreted as Lax operators with fused auxiliary spaces:
\begin{align}
    \La_{\vev{k},j}(u)=R_{\vev{1\dots k},j}(u).
\end{align}
From these operators, one can introduce the fused monodromy matrices
\begin{align}
    T_{\vev{k}}(u)= \La_{\vev{k},N}(u)\La_{\vev{k},N-1}(u)\cdots\La_{\vev{k},1}(u).
\end{align}
And the fused transfer matrices
\begin{align}
    t_{\vev{k}}(u)= \tr_{\vev{k}}\left[ T_{\vev{k}}(u)\right].
\end{align}
The trace over the fused space is defined by closing the fused strands and reducing the diagrams using the TL relations. Notice that the Yang-Baxter equations imply that the fused transfer matrices commute
\begin{align}
   [ t_{\vev{k}}(u),t_{\vev{n}}(v)] = 0.
\end{align}

\begin{figure}[H]
\centering
\begingroup

\def\nAuxStrands{4}

\newcommand{\FusedAuxLevel}[1]{%
 \pgfmathsetmacro{\auxy}{
  .36*(#1-(\nAuxStrands+1)/2)/max(1,\nAuxStrands-1)}}

\newcommand{\FusedAuxBundle}[2]{%
 \foreach \s in {1,...,\nAuxStrands}{
  \FusedAuxLevel{\s}
  \draw[auxstrand] (#1,\auxy)--(#2,\auxy);}}

\newcommand{\FusedAuxProjector}[1]{%
 \draw[projector]
  ({#1-.25},-.32) rectangle ({#1+.25},.32);
 \node at (#1,0){$k$};}

\begin{tikzpicture}[
 scale=.8,line width=.6pt,
 every node/.style={font=\scriptsize},
 auxstrand/.style={line width=.5pt},
 auxreturn/.style={
  line width=.5pt,dash pattern=on 2pt off 1.5pt},
 projector/.style={
  draw,fill=white,line width=.6pt}
]

\begin{scope}
 \draw (1.2,-1)--(1.2,1);
 \node[below] at (1.2,-1){$j$};

 \FusedAuxBundle{-.3}{2.2}
 \FusedAuxProjector{.15}

 \node[above] at (2.0,.32){$\langle k\rangle$};
 \node at (1.0,-2.0)
  {\small$\mathcal L_{\langle k\rangle,j}(u)$};
\end{scope}

\begin{scope}[shift={(4.3,0)}]
 \foreach \j/\ell in {1/1,2/2,4/N}{
  \draw (\j,-1)--(\j,1);
  \node[below] at (\j,-1){$\ell$};
 }
 \node at (3,.60){$\cdots$};

 \FusedAuxBundle{-.3}{5.0}
 \FusedAuxProjector{.15}

 \node at (2.4,-2.0)
  {\small$T_{\langle k\rangle}(u)$};
\end{scope}

\begin{scope}[shift={(11.3,0)}]

 \foreach \s in {1,...,\nAuxStrands}{
  \FusedAuxLevel{\s}
  \pgfmathsetmacro{\auxradius}{.375-\auxy}
  \draw[auxreturn]
   ({.65-\auxradius},.375)
   arc[start angle=180,end angle=90,radius=\auxradius]
   --(4.35,{.75-\auxy})
   arc[start angle=90,end angle=0,radius=\auxradius];
 }

 \foreach \j/\ell in {1/1,2/2,4/N}{
  \draw[preaction={draw=white,line width=2pt}]
   (\j,-1.1)--(\j,1.1);
  \node[below] at (\j,-1.1){$\ell$};
 }
 \node at (3,1.25){$\cdots$};

 \foreach \s in {1,...,\nAuxStrands}{
  \FusedAuxLevel{\s}
  \pgfmathsetmacro{\auxradius}{.375-\auxy}
  \draw[auxstrand]
   ({.65-\auxradius},.375)
   arc[start angle=180,end angle=270,radius=\auxradius]
   --(4.35,\auxy)
   arc[start angle=270,end angle=360,radius=\auxradius];
 }

 \FusedAuxProjector{3.0}

 \node at (2.5,-2.0)
  {\small$t_{\langle k\rangle}(u)$};
\end{scope}

\end{tikzpicture}
\endgroup

\caption{The fused Lax operator, monodromy matrix and transfer matrix.
The auxiliary bundles carry $k$ fundamental strands with spectral
parameters $u,u+x,\dots,u+(k-1)x$. Each box labelled $k$ denotes the
projector onto the fused auxiliary space. For the transfer matrix the
bundle closes around the periodic chain; the dashed return strands
run behind the chain.}
\label{fig:transfer}
\end{figure}
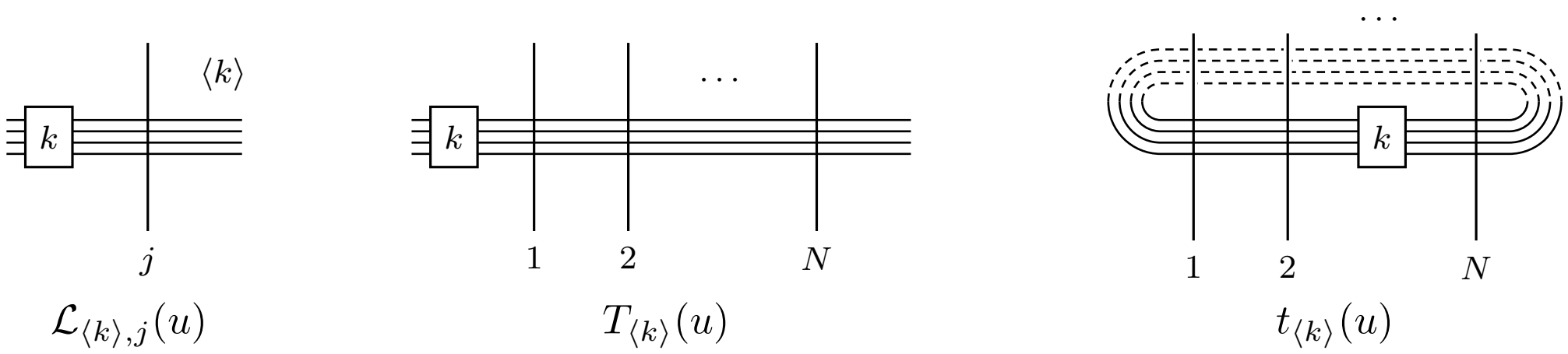

\subsection{Fusion hierarchy}
The fusion properties of the $R$-matrices can be used to determine fusion rules for the higher spin transfer matrices. To illustrate how this works we present the argument for the fusion of two fundamental transfer matrices.
The main idea is that the product of two Lax operators-matrix at special values of the spectral parameters has a particular upper triangular form. 
\begin{equation}
    R_{1a}(u) R_{2a}(u+x)= \sin(u+x)\La_{\vev{2} a}(u) + R_{1a}(u)R_{2a}(u+x)\,(\unit- p_2)\otimes \unit_a.
\end{equation}
This implies a triangular form for the product of two monodromy matrices
\begin{align}
    T_1(u) T_2(u+
    x)&= \sin(u+x)^N T_{\vev{2} }(u) +T_{1}(u)T_{2}(u+x)\,(\unit- p_2)\\
   &= \sin(u+x)^N T_{\vev{2} }(u) +p_2T_{1}(u)T_{2}(u+x)\,(\unit- p_2) +\phi (u)(\unit- p_2) .
\end{align}
Here we take the projectors to only act on the auxiliary spaces. The middle term is off-diagonal in the auxiliary spaces so it vanishes once we take the trace.

At this point it is useful to introduce the following quantity which will appear many times 
\begin{equation}
   \phi(u) e_1\,:=  e_1 T_{1}(u)T_{2}(u+x).
\end{equation}
This may be expressed as a product of capped-off Lax-operators and they are computed from the following TL diagram:
\begingroup
\tikzset{
  qdet diagram/.style={
    x=.86cm,y=.86cm,line width=.65pt,
    line cap=round,line join=round,
    baseline={([yshift=-.5ex]current bounding box.center)}
  },
  qdet vertex/.style={circle,fill=black,minimum size=4pt,inner sep=0pt},
  qdet label/.style={font=\scriptsize,inner sep=2pt}
}

\newcommand{\qdetSideArc}[2]{%
  \draw (#1,.46)
    .. controls ({#1+(#2)},.46) and ({#1+(#2)},-.46)
    .. (#1,-.46);%
}

\newcommand{\qdetUnchecked}[1]{%
  \begin{tikzpicture}[qdet diagram]
    \draw (-1.02,.46)--(1.02,.46) (-1.02,-.46)--(1.02,-.46);
    \draw (0,-1.16)--(0,1.16);
    \qdetSideArc{1.02}{.60}
    \qdetSideArc{2.13}{-.60}
    #1
    \node[qdet vertex] at (0,.46) {};
    \node[qdet vertex] at (0,-.46) {};
    \node[qdet label,above left] at (-.04,.51) {$\mathcal{L}_{1a}(u)$};
    \node[qdet label,below left] at (-.04,-.73) {$\mathcal{L}_{2a}(u+x)$};
    \node[qdet label,right] at (2.13,.46) {$1$};
    \node[qdet label,right] at (2.13,-.46) {$2$};
    \node[qdet label,above] at (0,1.16) {$a$};
    \node[qdet label,below] at (0,-1.16) {$a$};
  \end{tikzpicture}%
}

\newcommand{\qdetOpenInput}{%
  \node[qdet label,left] at (-1.02,.46) {$1$};
  \node[qdet label,left] at (-1.02,-.46) {$2$};%
}

\newcommand{\qdetSingletInput}{%
  \qdetSideArc{-1.02}{-.60}%
  \qdetSideArc{-2.13}{.60}%
  \node[qdet label,left] at (-2.13,.46) {$1$};
  \node[qdet label,left] at (-2.13,-.46) {$2$};%
}

\[
  \qdetUnchecked{\qdetOpenInput}
  \;=\; \frac{1}{[2]_q}\,\qdetUnchecked{\qdetSingletInput}
\]
\endgroup
The bubble on the right-hand side is computable in terms of $\check{R}(u)$ by tilting the diagram to the left.
\begingroup
\tikzset{
  qdet diagram/.style={
    x=.86cm,y=.86cm,line width=.65pt,
    line cap=round,line join=round,
    baseline={([yshift=-.5ex]current bounding box.center)}
  },
  qdet vertex/.style={circle,fill=black,minimum size=4pt,inner sep=0pt},
  qdet label/.style={font=\scriptsize,inner sep=2pt}
}

\newcommand{\qdetSideArc}[2]{%
  \draw (#1,.46)
    .. controls ({#1+(#2)},.46) and ({#1+(#2)},-.46)
    .. (#1,-.46);%
}

\newcommand{\qdetUnchecked}[1]{%
  \begin{tikzpicture}[qdet diagram]
    \draw (-1.02,.46)--(1.02,.46) (-1.02,-.46)--(1.02,-.46);
    \draw (0,-1.16)--(0,1.16);
    \qdetSideArc{1.02}{.60}
    \qdetSideArc{2.13}{-.60}
    #1
    \node[qdet vertex] at (0,.46) {};
    \node[qdet vertex] at (0,-.46) {};
    \node[qdet label,above left] at (-.04,.51) {$\mathcal{L}_{1a}(u)$};
    \node[qdet label,below left] at (-.04,-.51) {$\mathcal{L}_{2a}(u+x)$};
    \node[qdet label,right] at (2.13,.46) {$1$};
    \node[qdet label,right] at (2.13,-.46) {$2$};
    \node[qdet label,above] at (0,1.16) {$a$};
    \node[qdet label,below] at (0,-1.16) {$a$};
  \end{tikzpicture}%
}

\newcommand{\qdetSingletInput}{%
  \qdetSideArc{-1.02}{-.60}%
  \qdetSideArc{-2.13}{.60}%
  \node[qdet label,left] at (-2.13,.46) {$1$};
  \node[qdet label,left] at (-2.13,-.46) {$2$};%
}

\newcommand{\qdetChecked}{%
  \begin{tikzpicture}[qdet diagram]
    \coordinate (qdet upper) at (.93,.36);
    \coordinate (qdet lower) at (1.47,-.36);
    \draw (2.40,-1.60)--(0,1.60);
    \draw (qdet lower)
      .. controls (1.87,-.04) and (2.22,.57) .. (2.02,.81)
      .. controls (1.82,1.05) and (1.25,.68) .. (qdet upper)
      .. controls (.61,.04) and (.18,-.59) .. (.37,-.81)
      .. controls (.56,-1.03) and (1.07,-.68) .. (qdet lower);
    \draw (0,-1.60)
      .. controls (0,-1.04) and (.75,-1.04) .. (.75,-1.60);
    \draw (1.65,1.60)
      .. controls (1.65,1.04) and (2.40,1.04) .. (2.40,1.60);
    \node[qdet vertex] at (qdet upper) {};
    \node[qdet vertex] at (qdet lower) {};
    \node[qdet label,left] at (.73,.40) {$\check{R}_{12}(u)$};
    \node[qdet label,right] at (1.67,-.40) {$\check{R}_{2a}(u+x)$};
    \node[qdet label,below] at (0,-1.60) {$1$};
    \node[qdet label,below] at (.75,-1.60) {$2$};
    \node[qdet label,below] at (2.40,-1.60) {$a$};
    \node[qdet label,above] at (0,1.60) {$a$};
    \node[qdet label,above] at (1.65,1.60) {$1$};
    \node[qdet label,above] at (2.40,1.60) {$2$};
  \end{tikzpicture}%
}

\[
  \frac{1}{[2]_q}\,\qdetUnchecked{\qdetSingletInput}
  \;=\; \frac{P_{2a}P_{12}}{[2]_q}\,\qdetChecked
\]
\endgroup

 A simple calculation gives the value of the bubble to be
\begin{equation}
    e_2 \check{R}_1(u) \check{R}_2(u+x)= -\sin(u) \sin(2x+u) e_2 e_1,
\end{equation}
and we get one such factor for each site of the chain giving
\begin{equation}
    \phi(u)= \left(- \sin(u) \sin (2x+u)\right)^N.
\end{equation}
This shows that the operator $\phi(u)$ acts as the identity on the physical space, so it commutes with $T(u)$. For this reason it makes sense to call $\phi(u)$ the quantum determinant of $T(u)$ even when $T(u)$ does not have an obvious matrix structure in the auxiliary space.
Taking the trace of a product of monodromy matrices with the appropriate shift in spectral parameter gives
\begin{align}
    t(u) t(u+x)= \tr_{12}[ T_1(u) T_2(u+x)]=\sin(u+x)^N t_{\vev{2}}(u) + \phi(u) .
\end{align}

All higher relations of this type are obtained similarly. First we use the triangularity property (YBE+ fusion)
\begin{equation}
    T_{\vev{k}}(u) T(u+ kx)= \sin(u+kx)^N T_{\vev{k+1}}(u)+  T_{\vev{k}}(u) T(u+k x)\bar{p}_{k+1}+ \text{off-diagonal}.
\end{equation}
The barred operators $\bar{p}_{k+1}$ are the complementary projectors to $p_{k+1}$ defined by
\begin{equation}
   = \bar{p}_{k+1} :=\frac{[k]}{[k+1]}(  p_{k}\otimes \unit) e_{k}  (p_{k}\otimes \unit).
\end{equation}
These are analogous to the intertwiners $Q_n$ but for unchecked $R$ matrices. 
Combining cyclicity of the trace with the consistency of fusion allows us to rewrite the second term in the right-hand side in terms of lower monodromy matrices and a quantum determinant:
\begin{equation}
\begin{aligned}
 \tr[T_{\vev{k}}(u) T(u+kx)\bar{p}_{k+1}] 
 &=\frac{[k]}{[k+1]}\frac{\phi\left(u+(k-1)x\right)}{\sin\left(u+(k-1)x\right)^N}\tr[\,T_{\vev{k-1}}(u)e_k (p_{k}\otimes \unit) ]\\
 &=\left[-\sin\left(u+(k+1)x\right)\right]^N\,t_{\vev{k-1}}(u)\\
\end{aligned} 
\end{equation}
Putting everything together gives a set of recursion relations for the fused transfer matrices:
\begin{equation}
    t_{\vev{k}}(u)\, t(u+kx)= \sin(u+kx)^N\,t_{\vev{k+1}}(u) + \left[-\sin\left(u+(k+1)x\right)\right]^N \, t_{\vev{k-1}}(u).
\end{equation}
\paragraph{Hirota form}
 The $tt$-relations described above are three term recursion formulas for $t_{\vev{k+1}}(u)$ in terms of $t(u)$. Since all of these operators are mutually commuting we can treat them as scalars, or equivalently consider their eigenvalues. The solution to these type of recursion relations have well-known solutions in terms of determinants of tri-diagonal matrices, for instance from the study of orthogonal polynomials; for a textbook review of the subject see for instance \cite{Khrushchev2008}. Taking the cofactor expansion of these determinants gives distinct forms for the recursion relations which are often useful. A particularly symmetric form of the recursion relations is found in terms of the shifted operators $\tau_{\vev{k}}(u)=t_{\vev{k}}(u-\frac{k-1}{2}x)$ :
\begin{align}
    \tau_{\vev{k}}(u+\tfrac{x}{2}) \tau_{\vev{k}}(u-\tfrac{x}{2})&= \tau_{\vev{k+1}}(u)\tau_{\vev{k-1}}(u)+ \Phi_k(u),\\
    \Phi_k(u)&=(-1)^{kN}\left[\sin\left(u-\frac{k}{2}x\right)\sin\left(u+\frac{k+2}{2}x\right)\right]^{N}.
\end{align}
These are a set of Hirota equations which can be interpreted as a discretized version of the 2D Toda lattice \cite{Zabrodin:1996vm}. The detailed derivation of these relations is known in the context of quantum integrable spin chains so we refer the reader to \cite{Zabrodin:1996vm} for a detailed derivation. The advantage of this description is that solutions to these equations can be found by solving an auxiliary set of linear $TQ$-relations. Since the arguments to derive these relations can be made purely in categorical language, this allows us to define Baxter $TQ$-relations for general TL-models which do not necessarily have local descriptions in terms of spin chains, such as anyonic chains. In such cases it is important to be careful with defining proper boundary conditions for the periodic chain which leads to twisted sectors as already observed in \cite{Blakeney:2025ext}. Properly taking these conditions into account leads to twisted versions of Baxter's equations for models based on fusion categories. We leave this to future work. 

\section{Double Fusion - BMW models}\label{sec:BMW}

\begin{figure}[H]
    \centering
    
\begin{tikzpicture}[
  x=0.7cm,
  y=0.7cm,
  line width=0.6pt,
  line cap=round,
  line join=round,
  baseline=(current bounding box.center),
  every node/.style={font=\small}
]

\begin{scope}[shift={(-0.25,0)}]

  \draw (0.50,1.15)
    .. controls (0.50,2.05) and (1.95,2.40)
    .. (1.95,3.30);

  \draw (0.76,1.15)
    .. controls (0.76,2.05) and (2.21,2.40)
    .. (2.21,3.30);

  \draw (1.94,1.15)
    .. controls (1.94,2.05) and (3.39,2.40)
    .. (3.39,3.30);

  \draw (2.20,1.15)
    .. controls (2.20,2.05) and (3.65,2.40)
    .. (3.65,3.30);

  \node[inner sep=0pt] at (1.50,1.55) {$\cdots$};

  \draw (0.35,3.80)
    .. controls (0.35,2.35) and (3.35,2.35)
    .. (3.35,0.65);

  \draw (0.80,3.80)
    .. controls (0.80,2.35) and (3.80,2.35)
    .. (3.80,0.65);

  \draw (1.95,3.80) -- (1.95,4.35);
  \draw (2.21,3.80) -- (2.21,4.35);
  \draw (3.39,3.80) -- (3.39,4.35);
  \draw (3.65,3.80) -- (3.65,4.35);

  \node[inner sep=0pt] at (2.80,4.08) {$\cdots$};

  \draw (0.50,0.65) -- (0.50,0.10);
  \draw (0.76,0.65) -- (0.76,0.10);
  \draw (1.94,0.65) -- (1.94,0.10);
  \draw (2.20,0.65) -- (2.20,0.10);

  \node[inner sep=0pt] at (1.35,0.35) {$\cdots$};

  \draw[fill=white]
    (0.25,0.65) rectangle (2.45,1.15);
  \node at (1.35,0.90) {$2n-2$};

  \draw[fill=white]
    (1.70,3.30) rectangle (3.90,3.80);
  \node at (2.80,3.55) {$2n-2$};

\end{scope}

\node[font=\large,inner sep=0pt]
  at (4.25,2.225) {$\approx$};

\node[inner sep=0pt]
  at (5.35,2.225) {$A(u)$};

\begin{scope}[shift={(5.80,0)}]

  \draw (0.50,1.15)
    .. controls (0.50,2.05) and (2.32,2.40)
    .. (2.32,3.30);

  \draw (0.76,1.15)
    .. controls (0.76,2.05) and (2.58,2.40)
    .. (2.58,3.30);

  \draw (1.18,1.15)
    .. controls (1.18,2.05) and (3.12,2.40)
    .. (3.12,3.30);

  \draw (1.44,1.15)
    .. controls (1.44,2.05) and (3.38,2.40)
    .. (3.38,3.30);

  \draw (0.35,3.75)
    .. controls (0.35,2.65) and (1.65,2.55)
    .. (2.08,3.30);

  \draw (0.78,3.75)
    .. controls (0.78,2.95) and (1.43,2.90)
    .. (1.83,3.30);

  \draw (1.75,1.15)
    .. controls (1.75,2.20) and (3.70,2.20)
    .. (3.70,0.65);

  \draw (2.05,1.15)
    .. controls (2.05,1.82) and (3.10,1.82)
    .. (3.10,0.65);

  \draw (0.50,0.65) -- (0.50,0.10);
  \draw (0.76,0.65) -- (0.76,0.10);
  \draw (1.94,0.65) -- (1.94,0.10);
  \draw (2.20,0.65) -- (2.20,0.10);

  \node[inner sep=0pt] at (1.35,0.35) {$\cdots$};

  \draw[fill=white]
    (0.25,0.65) rectangle (2.45,1.15);
  \node at (1.35,0.90) {$2n-2$};

  \draw[fill=white]
    (1.70,3.30) rectangle (3.90,3.80);
  \node at (2.80,3.55) {$2n-2$};

\end{scope}

\node[font=\large,inner sep=0pt]
  at (10.30,2.225) {$+$};

\node[inner sep=0pt]
  at (11.40,2.225) {$B(u)$};

\begin{scope}[shift={(12.10,0)}]

  \draw (0.30,0.10) -- (0.30,4.35);
  \draw (0.55,0.10) -- (0.55,4.35);

  \draw (1.10,0.10) -- (1.10,4.35);
  \draw (1.35,0.10) -- (1.35,4.35);

  \draw (2.05,0.10) -- (2.05,4.35);
  \draw (2.30,0.10) -- (2.30,4.35);

  \draw (2.85,0.10) -- (2.85,4.35);
  \draw (3.10,0.10) -- (3.10,4.35);

  \node[inner sep=0pt] at (1.70,4.08)  {$\cdots$};
  \node[inner sep=0pt] at (1.70,2.225) {$\cdots$};
  \node[inner sep=0pt] at (1.70,0.35)  {$\cdots$};

  \draw[fill=white]
    (0.00,0.65) rectangle (2.55,1.15);
  \node at (1.275,0.90) {$2n-2$};

  \draw[fill=white]
    (0.85,3.30) rectangle (3.40,3.80);
  \node at (2.125,3.55) {$2n-2$};

\end{scope}

\node[font=\large,inner sep=0pt]
  at (16.10,2.225) {$+$};

\node[inner sep=0pt]
  at (17.20,2.225) {$C(u)$};

\begin{scope}[shift={(17.95,0.075)}]

  \draw (0.45,2.40) -- (0.45,2.95);
  \draw (0.72,2.40) -- (0.72,2.95);
  \draw (1.98,2.40) -- (1.98,2.95);
  \draw (2.25,2.40) -- (2.25,2.95);

  \draw (0.45,1.90) -- (0.45,1.35);
  \draw (0.72,1.90) -- (0.72,1.35);
  \draw (1.98,1.90) -- (1.98,1.35);
  \draw (2.25,1.90) -- (2.25,1.35);

  \node[inner sep=0pt] at (1.35,2.68) {$\cdots$};
  \node[inner sep=0pt] at (1.35,1.62) {$\cdots$};

  \draw[fill=white]
    (0.20,1.90) rectangle (2.50,2.40);
  \node at (1.35,2.15) {$2n$};

\end{scope}

\end{tikzpicture}
 \caption{$n$th symmetric BMW fusion }
    \label{fig:symmetric fusion BMW}
\end{figure}
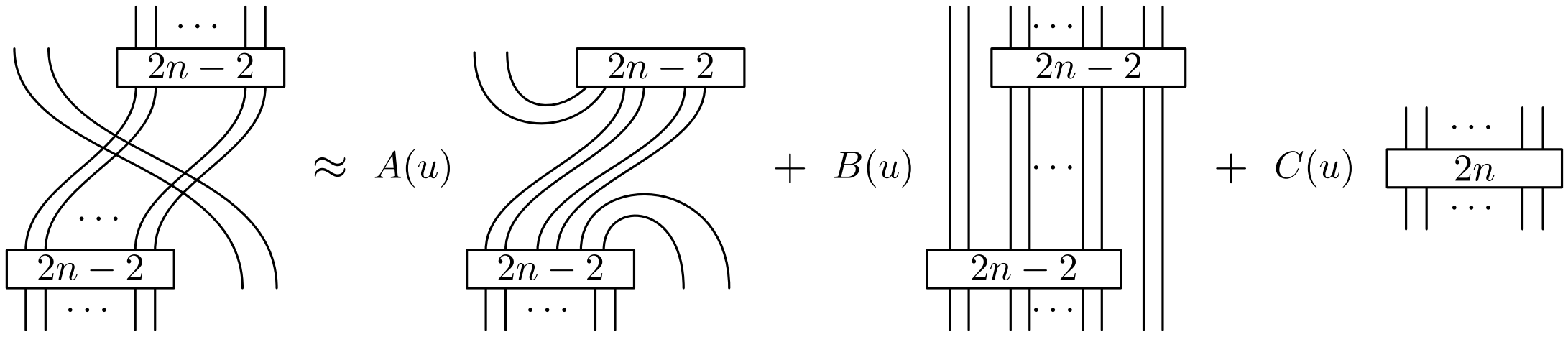

 Consider what happens if symmetric fusion is applied to both channels. 
The centralizer of $so_q(3)$ is the BMW algebra.
So we may expect the resulting $\check{R}$ matrix to consist of  BMW generators. Remarkably the BMW algebra also appears in anyonic models \cite{Finch_2014,SciPostPhys.2.1.004}.
\begin{example}
\begin{align*}
     \check{R}_{\langle 12\rangle \langle 34 \rangle }(u)&= \frac{1}{\sin u \sin(u+x)}(p_2 \otimes p_2) \check{R}_{23}(u-x) \check{R}_{12}(u) \check{R}_{34}(u) \check{R}_{23}(u+x)(p_2 \otimes p_2)
     \\
     &= (p_2 \otimes p_2)(\sin(u+x)\sin(u+2x)-[2]\sin(u)\sin(u+x)e_2 \\
     &+\sin(u)\sin(u-x)e_2e_1e_3e_2)(p_2 \otimes p_2)
\end{align*}
This may be reformulated. Let $\bar{g}_i=(p_2\otimes p_2)e_i (p_2\otimes p_2)$, $E_j=(p_2\otimes p_2)e_j e_{j-1} e_{j+1} e_j (p_2\otimes p_2)$, where $E$ behaves like a Temperley Lieb generator. With $\bar{g}$ we may formulate the rest of the BMW generators as:
$g=q^2-[2]\bar{g}+q^{-2}E $, $g^{-1}=q^{-2}-[2]\bar{g}+q^{2}E$. Which can be checked to satisfy the BMW relations.
\end{example}
For completeness, here is the list of properties the terms above have to satisfy:
\begin{definition}[BMW-algebra]
    Let $n\in N$, the BMW algebra $BMW_n(l,m)$ is generated by $g^{\pm}_1,\dots g^{\pm}_{n-1},E_1,\dots,E_{n-1}$, which satisfy the following relations:
    \begin{itemize}
        \item (Skein Relation)
         \begin{align*}
             g_i-g_i^{-1}= m(1-E_i)
         \end{align*}
        \item (Idempotent Relation)
        \begin{align*}
            E_i^2=(1+m^{-1}(l-l^{-1}))E_i
        \end{align*}
        \item (Braid Relation)
\begin{align*}
g_ig_{i+1}g_i&=g_{i+1}g_ig_{i+1}\\
    g_ig_j&=g_jg_i,\quad \text{if}\; |i-j|\geq 2,
\end{align*}
        \item (Tangle Relation)
\begin{align*}
    E_i E_{i\pm 1}E_i=E_i\\
    g_ig_{i\pm 1}E_i=E_{i\pm 1}E_i
\end{align*}
        \item (Delooping Relation)
        \begin{align*}
            g_iE_i=E_ig_i=l^{-1}E_i\\
            E_ig_{i\pm 1}E_i=lE_i
        \end{align*}
    \end{itemize}
\end{definition}
 This $\check{R}$-matrix is of the same form as the $q$-deformation of the $SO(3)$ $\check{R}$-matrix.
 \begin{align}
     \check{R}_{\langle 12\rangle \langle 34 \rangle }(u)&= \sin (x+u)\sin(2x+u)p_4 + \sin (x-u)\sin(2x-u)\frac{E_{\vev{12}}}{[3]}\\&+  \sin(x+u)\sin(2x-u) ( (p_2 \otimes p_2) -p_4-\frac{E_{\vev{12}}}{[3]})\\
     &E_{\vev{12}}=(p_2 \otimes p_2)(e_2 e_1 e_3e_2)(p_2 \otimes p_2),
 \end{align}
 where we used fused doubled indices to label how the BMW generator $E_i$ acts on TL strands. This decomposition is the q-deformation of the usual decomposition of $\mathfrak{so}(M)$ symmetric R-matrices in terms of permutation and trace operators $P,K$.
\paragraph{Continued Symmetric fusion} Similarly to what has been done above for the TL $\check{R}$ matrix, the continued recursive symmetric fusion in one auxiliary channel can be done to the BMW $\check{R}$ matrix.
\begin{definition}
For a BMW $\check{R}$-matrix solving the YBE, its $n$-symmetric fusion is
\begin{align}
\label{eq:bmw fused}
     \check{R}_{\langle 1 \dots 2n\rangle \langle 2n+1 \;2n+2 \rangle }(u)&= 
       \check{R}_{\langle 12\rangle \langle 34\rangle}(u)\dots\check{R}_{\langle 2n-1\;2n\rangle\langle 2n+1\;2n+2\rangle}(u+2(n-1)x)\, (p_{2n} \otimes \unit^{\otimes 2})
\end{align}
\end{definition}
\begin{prop}[$n$-symmetric fusion of BMW]
Let $\check{R}(u)$ be the BMW solution to the YBE. The $n$th symmetric fused $\check{R}$-matrix is given by:
\begin{align*}
     \check{R}_{\langle 1 \dots 2n\rangle \langle 2n+1\; 2n+2 \rangle }(u)&= \prod^{2n-2}_{r=1}\sin(u+rx)
     \Bigl( \sin(u+(2n-1)x)\sin(u+2nx)\,p_{2n+2}
     \\
     &+ \frac{[2n][2n-1]}{[2]}\sin(x-u)\sin(2x-u)E_{2n}
     \\
     &+\frac{[2n]}{[2]}\sin(u+(2n-1)x)\sin(2x-u)((\unit^{\otimes 2}\otimes p_{2n})(p_{2n}\otimes \unit^{\otimes 2})-p_{2n+2}-E_{2n}) \Bigr)
     \\
     E_{2n}&= \frac{[2]}{[2n][2n+1]}(\unit^{\otimes 2}\otimes p_{2n})E_{\langle 12\rangle}\dots E_{\langle 2n-1\; 2n\rangle}(p_{2n}\otimes \unit^{\otimes 2})
\end{align*}
\end{prop}
 Similarly to the proof in section \ref{sec:TL-fusion}, first consider the possible projector decomposition in terms of diagrams in figure \ref{fig:symmetric fusion BMW}.

 \begin{proof}
    The proof follows now along the same lines as in section \ref{sec:TL-fusion}.
 \end{proof}
\paragraph{Schur-Weyl Duality}
Just as for the Temperley Lieb algebra there is a form of Schur-Weyl duality between multiple tensor products of spin one representations of $U_q\left(\mathfrak{so}(3)\right)$ and the BMW algebra. Although the BMW models do not necessarily have $U_q\left(\mathfrak{so}(3)\right)$ symmetry, its branching rules are useful for organizing the fusion of BMW $R$-matrices.
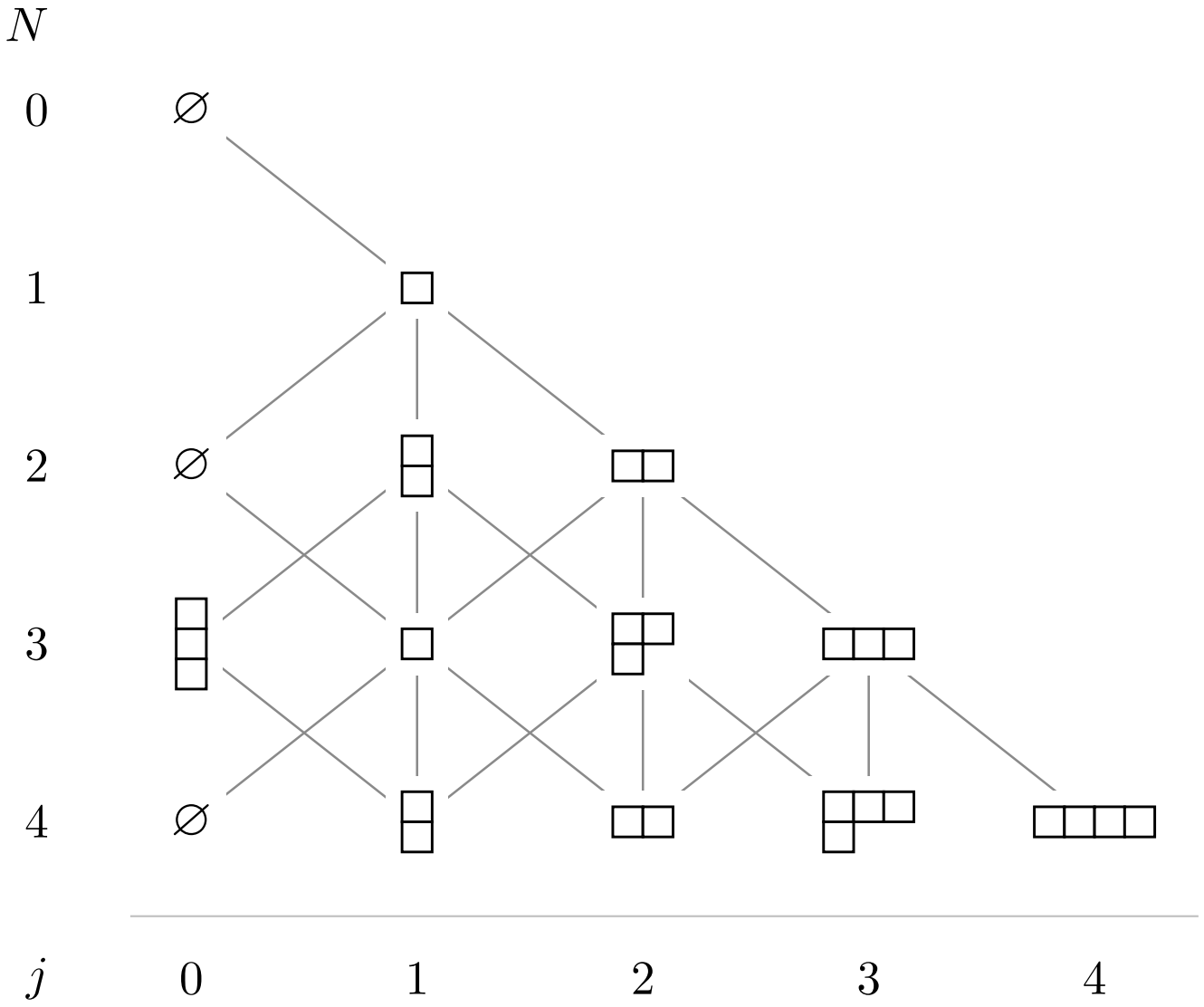
\begin{figure}[h]
    \centering
\newcommand{\Young}[1]{%
  \begin{tikzpicture}[
    x=0.22cm,
    y=0.22cm,
    baseline=(current bounding box.center)
  ]
    \foreach \rowlength [count=\row from 0] in {#1}{%
      \foreach \col in {1,...,\rowlength}{%
        \draw[draw=black,fill=white,line width=0.55pt]
          (\col-1,-\row) rectangle (\col,-\row-1);
      }%
    }%
  \end{tikzpicture}%
}

\begin{tikzpicture}[
  x=1.65cm,
  y=1.30cm,
  young/.style={
    fill=white,
    inner xsep=3pt,
    inner ysep=3pt,
    outer sep=0pt
  },
  edge/.style={
    draw=black!46,
    line width=0.48pt,
    line cap=round
  },
  level/.style={font=\small,anchor=east},
  spin/.style={font=\small},
  axis/.style={draw=black!25,line width=0.4pt}
]


\draw[edge] (0,0) -- (1,-1);

\draw[edge] (1,-1) -- (0,-2);
\draw[edge] (1,-1) -- (1,-2);
\draw[edge] (1,-1) -- (2,-2);

\draw[edge] (0,-2) -- (1,-3);
\draw[edge] (1,-2) -- (0,-3);
\draw[edge] (1,-2) -- (1,-3);
\draw[edge] (1,-2) -- (2,-3);
\draw[edge] (2,-2) -- (1,-3);
\draw[edge] (2,-2) -- (2,-3);
\draw[edge] (2,-2) -- (3,-3);

\draw[edge] (0,-3) -- (1,-4);
\draw[edge] (1,-3) -- (0,-4);
\draw[edge] (1,-3) -- (1,-4);
\draw[edge] (1,-3) -- (2,-4);
\draw[edge] (2,-3) -- (1,-4);
\draw[edge] (2,-3) -- (2,-4);
\draw[edge] (2,-3) -- (3,-4);
\draw[edge] (3,-3) -- (2,-4);
\draw[edge] (3,-3) -- (3,-4);
\draw[edge] (3,-3) -- (4,-4);


\node[young] at (0,0) {$\varnothing$};

\node[young] at (1,-1) {\Young{1}};

\node[young] at (0,-2) {$\varnothing$};
\node[young] at (1,-2) {\Young{1,1}};
\node[young] at (2,-2) {\Young{2}};

\node[young] at (0,-3) {\Young{1,1,1}};
\node[young] at (1,-3) {\Young{1}};
\node[young] at (2,-3) {\Young{2,1}};
\node[young] at (3,-3) {\Young{3}};

\node[young] at (0,-4) {$\varnothing$};
\node[young] at (1,-4) {\Young{1,1}};
\node[young] at (2,-4) {\Young{2}};
\node[young] at (3,-4) {\Young{3,1}};
\node[young] at (4,-4) {\Young{4}};

\node[level] at (-0.55,0.48) {$N$};
\node[level] at (-0.55, 0) {$0$};
\node[level] at (-0.55,-1) {$1$};
\node[level] at (-0.55,-2) {$2$};
\node[level] at (-0.55,-3) {$3$};
\node[level] at (-0.55,-4) {$4$};

\draw[axis] (-0.27,-4.53) -- (4.46,-4.53);
\node[level] at (-0.55,-4.88) {$j$};
\node[spin] at (0,-4.88) {$0$};
\node[spin] at (1,-4.88) {$1$};
\node[spin] at (2,-4.88) {$2$};
\node[spin] at (3,-4.88) {$3$};
\node[spin] at (4,-4.88) {$4$};

\end{tikzpicture}
\caption{Bratteli diagram for $V^{\otimes N}$ with a BMW algebra, with spin $j$}
    \label{fig:young diagram BMW}
\end{figure}

The symmetric fusion described above projects into the spaces along the right outermost edge of the Bratteli diagram. Describing the $\check{R}$-matrices for any fusion path in it works along the same lines as for TL.

\section{$R$-matrices and Fusion Categories}\label{sec:Fusion-cat}
A method for generating solutions to the YBE from categorical data was introduced in \cite{Fendley:2020fxv}, see also \cite{Corcoran:2024ofo} for a related approach based on conserved charges. 

Starting from the data of a fusion category we can ask whether $\check{R}$ matrices satisfying the YBE exist which are also compatible with the fusion category symmetry in a suitable sense. These $\check{R}$-matrices do not necessarily admit local representations acting on tensor products of vector spaces, but can be linearized by embedding into larger constrained spaces. 
The procedure for constructing such $\check{R}$-matrices is as follows: Taking two objects in the category $a,b \in \mathcal{C}$, an $\check{R}$-matrix is a spectral braiding $\check{R}_{a,b}(u): a\otimes b \rightarrow b\otimes a$ which is built from the fusion data of the category.
Note that the existence of such $\check{R}$ operators does not mean that the category in question is braided, since the $\check{R}$ operators may only exist for some objects of the category.
 For simplicity we restrict to fusion rules without multiplicities, such that the only morphisms compatible with the fusion rules of simple objects  are one dimensional intertwining maps. 

Then given the collection of $c\in a\times b$ the most general form  $R_{ab}(u)$ compatible with the fusion category is of the form \cite{Fendley:2020fxv}:
\begingroup
\definecolor{rmobjecta}{RGB}{178,42,44}
\definecolor{rmobjectb}{RGB}{28,64,112}

\begin{equation}
\label{eq:R-channel-decomposition}
 \check R_{ab}(u)
 =\sum_{c\in a\times b}
   \check r^{a,b}_c(u)\,
   \sqrt{\frac{\delta_c}{\delta_a\delta_b}}\,
   \vcenter{\hbox{%
    \begin{tikzpicture}[
     x=.50cm,y=.50cm,font=\small,line width=.5pt,
     every node/.style={inner sep=1pt,outer sep=0pt}
    ]
     \draw[draw=rmobjecta] (-.70,0)--(0,.70);
     \draw[draw=rmobjectb] (.70,0)--(0,.70);

     \draw[draw=yellow] (0,.70)--(0,1.60);

     \draw[draw=rmobjectb] (0,1.60)--(-.70,2.30);
     \draw[draw=rmobjecta] (0,1.60)--(.70,2.30);

     \node[text=rmobjecta,below=2pt]
       at(-.70,0){$a$};
     \node[text=rmobjectb,below=2pt]
       at(.70,0){$b$};
     \node[text=rmobjectb,above=2pt]
       at(-.70,2.30){$b$};
     \node[text=rmobjecta,above=2pt]
       at(.70,2.30){$a$};

     \node[text=yellow,anchor=west]
       at(.25,1.15){$c$};
    \end{tikzpicture}%
   }}
 =\sum_{c\in a\times b}
   \check r^{a,b}_c(u)\,\Omega_{a,b}^c\,.
\end{equation}
\endgroup
where the operators $ \Omega_{a,b}^c$ are normalized intertwiners built from the $c$ fusion channel, and $\delta_X$ is the quantum dimension of the object $X$. When $a=b$ the intertwiners may be replaced by projection operators. 
The YBE then reduces to a set of nonlinear functional equations for the amplitudes $ \check{r}_{a,b}^c(u)$; these functional relations can be found by putting both sides of the YBE in the same set of fusion trees using $F$-moves. 

One important point is that the category $\mathcal{C}$ need not be braided for a $ \check{R}_{ab}(u)$ satisfying the YBE to exist, hence this procedure is strictly speaking different from the usual Baxterization of modular tensor categories. For this reason the resulting $ \check{R}_{ab}(u)$ may not provide a faithful representation of the whole fusion category symmetry. 

Given a (fusion) category $\mathcal{C}$ and a set of $\check{R}$ matrices built from it, a natural question is whether the fusion of $\check{R}$ matrices follows from a Baxterization procedure of the fusion rules of $\mathcal{C}$. For example in the cases where $\mathcal{C}$ is a category of representations of a quantum group or Yangian the answer is yes, and in such cases non-trivial $R$ matrices solving the YBE acting on generic simple objects exist. This class of examples is therefore useful to draw inspiration in the cases where $\mathcal{C}$ is not a representation category and the analog of the quantum group is not available. A related issue is to understand the spectrum of integrable spin chains with constrained Hilbert spaces. Some of these models were studied for instance in \cite{Corcoran:2024eeh}. Understanding the algebraic structure behind the integrability of these models is essential for avoiding the construction of explicit representations of the Hamiltonian on very large constrained local spaces. 
\subsection{Connection with constrained models }
Before constructing models based on fusion categories it is instructive to make the connection between these models and the intermediate-range integrable models with constraints studied in \cite{Corcoran:2024ofo,Corcoran:2024eeh} clear. 
As a motivating example we can first consider the case where $\mathcal{C}$ is the representation category $\text{Rep}(\mathfrak{sl}_2)$, or its $q$-deformation. This is a tensor category with infinitely many simple objects and not a fusion category in itself. On each site of the spin chain we will place an object $V_{j_1}$, all of which we might take to be identical. In this case the Hilbert space has a local description of $\mathcal{H}_L= \bigotimes_{i=1}^L V_{j_i}= V_{j}^{\otimes L}$ which is not available in the case of fusion categories. Instead we may use the fusion rules for the objects to decompose the Hilbert space into charged sectors:
\begin{equation}
    \mathcal{H}_L= \bigoplus_{J\in  V_{j}^{\otimes L}} V_J \otimes \text{Hom}(V_J,  V_{j}^{\otimes L}).
\end{equation}
In the case where $j=1/2$ each object $V_J$ is isomorphic to $\mathbb{C}^{2J+1}$ while the vector space of multiplicity labels $\text{Hom}(V_J,  V_{j}^{\otimes L})$ is a TL irreducible module as a consequence of Schur-Weyl duality. We will assume that the Hamiltonian of the system respects this symmetry. In this language the Hamiltonian $Q_2$ ( or, equivalently the transfer matrix $t(u)$) is block diagonal in the charge sectors 
\begin{equation}
    Q_2= \sum_{J\in  V_{j}^{\otimes L}} \Pi_{J}\otimes q_2^{(J)},
\end{equation}
where $\Pi_J$ is the projector into $V_J$ and these projectors are orthogonal.
This means that the reduced Hamiltonian in each charged sector $q_2^{(J)}$ is made purely of TL generators. The basis  of the Hilbert space may be labeled by fusion trees of $L$ objects with a specified initial and final object depending on the boundary conditions imposed on the chain. 

\begin{figure}[h]
     \centering
     \includegraphics[width=0.75\linewidth]{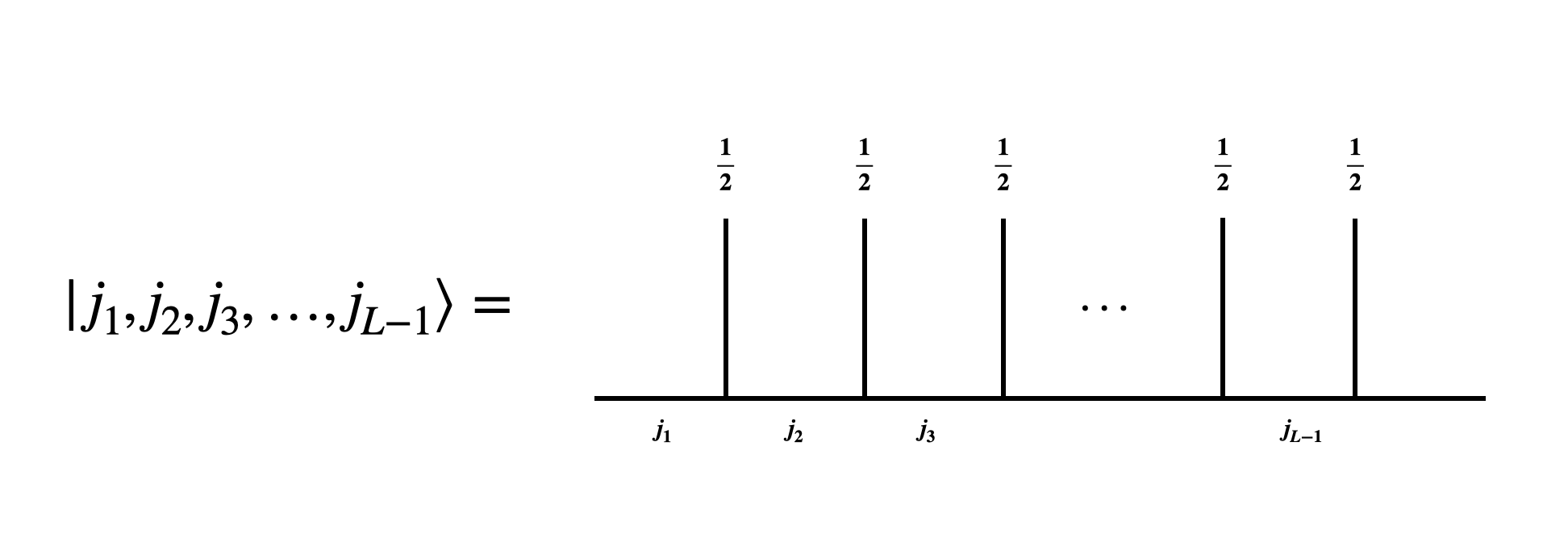}
     \caption{Fusion tree basis. In this description of the Hilbert space of the chain the degrees of freedom are localized on the edges connecting the spins. The labels $j_k$ denote the allowed set of representations after each successive fusion of spins.  }
     \label{fig:placeholder}
 \end{figure}
 The symmetries of the spin chain heavily constrain the form of the $\check{R}$-matrix acting on a pair of spin $\frac{1}{2}$ particles:
\begingroup
\definecolor{xxzspincolour}{RGB}{178,42,44}
\definecolor{xxzchannelcolour}{RGB}{28,64,112}
\begin{equation}
\label{eq:XXZ-R-spin-channels}
 \check R_{\frac12,\frac12}(u)
 =\sum_J
   \check r^{\frac12,\frac12}_{J}(u)\,
   \Pi^J_{\frac12,\frac12}
 =\sum_J
   \check r^{\frac12,\frac12}_{J}(u)\,
   \frac{\sqrt{[2J+1]_q}}{[2]_q}\,
   \vcenter{\hbox{%
    \begin{tikzpicture}[
     x=.50cm,y=.50cm,font=\small,
     xxzSpin/.style={draw=xxzspincolour,line width=.5pt},
     xxzChannel/.style={draw=xxzchannelcolour,line width=.5pt},
     xxzLabel/.style={inner sep=1pt,outer sep=0pt}
    ]
     \draw[xxzSpin] (-.70,0)--(0,.70);
     \draw[xxzSpin] (.70,0)--(0,.70);
     \draw[xxzChannel] (0,.70)--(0,1.60);
     \draw[xxzSpin] (0,1.60)--(-.70,2.30);
     \draw[xxzSpin] (0,1.60)--(.70,2.30);
     \foreach \xx in {-.70,.70}{
      \node[xxzLabel,text=xxzspincolour,below=2pt]
       at(\xx,0){$\tfrac12$};
      \node[xxzLabel,text=xxzspincolour,above=2pt]
       at(\xx,2.30){$\tfrac12$};}
     \node[xxzLabel,text=xxzchannelcolour,anchor=west]
      at(.25,1.15){$J$};
    \end{tikzpicture}%
   }}
\end{equation}
\endgroup

 The projectors are not diagonal in the tree basis, but they act diagonally in a basis related by an $F$-move. 
 This implies that in the tree basis an $\check{R}$ matrix acting on two neighboring spins can be described as a range three operator $\check{G}(u)_{123} $. The relation between $\check{G}$ operators and $\check{R}$ matrices is via the matrix elements:
 \begin{equation}
  \check{G}(u)^{j'_1 \, j'_2\, j'_3}_{j_1 j_2 j_3}= \bra{j'_1 \, j'_2\, j'_3}  \check{R}(u)\ket{j_1 j_2 j_3}=\delta_{j_1}^{j'1}\,\delta_{j_3}^{j'_3} \sum_{J} \left(\mathcal{F}_{j_3}^{j_1 \, \frac{1}{2}\, \frac{1}{2}}\right)_{j_2,J}\check{r}_{J}^{\frac{1}{2},\frac{1}{2}}(u) \left(\mathcal{F}_{j_3}^{j_1\, \frac{1}{2}\, \frac{1}{2}}\right)^{-1}_{J\,j_2'}
 \end{equation}These operators satisfy the Yang-Baxter-like relation \cite{Corcoran:2024ofo}: 
 \begin{equation}
    \check{G}_{234}(u) \check{G}_{123}(u+v) \check{G}_{234}(v)=  \check{G}_{123}(v) \check{G}_{234}(u+v) \check{G}_{123}(u).
\end{equation}
One important property of the tree basis is that it is constrained by the fusion rules of the neighboring spins. For instance, in the case of a chain of spin $\frac{1}{2}$ objects the allowed labels are:
\begin{align}
\ket{j_1,j_2, j_3}\in\left\{\ket{j_1, j_1 +\frac{1}{2}, j_1+1}, \ket{j_1, j_1 +\frac{1}{2}, j_1}, \ket{j_1, j_1 -\frac{1}{2}, j_1}, \ket{j_1, j_1 -\frac{1}{2}, j_1-1}\right\}.
\end{align}
All of the intermediate spins must be allowed by the fusion. 
This description of the model is sometimes referred to as the height model description.

The generalization to fusion categories is then straightforward.\footnote{ For instance for the $SU(2)_\ell$ fusion categories the construction of the chain would be analogous, except that the allowed spins obey truncated fusion rules.} In such cases the operators acting on neighboring anyons cannot be written as local operators acting on tensor products of vector spaces, but the height description is still valid. The first step is to replace the vector spaces $V_j$ with an object $a$ in a category $\mathcal{C}$. Formally we can try to define the Hilbert space as
\begin{equation}
    \mathcal{H}_{L}^{a}= \bigoplus_{b\, \subset\, a^{\otimes L}} M_b\otimes  \text{Hom}(b, a^{\otimes L}),
\end{equation}
where $M_b$ is a module associated to each of the simple objects appearing in the product $a^{\otimes L}$. This decomposition is only true if the Hamiltonian or $\check{R}$-matrix of the system respects the whole category symmetry, otherwise $b$ does not need to be a simple object. The models we will be interested in are those for which the vector spaces $\text{Hom}(b, a^{\otimes L})$ are themselves irreducible modules for a Temperley-Lieb algebra built out of the categorical data. In such cases the objects $b$ labelling the sum will not be simple objects. As before the restriction that $\text{Hom}(b, a^{\otimes L})$ is an irreducible TL module means that the commuting charges of the spin chain can be built out of TL generators. Another important remark is that although the spectrum is described in terms of TL modules, the modules $M_b$ do not need to be modules of $U_q(\mathfrak{sl}_2)$. Despite this the spectrum of such models must be related to the spectrum of the $XXZ$ model for appropriate choices of boundary conditions. 

The categorical $\check{R}$(u) operators can then be linearized on the tree basis as before with the caveat that they act on a constrained vector space. Such linearizations agree with the $\check{G}$ operators used in \cite{Corcoran:2024ofo}, which means that although the system has intermediate range interactions in the constrained language, it can also be described as nearest neighbor interactions of anyons.

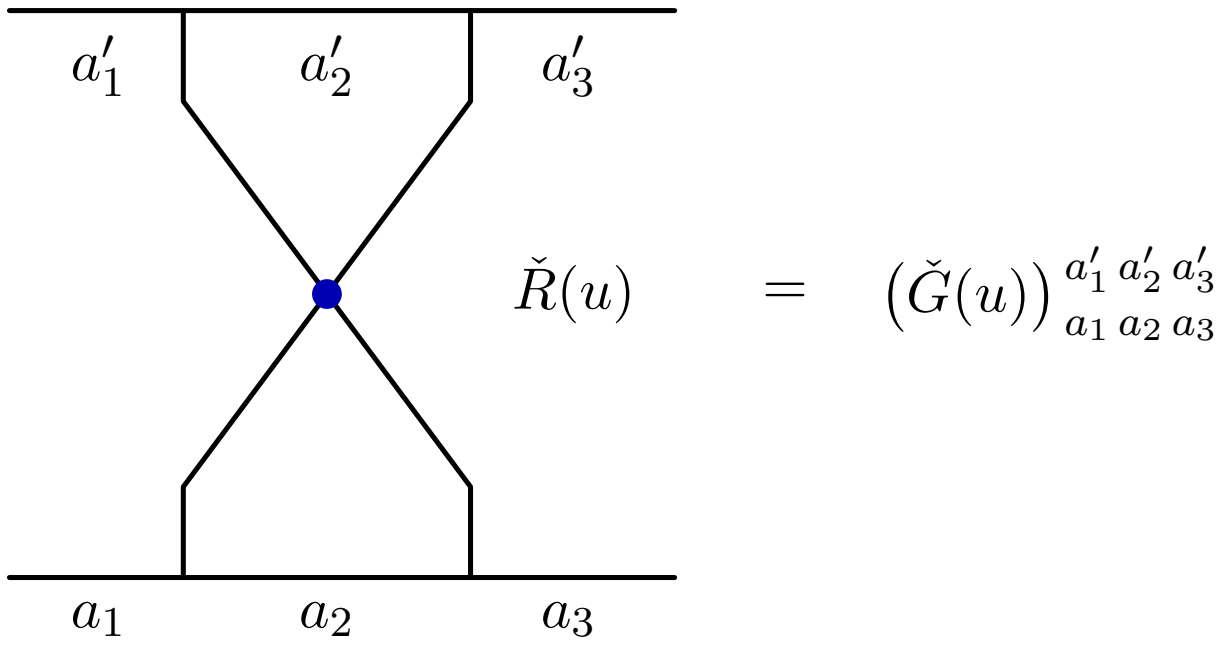
\begin{figure}[htbp]
\centering
\begin{tikzpicture}[
  x=1cm,y=1cm,
  line cap=round,line join=round,
  chain/.style={line width=0.95pt},
  fusion/.style={line width=0.95pt},
  every node/.style={font=\normalsize}
]
  \draw[chain] (0.05,3.75) -- (4.45,3.75);

  \draw[chain] (0.05,0) -- (4.45,0);

  \draw[fusion]
    (1.20,3.75) -- (1.20,3.15)
    -- (3.10,0.60) -- (3.10,0);

  \draw[fusion]
    (3.10,3.75) -- (3.10,3.15)
    -- (1.20,0.60) -- (1.20,0);

  \fill[blue!70!black] (2.15,1.875)
    circle[radius=2.8pt];

  \node[below] at (0.64,3.72) {$a_1'$};
  \node[below] at (2.15,3.72) {$a_2'$};
  \node[below] at (3.75,3.72) {$a_3'$};

  \node[below] at (0.64,-0.03) {$a_1$};
  \node[below] at (2.15,-0.03) {$a_2$};
  \node[below] at (3.75,-0.03) {$a_3$};

  \node[anchor=west] at (3.24,1.90)
    {$\check R(u)$};

  \node at (5.18,1.88) {$=$};
  \node[anchor=west] at (5.67,1.88)
    {$\displaystyle
    \bigl(\check G(u)\bigr)^{
      \,a_1'\,a_2'\,a_3'
    }_{
      \,a_1\,a_2\,a_3
    }$};

\end{tikzpicture}
\caption{The action of the braided
$R$-matrix on the fusion-path basis. Taking matrix elements in the fusion tree basis
gives the
$\check G(u)$ operators.}
\label{fig:fusion-G-matrix}
\end{figure}

\subsection{Examples}

The simplest family of fusion categories is $SU(2)_{2k+1}$ for integer $k$.
\begin{example}[$SU(2)_3$]

    The fusion rules for $SU(2)_3$ are summarized in the following table:
\begin{table}[h]
\centering
\renewcommand{\arraystretch}{1.5}
\begin{tabular}{c|cccc}
$\otimes$ & $0$ & $\tfrac{1}{2}$ & $1$ & $\tfrac{3}{2}$ \\[4pt]
\hline
$0$ & $0$ & $\tfrac{1}{2}$ & $1$ & $\tfrac{3}{2}$ \\[4pt]
$\tfrac{1}{2}$ & $\tfrac{1}{2}$ & $0\oplus 1$ & $\tfrac{1}{2}\oplus\tfrac{3}{2}$ & $1$ \\[4pt]
$1$ & $1$ & $\tfrac{1}{2}\oplus\tfrac{3}{2}$ & $0\oplus 1$ & $\tfrac{1}{2}$ \\[4pt]
$\tfrac{3}{2}$ & $\tfrac{3}{2}$ & $1$ & $\tfrac{1}{2}$ & $0$
\end{tabular}
\caption{Fusion rules of $\mathrm{SU}(2)_3$.}
\label{tab:su2_3_fusion}
\end{table}

The relevant projection morphisms are those in the Jones quotient $TL_n(q)/ (\,p_4\,)$ with $q= e^{i\pi/5}$. Here we set $x=\eta_3=\frac{\pi}{5}$. The fundamental $\check{R}$-matrix is of the TL form
\begin{equation}
\check R_{12}(u) = \sin(\eta_3+u)\, p_2 + \sin(\eta_3-u)\,\frac{e_1}{[2]}= \sin(\eta_3+u)\, p_2 + \sin(\eta_3-u)\, Q_1
\end{equation}

\end{example}

Now we proceed by applying the fusion procedure to the $TL$ R-matrix for $SU(2)_3$.  The first fused $R$-matrix is given by
\begin{align}
 \check{R}_{\vev{12}3}(u) 
 &= \sin(2\eta_3+u) \,p_{3}+ \sin(\eta_3-u) Q_2.
\end{align}
 At the next level of fusion we would have for generic $q$
\begin{equation}
    \check{R}_{\vev{123}4}(u)=  \sin(3 x+u) \,p_{4}+ \sin(x-u) Q_3,
\end{equation}
but in the $SU(2)_3$ category the morphism $p_4$ is quotiented out so we can only have :
\begin{equation}
\check{R}_{\vev{123}4}(u)= [3]\sin( \eta_3-u) (\unit\otimes p_3)(p_3\otimes \unit) \; \mod \;p_4.
\end{equation}
At this point the fusion procedure truncates and we cannot generate any higher $\check{R}$-matrices from fusing on a single channel.

If we fuse on both channels we obtain
 \begin{align}
     \check{R}_{\langle 12\rangle \langle 34 \rangle }(u)&= \sin(2\eta_3-u)\left[\sin (\eta_3-u)\frac{E_{\vev{12}}}{[3]}+  \sin(\eta_3+u) 
    \left( \unit^{\otimes 4} -\frac{E_{\vev{12}}}{[3]}\right)\right]\quad \text{mod} \, p_4
 \end{align}

For completeness the singlet fusion of the fundamental $\check{R}$-matrix takes the form:
\begin{equation}
    \check{R}_{[12]3}(u) = \sin(2\eta_3+u) \sin(u) \, \frac{e_2 e_1}{[2]}.
\end{equation}
These are all of the non-trivial $\check{R}$-matrices that can be obtained from the fusion and quotient procedure on a single auxiliary space. In particular because the fusion procedure truncates, the fusion hierarchy of transfer matrices terminates at $n=3$. This is the same kind of truncation that appears in the XXZ model at $q=e^{i\pi /5}$ \cite{Nepomechie:2001uz}. 
\subsubsection*{Golden Chain}
The $SU(2)_3$ fusion category has a $\mathbb{Z}_2$ subcategory generated by multiplication by the invertible object $j=\frac{3}{2}$. The quotient of $SU(2)_3$ by this symmetry is the $PSU(2)_3\cong\boldsymbol{\text{Fib}}$ category whose objects are the equivalence classes under the $\mathbb{Z}_2$ 
\begin{equation}
\begin{aligned}
    \left\{0, \frac{3}{2}\right\} &\cong \boldsymbol{1}, \quad
    \left\{\frac{1}{2}, 1\right\} \cong \tau\\
    \tau\otimes \tau&= \boldsymbol{1}+ \tau.
\end{aligned}
\end{equation}
Similarly the morphisms of $\text{Fib}$ are given by identifying the objects in the morphisms of $SU(2)_3$:
\begin{equation}
\begin{aligned}
 \left\{\Pi_{\frac{1}{2}, \frac{1}{2}}^{0}, \Pi_{1, \frac{1}{2}}^{\frac{3}{2}},\Pi_{1, 1}^{0} ,\dots\right\}\cong \Pi_{\tau ,\tau}^{\boldsymbol{1}},\\
 \left\{\Pi_{\frac{1}{2}, \frac{1}{2}}^{1}, \Pi_{1, \frac{1}{2}}^{\frac{1}{2}},\Pi_{1, 1}^{1} , \dots\right\}\cong \Pi_{\tau ,\tau}^{\tau}.
\end{aligned}   
\end{equation}

Consider a chain of $\tau$ anyons. The fundamental $\check{R}$ matrix for this model is still of TL form and can be written in terms of morphisms as
\begin{align}
    \check{R}_{\tau \tau}(u)= \sin(\eta_3-u) \Pi_{\tau ,\tau}^{\boldsymbol{1}}+ \sin(\eta_3+u) \Pi_{\tau ,\tau}^{\tau}.
\end{align}
For completeness the $\check{G}(u)$ operators can be obtained as follows. The allowed states in the fusion tree of two $\tau$ anyons are of Rydberg blockade type:
\begin{equation}
    \ket{a,b,c}\in \left\{\ket{\tau\tau\tau},\ket{\tau\tau1},\ket{\tau1\tau}, \ket{1\tau\tau}, \ket{1\tau1} \right\}.
\end{equation}
The fusion rules disallow any trees with two neighboring $\boldsymbol{1}$ objects.  

The fusion procedure for the $\text{Fib}$ $\check{R}$ matrix can then be obtained by descending from the fusion of the $SU(2)_3$ case.
\begin{example}

    At the level of the $\check{R}$-matrices we have the following identifications via the $\mathbb{Z}_2$ quotient:
\begin{align}
   \check{R}_{\vev{12}3}(u)&\cong\check{R}_{\vev{12}\vev{34}}(u)\cong  \check{R}_{12}(u)\cong\check{R}_{\tau, \tau}(u)  \\
  \check{R}_{[12]3}(u)  &\cong \check{R}_{\vev{123}4}(u)\cong \check{R}_{\boldsymbol{1}, \tau}(u).
\end{align}
\end{example}

The equivalences are in the following sense. Take the first fused $\check{R}$-matrix evaluated at $-u- \eta_3$
\begin{align}
\check R_{\langle 12\rangle 3}(-u-\eta_3) = Q_2 \cos\!\left(\tfrac{\pi}{10}-u\right) + p_3 \sin\!\left(\tfrac{\pi}{5}-u\right).
\end{align}
Comparing this with $\check{R}_{12}(2\eta_3-u)$ 
\begin{equation}
\check R_{12}(2\eta_3-u) = p_2 \cos\!\left(\tfrac{\pi}{10}-u\right) - Q_1 \sin\!\left(\tfrac{\pi}{5}-u\right).
\end{equation}
The image of the projector $p_3$ in the Fib category is the unit element $1$, and so is the image of $Q_1$. Similarly the image of the operators $p_2$ and $Q_2$ is $\tau$ after the quotient. For the identification with the double fused $\check{R}$ matrix we note:
 \begin{align}
     \check{R}_{\langle 12\rangle \langle 34 \rangle }(u)&\propto \sin (\pi /5-u)\frac{E_{\vev{12}}}{[3]}+  \sin(\pi/5+u) 
    \left( \unit^{\otimes 4} -\frac{E_{\vev{12}}}{[3]}\right)
 \end{align}
which already has the same functional dependence as $\check{R}_{12}(u)$. The operator $E_{\vev{12}}$ is a projector into the spin zero object which is the unit in Fib. Similarly its complement maps to the spin one object which becomes $\tau$ in the quotient.

The other identifications are trivial since both $\check{R}_{[12]3}$ and $\check{R}_{\vev{123}4}$ are proportional to the unit operator on their defined domain. 

The equality of the double fused $\check{R}$-matrix can also be seen by working in a basis where the Jones-Wenzl projectors are diagonal. Then the physical space is isomorphic to that of the original $\tau$ chain. 
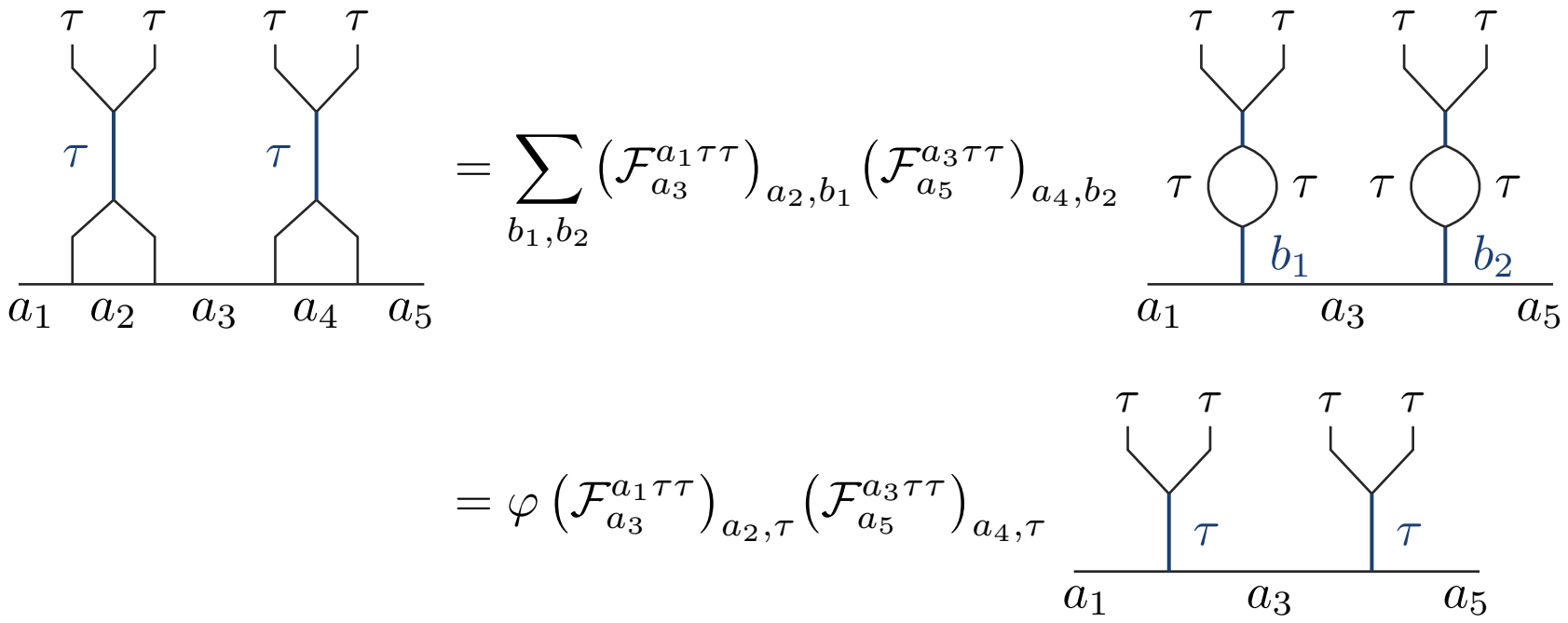
\begin{figure}[htbp]
\centering
\begingroup
\small
\definecolor{jwfusionblue}{RGB}{28,64,112}

\newcommand{\JWFTwoLinePair}[3]{%
  \begin{scope}[shift={(#1,0)}]
    \def\jwstemtop{2.55}
    \def\jwbranchtop{3.20}
    \def\jwleafend{3.55}

    \ifnum#2=1
      \draw[jwthin] (-.65,0)--(-.65,.70)--(0,1.25);
      \draw[jwthin] (.65,0)--(.65,.70)--(0,1.25);
      \draw[jwfused] (0,1.25)--(0,2.55);

      \node[jwlabel,text=jwfusionblue,anchor=east]
        at(-.30,1.90){$\tau$};
    \fi

    \ifnum#2=2
      \draw[jwfused] (0,0)--(0,.85);

      \node[jwlabel,text=jwfusionblue,anchor=west]
        at(.35,.42){$#3$};

      \draw[jwthin]
        (0,.85)
        ..controls(-.72,1.10)and(-.72,1.80)..(0,2.05);
      \draw[jwthin]
        (0,.85)
        ..controls(.72,1.10)and(.72,1.80)..(0,2.05);

      \node[jwlabel,anchor=east]
        at(-.70,1.45){$\tau$};
      \node[jwlabel,anchor=west]
        at(.70,1.45){$\tau$};

      \draw[jwfused] (0,2.05)--(0,2.55);
    \fi

    \ifnum#2=3
      \def\jwstemtop{1.15}
      \def\jwbranchtop{1.80}
      \def\jwleafend{2.15}

      \draw[jwfused] (0,0)--(0,\jwstemtop);

      \node[jwlabel,text=jwfusionblue,anchor=west]
        at(.30,.55){$\tau$};
    \fi

    \draw[jwthin]
      (0,\jwstemtop)
      --(-.65,\jwbranchtop)--(-.65,\jwleafend);
    \draw[jwthin]
      (0,\jwstemtop)
      --(.65,\jwbranchtop)--(.65,\jwleafend);

    \node[jwlabel,above=2pt,font=\footnotesize]
      at(-.65,\jwleafend){$\tau$};
    \node[jwlabel,above=2pt,font=\footnotesize]
      at(.65,\jwleafend){$\tau$};
  \end{scope}%
}

\newcommand{\JWFTwoLinePath}[2]{%
  \vcenter{\hbox{%
    \begin{tikzpicture}[
      x=.45cm,y=.48cm,
      font=\small,
      jwthin/.style={draw=black!85,line width=.5pt},
      jwfused/.style={draw=jwfusionblue,line width=.75pt},
      jwlabel/.style={inner sep=1pt,outer sep=0pt}
    ]
      \draw[jwthin] (0,0)--(6.4,0);

      \JWFTwoLinePair{1.5}{#1}{b_1}
      \JWFTwoLinePair{4.7}{#2}{b_2}

      \foreach \xx/\aa in {.20/1,3.1/3,6.2/5}{
        \node[jwlabel,below=2pt]
          at(\xx,0){$a_{\aa}$};
      }

      \ifnum#1=1
        \node[jwlabel,below=2pt]
          at(1.5,0){$a_2$};
      \fi
      \ifnum#2=1
        \node[jwlabel,below=2pt]
          at(4.7,0){$a_4$};
      \fi
    \end{tikzpicture}%
  }}%
}

\(
\begin{aligned}
 \JWFTwoLinePath{1}{1}
 &=
 \sum_{b_1,b_2}
 \bigl(\mathcal F^{a_1\tau\tau}_{a_3}\bigr)_{a_2,b_1}
 \bigl(\mathcal F^{a_3\tau\tau}_{a_5}\bigr)_{a_4,b_2}
 \,\JWFTwoLinePath{2}{2}
 \\[7pt]
 &=
 \varphi\,
 \bigl(\mathcal F^{a_1\tau\tau}_{a_3}\bigr)_{a_2,\tau}
 \bigl(\mathcal F^{a_3\tau\tau}_{a_5}\bigr)_{a_4,\tau}
 \,\JWFTwoLinePath{3}{3}
\end{aligned}
\)

\endgroup
\caption{Two pairs of neighboring $\tau$ anyons projected into their
respective $\tau$ channels. The chain can be reduced to a conventional
$\tau$ chain of half the length by a series of $F$-moves. In this basis
the doubly fused $R$-matrices act in the same way as the fundamental
$R$-matrix.}
\label{fig:fibonacci-dusion-f-moves}
\end{figure}

\subsubsection*{$\bold{PSU(2)_{2k+1}}$}

The $\text{Fib}$ fusion category sits in an infinite family of fusion categories $PSU(2)_{2k+1}\cong SU(2)_{2k+1}/\mathbb{Z}_2$. The fusion rules for $SU(2)_\ell$ are truncated versions of those of $SU(2)$; 
\begin{equation}
    j_1\otimes j_2 = \bigoplus_{j= |j_1-j_2|}^{\min(j_1+j_2,\,\ell-j_1-j_2)} j.
\end{equation}
For every odd $\ell=2k+1$ the category $SU(2)_{2k+1}$ has a $\mathbb{Z}_2$ symmetry generated by multiplication by the highest spin object $J=\frac{l}{2}$. The fusion categories $PSU(2)_{2k+1}$ are obtained by quotienting by the action of this invertible object. 

An important property of the $SU(2)_{2k+1}$ category is that multiplication of an object with spin $j$, where $0<j<\frac{l}{2}$, by the spin $\frac{1}{2}$ object always results in two distinct fusion channels
\begin{equation}
    j\otimes \frac{1}{2}= \frac{2j-1}{2}\oplus \frac{2j+1}{2}.
\end{equation}
This property guarantees that a fundamental $\check{R}$ matrix of TL type exists for all $k$ and the $\check{R}$-matrix procedure in a single auxiliary space results in sums of two orthogonal intertwiners.  \footnote{This model is closely related to the XXZ spin chain at $q=e^{\frac{i \pi}{l+2}}$, only differing in the parts of the spectrum where the XXZ model has Jordan blocks. Such states form indecomposable modules which are controlled by an additional lattice $W$-algebra symmetry\cite{Gainutdinov:2012qy}, and not by the fusion category.} This symmetry is also reflected at the level of $\check{R}$-matrices. 
\begin{remark}
For $q=e^{\frac{i\pi}{\ell+2}}$, set $x=\frac{\pi}{\ell+2}$ and $m=\ell-n$. There is an equivalence of
$\check R$ matrices between $\check R_{\langle 1\ldots n\rangle n+1}(u)$ and
$\check R_{\langle 1\ldots m\rangle m+1}(u+(n+1)x)$, given by the identification of intertwiners
$p_{n+1}\mapsto -Q_m$, $Q_n\mapsto p_{m+1}$:
\begin{align}
\check R_{\langle 1\ldots n\rangle n+1}(u) &= \sin(nx+u)\, p_{n+1} + \sin(x-u)\, Q_n, \\
\check R_{\langle 1\ldots m\rangle m+1}\big(u+(n+1)x\big) &= \sin(x-u)\, p_{m+1} - \sin(nx+u)\, Q_m .
\end{align}
This identification preserves quantum dimensions, since $[m]=[n+2]$ and $[m+2]=[n]$ at this value of $q$.
\end{remark}

This equivalence is clear since in the $PSU(2)_{2k+1}$ category such pairs of $\check{R}$ matrices are different representations of the same abstract $R$-matrix.

\subsubsection*{Haagerup-TL model}
A more exotic TL-model is the one built from the Haagerup category $H_3$. The category has six simple objects $\{\boldsymbol{1}, a, a^2, \rho, a\rho, a^2 \rho\}$ with fusion rules of $H_3$ are:

\[
\begin{array}{c|cccccc}
\otimes & \boldsymbol{1}& a & a^2 & \rho & a\rho & a^2\rho \\ \hline
1
  & \boldsymbol{1}& a & a^2 & \rho & a\rho & a^2\rho \\
a
  & a & a^2 & \boldsymbol{1}& a\rho & a^2\rho & \rho \\
a^2
  & a^2 & \boldsymbol{1}& a & a^2\rho & \rho & a\rho \\
\rho
  & \rho & a^2\rho & a\rho
  &\boldsymbol{1}\oplus S_2& a^2\oplus S_2& a\oplus S_2\\
a\rho
  & a\rho & \rho & a^2\rho
  & a\oplus S_2&\boldsymbol{1}\oplus S_2& a^2\oplus S_2 \\
a^2\rho
  & a^2\rho & a\rho & \rho
  & a^2\oplus S_2 & a\oplus S_2 &\boldsymbol{1}\oplus S_2
\end{array}
\]
where $S_2 = \rho \oplus a\rho \oplus a^2\rho$. The most general form of the  $\check{R}_{\rho, \rho}(u)$ can be taken to be:
\begin{equation}
 \check{R}_{\rho, \rho}(u)= \check{r}_{\rho, \rho}^{\boldsymbol{1}} (u) \, \Pi_{\rho, \rho}^{\boldsymbol{1}}  + \check{r}_{\rho, \rho}^\rho(u) \, \Pi_{\rho, \rho}^{\rho} +\check{r}_{\rho, \rho}^{a\rho}(u)  \,\Pi_{\rho, \rho}^{a\rho} +\check{r}_{\rho, \rho}^{a^2\rho}(u)  \,\Pi_{\rho, \rho}^{a^2 \rho};
\end{equation}
In \cite{Corcoran:2024eeh} the following solution to the YBE was found.
\begin{example}[Haagerup-TL $R$-matrix]
  Given that $\rho \otimes \rho = 1\oplus S_2 $ the $\check{R}$-matrix 
  \begin{align}
      \check{R}_{\rho \rho}(u)= \sinh (\eta-u) \Pi_{\rho, \rho}^{\boldsymbol{1}} + \sinh(\eta+u) \Pi_{\rho, \rho}^{S_2}
  \end{align}
  satisfies the YBE with $\cosh\eta= \frac{3+ \sqrt{13}}{4}$.
\end{example}

It can be shown that the projector $\Pi_{\rho, \rho}^{\boldsymbol{1}} $ satisfies a TL algebra, so this $\check{R}$-matrix is of TL-form for $q=e^{\eta}$.

The quantum dimension of the object $\rho$ is $[2]_q$, while the quantum dimension of the composite $S_2$ is
\begin{equation}
    \text{dim}_q (S_2)= 3 \,\text{dim}_q (\rho)= 3[2]_q=\frac{3}{2}(3+ \sqrt{13})= [3]_q.
\end{equation}
This means that the composite object $S_2$ behaves analogously to a spin-1 object for $U_q\left(\mathfrak{sl}_2\right)$. The fusion procedure in this case generates composite objects with arbitrarily high "spin". The higher spin objects are obtained by applying Jones-Wenzl projectors on products of $\rho$ and they satisfy the recursion
\begin{align}
    S_{n+1}&= \rho\otimes S_{n}- S_{n-1}  \\
    S_0&=1,\; S_1= \rho,
\end{align}
 from these we get Clebsch-Gordan decomposition rules for the composite objects
  \begin{equation}
      S_{n}\otimes S_{m}=\sum_{k=\frac{|n-m|}{2}}^{\frac{n+m}{2}} S_{2k}.
  \end{equation}
Higher fused R-matrices are obtained by specializing the parameter $q$ in the generic fusion formula for TL R-matrices. This model unlike the previous cases does not lead to a truncated fusion hierarchy, and the objects $S_k$ which make up the "spin" degrees of freedom of the chain are composite rather than simple objects of the category. Despite this complication, the fusion rules of these composite objects are simple enough to constrain the model dramatically:
\begin{remark}
    As a consequence of the TL structure of the Haagerup chain the spectrum of the open Haagerup $\rho$-chain is equivalent to the spectrum of the open XXZ model with the same value of $q$. 
\end{remark}
This equivalence of spectrum was already emphasized in \cite{Blakeney:2025ext} for the chain with periodic boundary conditions. In that case the relevant algebra is a periodic Temperley-Lieb algebra. In the periodic case we can allow additional diagrams where the strands wind around the chain which introduces an additional twist parameter.

\subsubsection*{Categorical Read-Saleur Models}
The constructions above are rather general and can be extended to construct $\check{R}$ matrices for spin chains  of self-dual simple objects from any fusion category. A simple generalization of this is to consider objects which are not self-dual. Consider an object $X$ and its dual $\bar{X}$ and let $\delta_X$ be their quantum dimension. The fusion of these objects by definition takes the form
\begin{align}
    X\otimes\bar{X}&=1 \oplus\dots\\
       \bar{X}\otimes X&= 1\oplus\dots,
\end{align}
which means that for any such $X$ we have projection morphisms $\Pi_{X,\bar{X}}^1$ and $\Pi_{\bar{X},X}^1$ into the unit object. Now consider an alternating chain $(X\otimes\bar{X})^{\otimes L}$ of these objects and define the operators
\begin{align}
    e_i&= \delta_X \Pi_{X,\bar{X}}^1, \qquad i \quad \text{odd}\\
      e_i&= \delta_X\Pi_{\bar{X}, X}^1, \qquad i \quad \text{even}.
\end{align}

\begin{prop}
    Let $e_i$ be the operators defined above acting on $(X\otimes\bar{X})^{\otimes L}$. Then $e_i$ form a $TL_{2L}(q)$ algebra with $\delta_X= q+ q^{-1}$.
\end{prop}
\begin{proof}
    Since $e_i$ are built from projectors it is clear that $e_i^2=\delta_X e_i$ and that non-overlapping generators commute. The only non-trivial relation to be checked is the tangle relation which follows from a series of $F$-moves:
    \begin{figure}[H]
\centering
\begingroup
\footnotesize

\definecolor{jwfusionblue}{RGB}{28,64,112}
\definecolor{jwfusionred}{RGB}{178,42,44}

\newcommand{\JWAltFCoeff}{%
 \bigl(\mathcal F^{X\,\bar X\,X}_{X}\bigr)_{\mathbf1,\mathbf1}^{*}
 \bigl(\mathcal F^{X\,\bar X\,X}_{X}\bigr)_{\mathbf1,\mathbf1}}

\newcommand{\JWAltFDiagram}[1]{%
 \vcenter{\hbox{\begin{tikzpicture}[
  x=.42cm,y=.42cm,font=\footnotesize,
  jwx/.style={
    draw=jwfusionred,line width=.5pt,
    line cap=butt,line join=miter},
  jwbar/.style={
    draw=jwfusionblue,line width=.5pt,
    line cap=butt,line join=miter},
  jwbaseline/.style={
    draw=black!65,line width=.5pt},
  jwunit/.style={
    draw=black!60,line width=.65pt,
    dash pattern=on 0pt off 2pt,line cap=round},
  jwlabel/.style={inner sep=1pt,outer sep=0pt}
 ]

 \path[use as bounding box]
   (-1.90,-.65) rectangle (2.10,5.95);

 \def\jwaltlower{.80}
 \def\jwaltupper{4.50}
 \ifnum#1=4
  \def\jwaltlower{2.15}
  \def\jwaltupper{3.15}
 \fi

 \draw[jwbaseline] (-1.15,0)--(1.95,0);

 \draw[jwx]
   (-.95,0)--(-.95,{\jwaltlower-.60})
   --(-.35,\jwaltlower);
 \draw[jwbar]
   (.25,0)--(.25,{\jwaltlower-.60})
   --(-.35,\jwaltlower);

 \draw[jwx]
   (-.35,\jwaltupper)--(-.95,{\jwaltupper+.60})
   --(-.95,5.30);
 \draw[jwbar]
   (-.35,\jwaltupper)--(.25,{\jwaltupper+.60})
   --(.25,5.30);

 \foreach \xx/\lab/\shade in
   {-.95/X/jwfusionred,
     .25/\bar X/jwfusionblue,
    1.65/X/jwfusionred}{
  \node[jwlabel,text=\shade,below=2pt]
    at(\xx,0){$\lab$};
  \node[jwlabel,text=\shade,above=2pt]
    at(\xx,5.30){$\lab$};
 }

 \ifcase#1\relax
 \or
  \draw[jwunit] (-.35,.80)--(-.35,1.40);
  \draw[jwx]
    (-.35,1.40)--(-1.10,2.15)
    --(-1.10,3.15)--(-.35,3.90);
  \draw[jwbar] (-.35,1.40)--(.65,2.40);
  \draw[jwx]
    (1.65,0)--(1.65,1.40)--(.65,2.40);
  \draw[jwunit] (.65,2.40)--(.65,2.90);
  \draw[jwbar] (.65,2.90)--(-.35,3.90);
  \draw[jwx]
    (.65,2.90)--(1.65,3.90)--(1.65,5.30);
  \draw[jwunit] (-.35,3.90)--(-.35,4.50);

  \foreach \yy in {1.10,4.20}
   \node[jwlabel,text=black!60,anchor=east]
     at(-.62,\yy){$\mathbf1$};

  \node[jwlabel,text=black!60,anchor=west]
    at(.92,2.65){$\mathbf1$};
  \node[jwlabel,text=jwfusionred,anchor=east]
    at(-1.35,2.65){$X$};

 \or
  \draw[jwunit] (-.35,.80)--(.25,1.40);
  \draw[jwx]
    (1.65,0)--(.25,1.40)--(-.35,2.00);
  \draw[jwx]
    (-.35,2.00)--(-1.00,2.65)--(-.35,3.30);
  \draw[jwunit]
    (-.35,2.00)--(.30,2.65)--(-.35,3.30);
  \draw[jwx]
    (-.35,3.30)--(.25,3.90)--(1.65,5.30);
  \draw[jwunit] (.25,3.90)--(-.35,4.50);

  \foreach \yy/\lab/\shade in
    {1.10/\mathbf1/black!60,
     1.75/X/jwfusionred,
     3.55/X/jwfusionred,
     4.20/\mathbf1/black!60}
   \node[jwlabel,text=\shade,anchor=east]
     at(-.62,\yy){$\lab$};

  \node[jwlabel,text=jwfusionred,anchor=east]
    at(-1.25,2.65){$X$};
  \node[jwlabel,text=black!60,anchor=west]
    at(.55,2.65){$\mathbf1$};

 \or
  \draw[jwunit] (-.35,.80)--(.25,1.40);
  \draw[jwx]
    (1.65,0)--(.25,1.40)--(.25,3.90)--(1.65,5.30);
  \draw[jwunit] (.25,3.90)--(-.35,4.50);

  \foreach \yy in {1.10,4.20}
   \node[jwlabel,text=black!60,anchor=east]
     at(-.62,\yy){$\mathbf1$};

  \node[jwlabel,text=jwfusionred,anchor=east]
    at(-.10,2.65){$X$};

 \or
  \draw[jwunit] (-.35,2.15)--(-.35,3.15);
  \draw[jwx] (1.65,0)--(1.65,5.30);

  \node[jwlabel,text=black!60,anchor=east]
    at(-.62,2.65){$\mathbf1$};
 \fi

 \end{tikzpicture}}}}

\(
\begin{array}{@{}c@{\,}r@{\;}c@{\quad}c@{\,}r@{\;}c@{}}

 \JWAltFDiagram{1}
 =\JWAltFCoeff\,\JWAltFDiagram{2}
 =\delta_X^{-2}\,\JWAltFDiagram{3}
 =\delta_X^{-2}\,\JWAltFDiagram{4}

\end{array}
\)

\endgroup
\end{figure}

The relation for even sites follows from a similar series of $F$-moves.
\end{proof}

By forgetting about the coloring of the lines we can build a TL $R$-matrix which will solve the YBE. Other solutions of the YBE using this Temperley-Lieb structure were found in \cite{finch2016tensorcategorytemperleyliebalgebra}; these are special cases of the construction above since two objects multiplying to an invertible element  $a\otimes b= g$ is the same as $b\,g^{-1}$ being the dual object to $a$. Families of models based on alternating $\mathfrak{u}(n)$ chains of this type were studied by \cite{Read:2007ti}. Remarkably these models can have infinite dimensional symmetry algebras commuting with the Hamiltonian even when the model is not integrable. 
\section{Conclusion and Outlook}\label{sec:Conclusion}
We studied fusion of $R$-matrices built from Temperley-Lieb algebras and fusion categories. 
We found restrictions to non-trivial fusion paths. It would be interesting to prove these restrictions.
The resulting models share many properties with the XXZ model, and their spectrum can be understood as twisted versions of the XXZ model with modified multiplicities. As a result of the fusion procedure we can generate families of integrable Hamiltonians on constrained Hilbert spaces with intermediate range interactions.
An important aspect for further investigation is to understand the algebraic structure behind the TL models based on fusion categories, in particular to understand the multiplicity of eigenvalues of these models. A first step would be to understand the structure of the commutant algebras for Temperley-Lieb on fusion categories in analogy to the quantum group $U_q(\mathfrak{sl}(2))$. Representations of such algebras describe the multiplicities of the TL anyonic chains. A related problem is to systematically identify the twists of the periodic XXZ chain needed to compute the spectrum of a given anyonic spin chain as is done for RSOS models \cite{Pasquier:1989kd}.

More generally it would be interesting to search for more general integrable models consistent with more general category symmetries, such as models with multi-fusion category symmetries. These lead to models with more general classes of constraints. This would help map out the space of intermediate range integrable models and address questions such as how many of those models are actually nearest-neighbor anyonic models, and what the appropriate symmetry is for a given constrained model. 

\section*{Acknowledgments}
The work of AH, VP and MdL was supported by ERC-2022-CoG - FAIM 101088193. AH was also supported by the Institut Philippe Meyer at the Ecole Normale Sup\'erieure in Paris. 

\textbf{Use of AI tools.} The authors accessed commercial versions of OpenAI's ChatGPT (GPT Sol) and Anthropic's Claude (Opus) for assistance with technical aspects of the work and for creating figures. We take full responsibility for the accuracy and content of the manuscript.

\addcontentsline{toc}{section}{References}
\bibliography{NN}
\bibliographystyle{utphys}

\end{document}